\documentclass[11pt,a4paper,oneside]{scrartcl}
\usepackage[T1]{fontenc}
\usepackage[utf8]{inputenc}
\usepackage{libertinus}
\usepackage{amsmath,amsthm,mathtools}
\usepackage[libertinus,slantedGreek,varbb]{newtxmath}
\usepackage[scr=rsfs,frak=euler]{mathalpha}
\usepackage{microtype}
\usepackage[a4paper,margin=2.65cm]{geometry}
\usepackage{enumitem}
\usepackage{tikz}
\definecolor{latticeblue}{HTML}{0072B2}
\definecolor{latticeorange}{HTML}{D55E00}
\tikzset{lattice diagram/.style={font=\small,line cap=round,line join=round,line width=.55pt}}
\usepackage{hyperref}
\hypersetup{hidelinks,bookmarksnumbered=true,
 pdftitle={Local determination of low-energy states and gap stability in quantum spin chains},
 pdfauthor={Stefan Teufel}}
\setkomafont{author}{\sffamily}
\setkomafont{date}{\sffamily}
\setkomafont{sectionentry}{\normalfont\normalsize\sffamily}
\DeclareTOCStyleEntry[beforeskip=0pt,linefill=\TOCLineLeaderFill]{tocline}{section}
\RedeclareSectionCommand[beforeskip=2ex plus 1ex minus .5ex]{paragraph}
\setlist{topsep=4pt,itemsep=2pt,parsep=1pt}
\newtheorem{proposition}{Proposition}[section]
\newtheorem{theorem}[proposition]{Theorem}
\newtheorem{lemma}[proposition]{Lemma}
\newtheorem{corollary}[proposition]{Corollary}
\theoremstyle{definition}
\newtheorem{definition}[proposition]{Definition}
\newcommand{\A}{\mathcal A}
\newcommand{\C}{\mathbb C}
\newcommand{\R}{\mathbb R}
\newcommand{\Z}{\mathbb Z}
\newcommand{\N}{\mathbb N}
\newcommand{\1}{\mathbf 1}
\newcommand{\I}{\mathrm{i}}
\newcommand{\E}{\mathrm{e}}
\newcommand{\dd}{\mathrm d}
\newcommand{\dist}{\operatorname{dist}}
\newcommand{\diam}{\operatorname{diam}}
\newcommand{\Dom}{\operatorname{Dom}}
\newcommand{\LG}{\mathrm{LG}}
\newcommand{\at}{\mathrm{pv}}
\newcommand{\vac}{\mathrm{vac}}
\newcommand{\loc}{\mathrm{loc}}
\newcommand{\spec}{\operatorname{spec}}
\newcommand{\lambdaWC}{\lambda_{\mathrm{wc}}}

\title{\fontsize{17}{20}\selectfont Local determination of low-energy states\\and gap stability in quantum spin chains}
\author{Stefan Teufel\thanks{Fachbereich Mathematik, Universit\"at
T\"ubingen, Auf der Morgenstelle 10, 72076 T\"ubingen, Germany.}}
\date{December 22, 2026}

\begin{document}

\maketitle 
\setlength{\abovedisplayskip}{8pt plus 2pt minus 1pt}
\setlength{\belowdisplayskip}{8pt plus 2pt minus 1pt}
\begin{abstract}
Consider a quantum spin chain on \(\Z\) with a finite-range interaction \(\Phi_0\) of period \(m\).
Assume that \(\omega_0\) is its only \(m\)-periodic ground state and that the GNS Hamiltonian of \(\omega_0\) has a gap \(\gamma>0\) above a simple eigenvalue at zero.

We prove \emph{quantitative local determination of low-energy states} for any interaction \(\Xi\) that agrees with \(\Phi_0\) in a region \(U\).
We allow arbitrary terms outside \(U\) and controlled changes across its boundary.
Let \(L\ge0\) be any Hamiltonian implementing the dynamics of \(\Xi\), for example the GNS Hamiltonian of a ground state of \(\Xi\).
For any fixed \(0\le E_*<\gamma\), every state in the spectral window \([0,E_*]\) of \(L\) agrees locally with \(\omega_0\) up to errors that decay exponentially with distance from \(U^c\).
On finite chains the bound is uniform over all boundary terms, even those coupling the two ends.

We derive several consequences of local determination for both infinite and finite chains.
Taking \(U=\Z\) gives uniqueness of \(\omega_0\) among all ground states.
The gaps on rings of length divisible by \(m\) converge to \(\gamma\).
On chains with free ends, we derive an area law for every state in the window and bound the dimension of the low-energy subspace independently of chain length.
With endpoints fixed modulo \(m\), the ordered excitation energies, capped at \(E_*\), converge exponentially fast.
A uniform gap eventually separates the levels approaching the ground energy from the rest.

For \(\Phi_\lambda=\Phi_0+\lambda\mathcal V\) with \(\mathcal V\) exponentially decaying and possibly nonperiodic, the bulk gap is \(\gamma+O(|\lambda|)\).
For each fixed \(E_*\) and sufficiently small \(|\lambda|\), we prove local determination with stretched-exponential decay relative to the unique ground state \(\omega_\lambda\).
The area law, dimension bound and gap above the lowest open-chain levels persist.

All these results apply in particular to the spin-one Heisenberg antiferromagnet.
For chains with free ends, we also prove that the energy splitting between the lowest singlet and triplet decays exponentially with the chain length.
\end{abstract}

\setcounter{tocdepth}{1}
\tableofcontents
\clearpage

\section{Introduction}

For an infinite quantum spin chain, a spectral gap in the GNS representation of a ground state controls excitations in that representation. 
It gives no immediate information about ground states in other representations or about low-energy states of finite intervals cut out of the chain. 
For periodic chains we show that, under two assumptions on the infinite system, the ground state is unique. 
Moreover, in every low-energy state of a finite chain, local expectations approach those of the infinite-chain ground state exponentially fast with distance from the ends.

Let \(\Phi_0\) be a finite-range interaction of period \(m\) on \(\Z\).
Our first assumption is that \(\Phi_0\) has exactly one ground state \(\omega_0\) invariant under translation by \(m\) sites.
The second is that the GNS Hamiltonian of \(\omega_0\) has a spectral gap \(\gamma>0\) above a simple ground-state eigenvalue.

Our main result is that these two assumptions imply \emph{quantitative local determination of low-energy states}.
Suppose that an interaction \(\Xi\) agrees with \(\Phi_0\) in a region \(U\).
Fix \(0\le E_*<\gamma\) and let \(L\ge0\) implement the dynamics of \(\Xi\).
In every state in the spectral window \([0,E_*]\) of \(L\), local expectations agree with those of \(\omega_0\) up to errors that decay exponentially with distance from \(U^c\).
We allow arbitrary terms outside \(U\) and controlled changes to terms crossing its boundary, without assuming a spectral gap for \(\Xi\).

We introduced this principle for weak perturbations of gapped free fermions \cite[Theorem~3.1 and Corollary~3.13]{LPPLwindow}.
Here we extend it to spin chains, including the spin-one Heisenberg antiferromagnet.

On finite chains, quantitative local determination means that, up to exponentially small errors, low-energy states can differ locally from the bulk ground state only near the ends, uniformly in the chain length. 
We derive the following four consequences of local determination.
\begin{enumerate}[label=\arabic*.,leftmargin=*,itemsep=4pt]
\item \textbf{Uniqueness.}
The state \(\omega_0\) is the only algebraic ground state of \(\Phi_0\) (Theorem~\ref{thm:periodic-chain}).
\item \textbf{Entropy and dimension bounds.}
On chains with free ends, every pure state in the low-energy window satisfies an area law for the entanglement entropy.
The dimension of the entire low-energy subspace is bounded independently of the chain length (Corollary~\ref{cor:entropy}).
\item \textbf{Excitation energies of open chains.}
Fix the endpoints modulo \(m\) and denote the eigenvalues of the chain with free ends by \(E_0\le E_1\le\cdots\).
As the chain grows, \(\min\{E_j-E_0,E_*\}\) converges exponentially fast for every \(j\).
Only a fixed number of levels approach the ground energy, and a uniform gap separates them from the rest of the spectrum for all sufficiently long chains (Corollary~\ref{cor:open-chain-separation}).
\item \textbf{Spectral gaps on rings.}
On every sufficiently long ring of length divisible by \(m\), the spectral subspace for the same energy window is one-dimensional.
The gaps of these rings converge to the bulk gap \(\gamma\) (Corollary~\ref{cor:periodic-gaps}).
\end{enumerate}

We also prove that the bulk gap and uniqueness of the ground state are stable under weak, exponentially decaying perturbations of the entire chain, even when these break translation invariance.
For each fixed \(0\le E_*<\gamma\), we obtain local determination with stretched-exponential decay.
The entropy and dimension bounds persist, and the gaps above the lowest group of levels on open chains and above the ground state on rings remain uniformly positive.

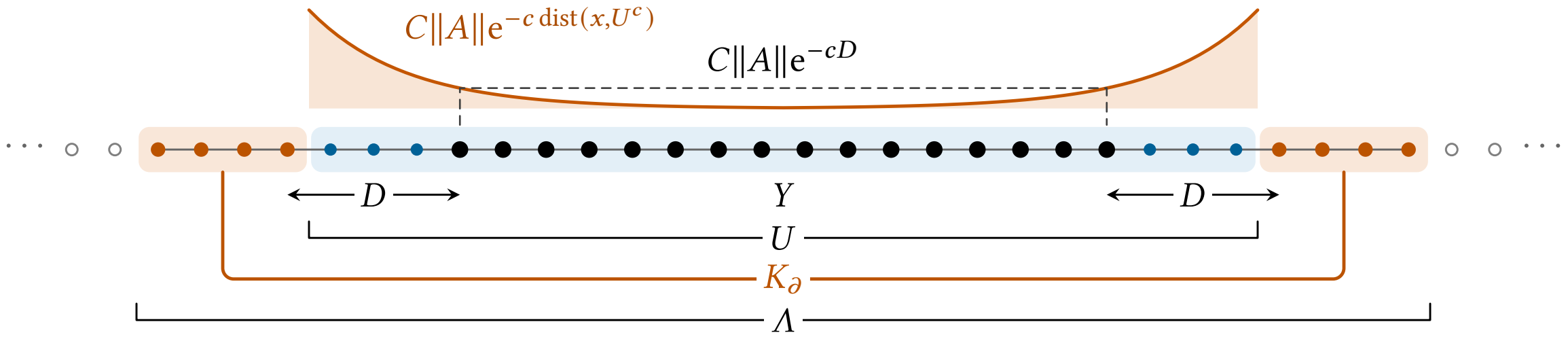
\begin{figure}[htbp]
\centering
\begin{tikzpicture}[lattice diagram,x=.42cm,y=1cm,>=stealth]
 \def\rate{.45}
 \fill[latticeorange!16] (3.5,.4)
   --plot[domain=3.5:14.5,samples=50] (\x,{.4+1.2*exp(-\rate*(\x-3))})
   --plot[domain=14.5:25.5,samples=50] (\x,{.4+1.2*exp(-\rate*(26-\x))})
   --(25.5,.4)--cycle;
 \draw[latticeorange!92!black,line width=.9pt]
   plot[domain=3.5:14.5,samples=50] (\x,{.4+1.2*exp(-\rate*(\x-3))})
   --plot[domain=14.5:25.5,samples=50] (\x,{.4+1.2*exp(-\rate*(26-\x))});
 \draw[black!75,line width=.5pt,dash pattern=on 2.5pt off 2pt]
   (7,.24)--(7,{.4+1.2*exp(-4*\rate)})--(22,{.4+1.2*exp(-4*\rate)})--(22,.24);
 \node[above,inner sep=2.5pt] at (14.5,{.4+1.2*exp(-4*\rate)}) {\(C\|A\|\E^{-cD}\)};
 \node[right,text=latticeorange!80!black] at (5.4,1.2) {\(C\|A\|\E^{-c\dist(x,U^c)}\)};
 \fill[latticeorange!15,rounded corners=3pt] (-.45,-.22) rectangle (3.45,.22) (25.55,-.22) rectangle (29.45,.22);
 \fill[latticeblue!11,rounded corners=3pt] (3.55,-.22) rectangle (25.45,.22);
 \draw[black!60] (0,0)--(29,0);
 \foreach \x in {0,1,2,3,26,27,28,29}{\fill[latticeorange!88!black] (\x,0) circle[radius=2pt];}
 \foreach \x in {4,5,6,23,24,25}{\fill[latticeblue!85!black] (\x,0) circle[radius=1.7pt];}
 \foreach \x in {7,...,22}{\fill[black] (\x,0) circle[radius=2.3pt];}
 \foreach \x in {-2,-1,30,31}{\draw[black!50,fill=white] (\x,0) circle[radius=1.6pt];}
 \node[text=black!60] at (-3.1,0) {\(\cdots\)};
 \node[text=black!60] at (32.1,0) {\(\cdots\)};
 \draw[<->] (3,-.44)--node[fill=white,inner sep=1.7pt]{\(D\)}(7,-.44);
 \draw[<->] (22,-.44)--node[fill=white,inner sep=1.7pt]{\(D\)}(26,-.44);
 \node at (14.5,-.44) {\(Y\)};
 \draw (3.5,-.70)--(3.5,-.86)--node[fill=white,inner sep=2pt]{\(U\)}(25.5,-.86)--(25.5,-.70);
 \draw[latticeorange!88!black,line width=.9pt,rounded corners=3pt] (1.5,-.22)--(1.5,-1.26)
   --node[fill=white,inner sep=2pt]{\(K_\partial\)}(27.5,-1.26)--(27.5,-.22);
 \draw (-.5,-1.50)--(-.5,-1.66)--node[fill=white,inner sep=2pt]{\(\Lambda\)}(29.5,-1.66)--(29.5,-1.50);
\end{tikzpicture}
\caption{The Hamiltonian \(H=\sum_{Z\subseteq\Lambda}\Phi_0(Z)+K_\partial\) on the interval \(\Lambda\).
The boundary operator \(K_\partial\) acts on the two end regions \(\Lambda\setminus U\) (orange).
The curve shows the bound in \eqref{eq:intro-finite-chain} for a single site \(x\in U\).
For \(D=\dist(Y,U^c)\), the dashed line gives the bound \(C\|A\|\E^{-cD}\) for observables acting on the entire black interval \(Y\), regardless of its length.}
\label{fig:sample}
\end{figure}

We now describe quantitative local determination in more detail, beginning with finite chains.
Restrict \(\Phi_0\) to a finite interval \(\Lambda\) and add a self-adjoint operator \(K_\partial\) that may couple the two end regions with arbitrary strength (Figure~\ref{fig:sample}).
Write \(U\) for the remaining interior and \(U^c=\Z\setminus U\) for its complement.
Let \(H\) denote the resulting Hamiltonian and \(E_0\) its ground energy.
Fix \(0\le E_*<\gamma\) and put \(P=\1_{[E_0,E_0+E_*]}(H)\).
For every observable \(A\) supported on \(\varnothing\ne Y\subseteq U\), Corollary~\ref{cor:finite-chains} and \eqref{eq:interval-distance-sum} give
\begin{equation}
 \|P(A-\omega_0(A)\1)P\|
 \le C\|A\|\E^{-c\dist(Y,U^c)}.
 \label{eq:intro-finite-chain}
\end{equation}
The constants are independent of \(|Y|\), the chain length, the end regions and the boundary operator.
In particular, we may take \(Y\) to be the entire set of sites in \(U\) at distance at least \(D\) from \(U^c\), with an error at most \(C\|A\|\E^{-cD}\).

At \(E_*=0\), \eqref{eq:intro-finite-chain} gives a strong form of the principle that \emph{local perturbations perturb locally} (LPPL).
For \(E_*>0\) it covers arbitrary superpositions of eigenvectors in the window, irrespective of the level spacings.
Since \(\E^{-\I tH}\) leaves \(\operatorname{ran}P\) invariant, their local expectations deep inside \(U\) stay close to those of \(\omega_0\) for all times.

We derive \eqref{eq:intro-finite-chain} from Theorem~\ref{thm:periodic-chain}, which applies to any region \(U\subseteq\Z\), finite or infinite.
The interaction \(\Xi\) must agree with \(\Phi_0\) on all terms supported in \(U\).
We allow arbitrary terms supported in \(U^c\) and require \(\|\Xi(Z)-\Phi_0(Z)\|\le\|\Phi_0(Z)\|\) whenever \(Z\) meets both \(U\) and \(U^c\).
In particular, we may delete all terms crossing the boundary of \(U\).
Let \(L\ge0\) implement the dynamics of \(\Xi\) in a representation \(\pi\) of the spin algebra on \(\mathcal H\), and put \(P=\1_{[0,E_*]}(L)\).
By a state supported in this spectral subspace we mean a state \(\rho=\widehat\rho\circ\pi\), where \(\widehat\rho\) is any state on \(\mathcal B(\mathcal H)\) with \(\widehat\rho(P)=1\).
For every such \(\rho\) and every observable \(A\) supported on a finite set \(Y\subseteq U\), we obtain
\begin{equation}
 |\rho(A)-\omega_0(A)|
 \le C\|A\|\sum_{y\in Y}\E^{-c\dist(y,U^c)}.
 \label{eq:intro-local-determination}
\end{equation}
As in \cite[Theorem~3.5]{LPPLwindow}, \eqref{eq:intro-local-determination} also holds for every state \(\rho\) that satisfies the ground-state inequality for \(\Phi_0\) on operators supported in \(U\).
This inequality expresses that no excitation supported in \(U\) can lower the energy of \(\rho\).
Taking \(U=\Z\) shows that \(\omega_0\) is the only algebraic ground state.

We now turn to perturbations of the entire chain.
Let \(\mathcal V\) be an exponentially decaying interaction on \(\Z\), i.e., \(\|\mathcal V\|_{\mu,1}<\infty\) for some \(\mu>0\) (Section~\ref{sec:infinite-chains}).
The perturbation \(\mathcal V\) may break translation invariance.
We show that, for sufficiently small \(|\lambda|\), the \emph{bulk interaction} \(\Phi_\lambda\coloneqq\Phi_0+\lambda\mathcal V\) has a unique ground state \(\omega_\lambda\) whose GNS gap \(\gamma_\lambda\) satisfies
\[
 |\gamma_\lambda-\gamma|\le C|\lambda|\,\|\mathcal V\|_{\mu,1}.
\]
For each fixed \(0\le E_*<\gamma\) and \(0<\theta<1\), we obtain \eqref{eq:intro-finite-chain} and \eqref{eq:intro-local-determination} for \(\Phi_\lambda\) and \(\omega_\lambda\) with stretched-exponential decay \(\E^{-cr^\theta}\) in the distance \(r\) to \(U^c\), provided \(|\lambda|\) is sufficiently small.
The area law and dimension bound persist (Corollary~\ref{cor:entropy}).
Although the perturbation may split the lowest levels of chains with free ends, a uniform gap still separates them from the rest of the spectrum (Corollaries~\ref{cor:open-chain-gap} and~\ref{cor:open-chain-separation}).

\paragraph{The spin-one Heisenberg antiferromagnet.}
Haldane predicted a positive spectral gap for antiferromagnetic Heisenberg chains of integer spin and gapless excitations for half-integer spin \cite{Haldane81,Haldane83}.
For spin one, OpenAI \cite{Haldane} recently proved a uniform positive lower bound on the spectral gaps of even rings.
Tasaki \cite{TasakiCT} gives a shorter account of the analytic part of the proof.
Using the gap on even rings, he established both hypotheses of Theorem~\ref{thm:periodic-chain} for the infinite chain with \(m=1\) \cite[Theorem~2.1]{Tasaki}.

As Tasaki points out in \cite[Section~11]{Tasaki}, this makes \(\omega_0\) the only periodic ground state but leaves open whether nonperiodic ground states exist.
Our local determination theorem excludes such ground states.
We also prove that the Haldane gap is stable under weak, exponentially decaying perturbations (Corollary~\ref{cor:heisenberg}).
If the perturbation preserves spin rotations by \(\pi\) about the \(x\)- and \(z\)-axes, we show that the ground state stays in the Haldane phase.

Tasaki proved stretched-exponential convergence of local ground-state expectations to their bulk values on even rings \cite[Theorem~2.2]{Tasaki} and, using estimates from \cite{HaldaneField}, on odd open chains with a particular choice of equal magnetic fields at the two ends \cite[Theorem~2.3]{Tasaki}.
For chains with free ends, he proved convergence for all ground states without a quantitative rate \cite[Theorem~2.4]{Tasaki}.
For the unperturbed bulk interaction \(\Phi_0\), we obtain exponential decay of the boundary influence throughout every fixed low-energy window of width \(E_*<\gamma\), uniformly over all boundary interactions.

By the Marshall--Lieb--Mattis theorem, the ground space of the spin-one Heisenberg chain with free ends is a singlet for even lengths and a triplet for odd lengths.
We prove that the difference between the lowest singlet and triplet energies is exponentially small in the chain length, as suggested by Kennedy's numerical results \cite{Kennedy90}.
Thus at least four states become asymptotically degenerate at the ground energy.
The proof compares chains of opposite parity at fixed total spin by inserting three spins in a singlet state (Section~\ref{sec:spin-open}).

The gaps on even and odd rings converge to the same bulk gap \(\gamma\), so Lu's lower bound for even rings \cite{Lu} implies that the gap exceeds \(0.0729\) on \emph{every} sufficiently long ring.

While this manuscript was being finalized, Goel posted a predominantly AI-generated preprint addressing ground-state uniqueness and convergence of the spectral gaps on rings for the spin-one Heisenberg antiferromagnet \cite{Goel26}.

\paragraph{Relation to earlier work.}
Koma and Nachtergaele \cite[Section~5]{KomaNachtergaele98} anticipated that uniqueness among periodic ground states should exclude additional ground states describing interfaces.
Matsui \cite{Matsui97} and Ogata \cite[Lemma~4.22 and Corollary~5.6]{Ogata17} proved uniqueness of the algebraic ground state for several classes of frustration-free spin chains, including the AKLT chain.
A stronger conclusion is that the ground-state inequality imposed only in a region \(U\) already determines local expectations up to small errors deep inside \(U\).
Yarotsky \cite[Theorem~2]{Yarotsky05} proved such a result for weak finite-range perturbations of onsite Hamiltonians with simple, uniformly gapped ground states.
Henheik, Teufel, and Wessel \cite[Theorem~3]{HTW22} used his estimate to prove LPPL for arbitrarily large perturbations outside~\(U\).

At positive temperatures, Adhikari, Henheik, Lemm, and Wessel \cite[Theorem~2.3]{AHLW26} compare local Gibbs expectations in nested volumes for weakly interacting spins.
They prove exponential decay of the boundary influence uniformly in temperature.
For weak perturbations of gapped free fermions, Becker, Singh, and Teufel \cite{BST26} used a quantum analogue of Dobrushin's comparison theorem to prove uniqueness and strong LPPL at all temperatures, including zero.

Several proofs of gap stability for frustration-free systems \cite{MichalakisZwolak13,MoonNachtergaele18,NSY24} assume that ground states of open subsystems agree up to small errors in the interior.
This condition, called local topological quantum order (LTQO), also enters proofs of LPPL \cite{BDDF,CMSB}.
Michalakis and Zwolak \cite[Section~8, p.~297]{MichalakisZwolak13} suggested extending LTQO to entire low-energy spectral subspaces.

Capel, M\"obus, and Schmidt-Brauns \cite[Theorem~I]{CMSB} prove LPPL with polynomial decay for frustration-free systems with long-range interactions in arbitrary dimension.
Their hypotheses include LTQO on subspaces that may contain low-energy boundary excitations \cite[Assumption~II]{CMSB}.

For periodic spin chains we \emph{derive} low-energy LTQO from the two assumptions on the infinite system, without requiring frustration freeness.
Even for fixed \(0<E_*<\gamma\), the error in \eqref{eq:intro-finite-chain} tends to zero exponentially with distance from the boundary, uniformly over the entire spectral subspace and all boundary operators.

For translation-invariant finite-range chains with a unique, uniformly gapped ground state on large rings, Li and Zou \cite[Theorem~3]{LiZou} proved gap stability under weak, possibly nonperiodic finite-range perturbations.
Our proof of stability of the infinite-volume gap builds on their lower bound on the energy per excited site.

\paragraph{Establishing the hypotheses.}
The periodicity of \(\Phi_0\) facilitates the proof of both hypotheses of Theorem~\ref{thm:periodic-chain}.
By the variational principle of Bratteli, Kishimoto, and Robinson \cite[Theorem~2]{BKR78}, the first hypothesis holds if \(\omega_0\) uniquely minimizes the energy per period among \(m\)-periodic states.
Once this is established, it suffices to prove a uniform spectral gap above a simple ground-state eigenvalue along a \emph{single} sequence of rings whose lengths are divisible by \(m\) and tend to infinity, as in \cite{Tasaki}.
Indeed, every limit point of the ring ground states is an \(m\)-periodic ground state and hence equals \(\omega_0\).
Passing to the limit in the gap inequality gives the same lower bound for the GNS gap.

Both hypotheses also hold for parent Hamiltonians of injective matrix product states \cite{FNW92}, including the AKLT chains of arbitrary integer spin \(S\ge1\) (Section~\ref{sec:chain-examples}).

\paragraph{Idea of the proof.}
As in our work on fermions \cite{LPPLwindow}, we prove local determination by bounding the probability of a bulk excitation near each site of \(U\).
To define these excitations, we use the quasi-local change of coordinates constructed by De Roeck, Fraas, and de O.~Carvalho \cite[Theorem~2.1]{DRFC}.
In these coordinates the bulk ground state \(\omega_0\) is a product of pure onsite states, the \emph{product vacuum}.
We detect an excitation at \(x\) by projecting the spin at \(x\) onto the orthogonal complement of its vacuum vector.
In the original chain this projection is a quasi-local observable near \(x\).
The gap assumption alone gives the same lower bound \(\gamma\) on the energy whether one site or many are excited.
Our key estimate is that the energy required to excite \(N\) sites is at least \(gN\) for a fixed \(g>0\), regardless of their positions.
Adapting an argument of Li and Zou \cite[Supplement, Theorem~VI.1]{LiZou} to the infinite chain, we prove \(gQ\le K_0\), where \(Q\) counts the excited sites and \(K_0\) is the GNS Hamiltonian of \(\omega_0\) with vacuum energy zero.

The bound \(gQ\le K_0\) implies that a state of low bulk energy can have only a few excitations on average.
If the expected number of excitations in a region is small, then the state is close to the product vacuum in that region.
The locality of the change of coordinates then allows us to compare local expectations in the original chain with those in \(\omega_0\).

A low-energy state of \(\Xi\), however, may have arbitrarily many bulk excitations outside \(U\).
We therefore develop a local version of this argument.
We estimate the energy released when we return the spins in an interval deep inside \(U\) to the vacuum.
If the interval contains an excitation, the bulk gap gives a lower bound \(\gamma\) on the energy released inside it, but the energy of terms crossing its ends may increase.
To bound the excitation probability at \(x\), we sum the energies released in the bulk system over all intervals of length \(n\), giving more weight to those near \(x\).
Each site belongs to \(n\) such intervals, but an interaction term of diameter \(d\) crosses the boundary of at most \(2d\) of them.
By choosing \(n\) large enough, we can therefore use \(gQ\le K_0\) to cover the cost at the ends with an arbitrarily small fraction of the energy released inside.
Since \(E_*<\gamma\), comparing the net energy released with the energy available in the window \([0,E_*]\) then forces the excitation probabilities to decay exponentially with distance from \(U^c\).

The bound \(gQ\le K_0\) also allows us to apply the spectral flow theorem \cite[Theorem~3.9(a)]{StabilityProduct} to transport \(\omega_0\) to \(\omega_\lambda\).
This provides product-vacuum coordinates for \(\omega_\lambda\), in which we prove stability of the bulk gap and extend the argument for local determination to the perturbed interaction \(\Phi_\lambda\).

\section{Setting and main results}
\label{sec:results}

\subsection{Interactions, dynamics and ground states}
\label{sec:infinite-chains}

At each site \(x\in\Z\) let \(\mathcal H_x\) be a finite-dimensional Hilbert space.
Fix an integer \(m\ge1\) such that \(\mathcal H_{x+m}=\mathcal H_x\) for all \(x\) and assume that the Hilbert space of one period has dimension at least two.
Put \(d_{\max}\coloneqq\max_{0\le i<m}\dim\mathcal H_i\).
Write \(X\Subset U\) if \(X\) is a finite subset of \(U\), allowing equality.
For \(X\Subset\Z\) put \(\mathcal H_X\coloneqq\bigotimes_{x\in X}\mathcal H_x\) and \(\A_X\coloneqq\mathcal B(\mathcal H_X)\), with \(\mathcal H_\varnothing=\C\) and \(\A_\varnothing=\C\1\).
We identify local observables with their extensions by the identity.
For any \(U\subseteq\Z\), let \(\A_U\) be the completion of \(\bigcup_{X\Subset U}\A_X\) in the operator norm.
Write \(\A\coloneqq\A_\Z\) for the spin algebra and \(\A_\loc\coloneqq\bigcup_{X\Subset\Z}\A_X\) for its local subalgebra.

We take distances and complements in \(\Z\) with \(d(x,y)=|x-y|\) and set \(\dist(X,\varnothing)=\infty\).
For \(r\ge0\) put \(X^{(r)}\coloneqq\{z\in\Z\,|\,\dist(z,X)\le r\}\).

An interaction \(\Phi\) assigns to each nonempty \(Z\Subset\Z\) a self-adjoint \(\Phi(Z)\in\A_Z\).
It has range at most \(R\) if \(\Phi(Z)=0\) whenever \(\diam Z>R\).
For \(\Lambda\Subset\Z\) the Hamiltonian with open ends is \(H^\Phi_\Lambda\coloneqq\sum_{Z\subseteq\Lambda}\Phi(Z)\), where sums over interaction terms always exclude the empty set.
We use the norms
\[
 \|\Phi\|_1\coloneqq\sup_x\sum_{Z\ni x}|Z|\|\Phi(Z)\|,\qquad
 \|\Phi\|_{\mu,\theta}\coloneqq\sup_x\sum_{Z\ni x}
        \E^{\mu(\diam Z)^\theta}\|\Phi(Z)\|
 \quad(\mu>0,\ 0<\theta\le1).
\]
Since \(|Z|\le1+\diam Z\), we can absorb any fixed power of \(|Z|\) by reducing \(\mu\).

For \(\|\Phi\|_1<\infty\), the interaction defines a dynamics \(\tau^\Phi\) with generator \(\I\overline{\delta_\Phi}\), where
\[
 \delta_\Phi(A)\coloneqq\sum_Z[\Phi(Z),A]\qquad(A\in\A_\loc).
\]
The commutator sum converges absolutely in norm and \(\A_\loc\) is a core for the generator.
The finite-volume evolutions \(\E^{\I t H_\Lambda^\Phi}A\E^{-\I t H_\Lambda^\Phi}\) converge in norm to \(\tau_t^\Phi(A)\) as \(\Lambda\nearrow\Z\), uniformly on compact time intervals.
For a proof of these standard facts under the sole assumption \(\|\Phi\|_1<\infty\), see \cite[proof of Proposition~2.1]{LPPLwindow}.
The argument carries over directly to spin systems since observables with disjoint supports commute.

A state \(\rho\) on \(\A\) is a \emph{local ground state of \(\Phi\) in \(U\)} if
\begin{equation}
 \operatorname{Re}\rho(A^*\delta_\Phi(A))\ge0
 \qquad(A\in\A_X,\ X\Subset U).
 \label{eq:LG}
\end{equation}
We denote the set of these states by \(\LG_\Phi(U)\).
We call \(\rho\) a \emph{ground state} of \(\Phi\) if \(\rho\in\LG_\Phi(\Z)\).
For a local unitary \(A\) the left side is the change in energy,
\[
 \rho(A^*\delta_\Phi(A))
 =\lim_{\Lambda\nearrow\Z}\rho\bigl(A^*H_\Lambda^\Phi A-H_\Lambda^\Phi\bigr).
\]
By the core property and \cite[Lemma~2.2]{LPPLwindow}, condition~\eqref{eq:LG} for \(U=\Z\) agrees with the usual algebraic ground-state condition.

A \emph{positive-energy representation} of \(\tau^\Phi\) consists of a unital \(*\)-representation \(\pi\) of \(\A\) on a Hilbert space \(\mathcal H\) and a self-adjoint operator \(L\ge0\) such that
\[
 \pi(\tau_t^\Phi(A))=\E^{\I tL}\pi(A)\E^{-\I tL}\qquad(A\in\A,\ t\in\R).
\]
One may shift any implementing Hamiltonian bounded from below so that \(\inf\spec L=0\).
For a projection \(P\) on the representation space \(\mathcal H\) of \(\pi\), we say that a state \(\rho\) is supported on \(\operatorname{ran}P\) if \(\rho=\widehat\rho\circ\pi\) for some state \(\widehat\rho\) on \(\mathcal B(\mathcal H)\) with \(\widehat\rho(P)=1\).

In the GNS representation \((\pi,\mathcal H,\Omega)\) of a ground state, the canonical Hamiltonian \(K\ge0\) satisfies \(K\Omega=0\) and
\[
 K\pi(A)\Omega=\pi(\delta_\Phi(A))\Omega\qquad(A\in\A_\loc).
\]
If \(\|\Phi\|_{\mu,\theta}<\infty\), the local vectors \(\pi(\A_\loc)\Omega\) form an operator core and hence a form core for \(K\) \cite[Lemma~A.6 and Section~10]{StabilityProduct}.

\subsection{The main theorem and its application to finite chains}
\label{sec:modified}

Write \(T_{jm}\) for translation by \(jm\) sites, \(j\in\Z\).
An interaction \(\Phi_0\) has period \(m\) if \(\Phi_0(Z+m)=T_m(\Phi_0(Z))\) for every nonempty \(Z\Subset\Z\).
For an interaction \(\mathcal V\) on \(\Z\) and \(\lambda\in\R\), we call \(\Phi_\lambda=\Phi_0+\lambda\mathcal V\) the \emph{bulk interaction}.

\begin{definition}[Agreement of interactions in a region]
\label{def:agreement}
Let \(U\subseteq\Z\).
We say that an interaction \(\Xi\) with \(\|\Xi\|_1<\infty\) \emph{agrees with \(\Phi_\lambda\) in \(U\)} if
\[
 \begin{aligned}
  \Xi(Z)&=\Phi_\lambda(Z)
    &&\text{if } Z\subseteq U,\\
  \|\Xi(Z)-\Phi_\lambda(Z)\|&\le\|\Phi_0(Z)\|+|\lambda|\|\mathcal V(Z)\|
    &&\text{if } Z\cap U\ne\varnothing \text{ and } Z\cap U^c\ne\varnothing .
 \end{aligned}
 \tag*{\(\diamond\)}
\]
\end{definition}

We allow arbitrary terms supported in \(U^c\).
For example, we may restrict \(\Phi_\lambda\) to any finite \(\Lambda\supseteq U\) and add an arbitrary self-adjoint operator supported in \(\Lambda\setminus U\), as in Corollary~\ref{cor:finite-chains}.

We prove exponential local determination for \(\Phi_0\) in every fixed energy window below the bulk gap.
For weak, exponentially decaying perturbations we bound the change in the bulk gap and prove local determination with stretched-exponential decay.

\begin{theorem}[Local determination and stability of the bulk gap]
\label{thm:periodic-chain}
Let \(\Phi_0\) be a finite-range interaction of period \(m\) on \(\Z\) with exactly one \(T_m\)-invariant ground state \(\omega_0\).
Assume that zero is a simple eigenvalue of the GNS Hamiltonian \(K_0\) of \(\omega_0\) and that
\[
 \gamma\coloneqq\inf\bigl(\spec K_0\setminus\{0\}\bigr)>0.
\]
Fix \(\mu>0\).
For \(\mathcal V=0\) we take both coupling thresholds below to be infinite.

\begin{enumerate}[label=\textup{\arabic*.},leftmargin=*,itemsep=5pt]
\item \textup{\textbf{Uniqueness, ground-state transport and stability of the gap.}}
There exist constants \(c_{\mathrm{gap}},C_{\mathrm{gap}}>0\) such that for every interaction \(\mathcal V\) with \(\|\mathcal V\|_{\mu,1}<\infty\) and every \(\lambda\) satisfying
\[
 |\lambda|\le\lambda_{\mathrm{gap}}\coloneqq\frac{c_{\mathrm{gap}}}{\|\mathcal V\|_{\mu,1}},
\]
the bulk interaction \(\Phi_\lambda=\Phi_0+\lambda\mathcal V\) has a unique algebraic ground state \(\omega_\lambda\).
Its GNS Hamiltonian \(K_\lambda\) has a simple eigenvalue at zero, and its spectral gap \(\gamma_\lambda\coloneqq\inf\bigl(\spec K_\lambda\setminus\{0\}\bigr)\) satisfies
\[
 |\gamma_\lambda-\gamma|\le C_{\mathrm{gap}}|\lambda|\,\|\mathcal V\|_{\mu,1}<\gamma .
\]
In particular, every ground state of \(\Phi_0\) coincides with \(\omega_0\).

For each such \(\mathcal V\) there exist quasi-local automorphisms \(\alpha_s\) of \(\A\) and a generating interaction \(\eta_s\) such that for \(|s|\le\lambda_{\mathrm{gap}}\)
\begin{equation}
 \omega_s=\omega_0\circ\alpha_s,\qquad
 \alpha_0=\mathrm{id},\qquad
 \partial_s\alpha_s(A)=\I\alpha_s(\delta_{\eta_s}(A))
 \quad(A\in\A_\loc).
 \label{eq:ground-state-transport}
\end{equation}
The map \(s\mapsto\alpha_s(A)\) is norm-continuous for every \(A\in\A\).
The terms of \(\eta_s\) depend continuously on \(s\), and \(\sup_{|s|\le\lambda_{\mathrm{gap}}}\|\eta_s\|_{a,1/2}<\infty\) for some \(a>0\).

\item \textup{\textbf{Low-energy states.}}
Fix any \(0\le E_*<\gamma\) and \(0<\theta<1\).
There exist constants \(c,C>0\) and \(0<c_{\mathrm{wc}}\le c_{\mathrm{gap}}\) such that the following holds for every interaction \(\mathcal V\) with \(\|\mathcal V\|_{\mu,1}<\infty\) and every \(\lambda\) satisfying
\[
 |\lambda|\le\lambdaWC\coloneqq\frac{c_{\mathrm{wc}}}{\|\mathcal V\|_{\mu,1}} .
\]
The bulk gap satisfies
\[
 \gamma_\lambda\ge\gamma-C_{\mathrm{gap}}|\lambda|\,\|\mathcal V\|_{\mu,1}
>E_* .
\]
Fix \(U\subseteq\Z\) and let \(\Xi\) be any interaction that agrees with \(\Phi_\lambda\) in \(U\).
Consider any positive-energy representation \((\pi,L)\) of \(\tau^\Xi\) on \(\mathcal H\) and put \(P\coloneqq\1_{[0,E_*]}(L)\).
For every nonempty \(Y\Subset U\) and every \(A\in\A_Y\),
\begin{equation}
 \|P(\pi(A)-\omega_\lambda(A)\1)P\|
 \le C\|A\|\sum_{y\in Y}\E^{-c\dist(y,U^c)^\theta}.
 \label{eq:target-low-energy}
\end{equation}

\smallskip
\noindent\textup{\textbf{Unperturbed chain.}}
For \(\lambda=0\) and every \(0\le E_*<\gamma\), we obtain exponential decay in \eqref{eq:target-low-energy} with \(\theta=1\) and constants \(c,C\) depending only on \(\Phi_0\) and \(E_*\).

\item \textup{\textbf{Local ground states.}}
Let \(\mathcal V\) and \(\lambda\) be as in part~2.
For every \(U\subseteq\Z\), nonempty \(Y\Subset U\) and \(A\in\A_Y\),
\begin{equation}
 \sup_{\rho\in\LG_{\Phi_\lambda}(U)}
 |\rho(A)-\omega_\lambda(A)|
 \le C\|A\|\sum_{y\in Y}\E^{-c\dist(y,U^c)^\theta}
 \label{eq:target-local}
\end{equation}
with the same constants \(c,C\) and exponent \(\theta\) as in \eqref{eq:target-low-energy}.
For \(\lambda=0\) we may again take \(\theta=1\).
\end{enumerate}
\end{theorem}

We prove Theorem~\ref{thm:periodic-chain} in Section~\ref{sec:proof}.

\begin{samepage}
\begin{corollary}[Low-energy states of finite chains]
\label{cor:finite-chains}
Let \(\Phi_\lambda,E_*,\theta,c,C\) be as in part~2 of Theorem~\ref{thm:periodic-chain}, allowing \(\theta=1\) when \(\lambda=0\).
Given \(\Lambda\Subset\Z\), a nonempty set \(U\subseteq\Lambda\) and any self-adjoint \(K_\partial\in\A_{\Lambda\setminus U}\), put
\[
 H\coloneqq H_\Lambda^{\Phi_\lambda}+K_\partial,\qquad
 E_0\coloneqq\min\spec H,\qquad
 P\coloneqq\1_{[E_0,E_0+E_*]}(H).
\]
For every nonempty \(Y\subseteq U\) and every \(A\in\A_Y\),
\begin{equation}
 \|P(A-\omega_\lambda(A)\1)P\|
 \le C\|A\|\sum_{y\in Y}\E^{-c\dist(y,U^c)^\theta}.
 \label{eq:interval-target}
\end{equation}
\end{corollary}
\end{samepage}

\begin{proof}
To define \(\Xi\), delete all terms of \(\Phi_\lambda\) meeting \(\Lambda^c\) and add \(K_\partial\) on \(\Lambda\setminus U\) (omitting the scalar \(K_\partial\) if \(U=\Lambda\)).
Then \(\Xi\) agrees with \(\Phi_\lambda\) in \(U\).
In a tensor product representation with the spins of \(\Lambda\) in the first factor, \(L=(H-E_0\1)\otimes\1\) implements \(\tau^\Xi\) and \(\1_{[0,E_*]}(L)=P\otimes\1\).
Applying \eqref{eq:target-low-energy} in this representation gives \eqref{eq:interval-target}.
\end{proof}

When \(U\) is an interval, we can bound the sums in \eqref{eq:target-low-energy}, \eqref{eq:target-local}, and \eqref{eq:interval-target} in terms of \(D=\dist(Y,U^c)\) alone (Figure~\ref{fig:sample}).
At most two sites of \(U\) lie at each finite distance from \(U^c\), so for every \(0<c'<c\),
\begin{equation}
 \label{eq:interval-distance-sum}
 \sum_{y\in Y}\E^{-c\dist(y,U^c)^\theta}
 \le 2\sum_{d\ge D}\E^{-c d^\theta}
 \le 2\E^{-c'D^\theta}\sum_{d\ge1}\E^{-(c-c')d^\theta}.
\end{equation}

If \(\mathcal V\) is periodic and of finite range, we can treat \(\Phi_\lambda\) itself as an unperturbed interaction at small nonzero coupling.
Choose a multiple \(m'\) of \(m\) that is a period of \(\mathcal V\).
For \(|\lambda|\le\lambda_{\mathrm{gap}}\), part~1 of Theorem~\ref{thm:periodic-chain} gives a unique gapped ground state \(\omega_\lambda\) of \(\Phi_\lambda\).
Since translation by \(m'\) preserves \(\Phi_\lambda\), uniqueness implies \(\omega_\lambda\circ T_{m'}=\omega_\lambda\).
Corollary~\ref{cor:finite-chains} then gives exponential decay in \eqref{eq:interval-target} for every \(0\le E_*<\gamma_\lambda\).
For chains with free ends, fix both endpoints modulo \(m'\).
By part~1 of Corollary~\ref{cor:open-chain-separation}, the ordered excitation energies truncated at any \(0<E_+<\gamma_\lambda\) converge exponentially with the chain length.
The constants in both estimates may depend on \(\Phi_\lambda\).

\begin{figure}[htbp]
\centering
\begin{tikzpicture}[lattice diagram,x=.435cm,y=1cm]
 \node at (-4,.7) {Field};
 \node at (21,.7) {Energy};
 \node at (26.4,.7) {Density in \(I\)};
 \draw[black!75] (1.5,.51)--(1.5,.7)--node[fill=white,inner sep=2pt]{\(I\)}(14.5,.7)--(14.5,.51);
 \foreach \y/\first/\last in {0/2/14,-1/7/9}{
  \begin{scope}[shift={(0,\y)}]
   \fill[latticeorange!12,rounded corners=2pt] (\first-.5,-.35) rectangle (\last+.5,.35);
   \draw[black!35] (-.45,0)--(16.45,0);
   \node at (-1.1,0) {\(\cdots\)};
   \node at (17.1,0) {\(\cdots\)};
   \foreach \x in {0,...,16}{
    \pgfmathtruncatemacro{\downspin}{\x>=\first && \x<=\last}
    \ifnum\downspin=1
     \draw[->,>=stealth,latticeorange!92!black,line width=1pt] (\x,.24)--(\x,-.24);
    \else
     \draw[->,>=stealth,latticeblue!88!black,line width=1pt] (\x,-.24)--(\x,.24);
    \fi
   }
   \draw[black!85,line width=.9pt] (\first-.5,-.35)--(\first-.5,.35) (\last+.5,-.35)--(\last+.5,.35);
  \end{scope}
 }
 \node at (-4,0) {\(0\)};
 \node at (-4,-1) {\(h>0\)};
 \node at (21,0) {\(2\)};
 \node at (21,-1) {\(2+3h\)};
 \node at (26.4,0) {\(1\)};
 \node at (26.4,-1) {\(3/|I|\)};
\end{tikzpicture}
\caption{Two spin configurations in the Ising chain, with energies measured from the all-up vacuum.
At zero field each of the two domain walls (vertical bars) costs one unit of energy, independently of the length of \(I\).
With the additional field \(h\sum_x(\1-Z_x)/2\), \(h>0\), reversing \(k\ge1\) spins costs at least \(2+kh\), with equality when they form an interval.
At energy \(2+3h\) at most three spins can then be reversed, so their density in \(I\) tends to zero as \(|I|\to\infty\).}
\label{fig:ising-density}
\end{figure}
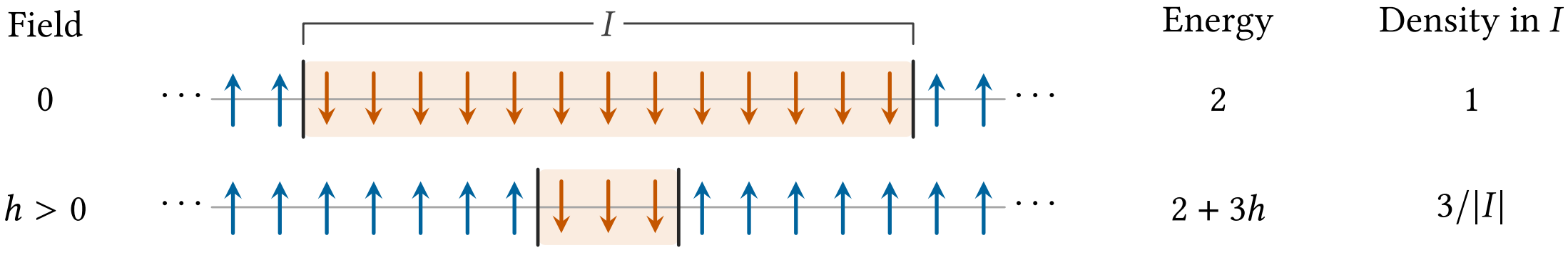

\paragraph{The GNS gap alone does not imply local determination.}
For the ferromagnetic Ising interaction \(\Phi_0(\{j,j+1\})=(\1-Z_jZ_{j+1})/2\), with \(Z_j\) the Pauli \(z\)-matrix, the all-up and all-down states are both translation-invariant ground states with GNS gap \(2\).
In either GNS representation the configurations with finitely many reversed spins form an eigenbasis, with energy equal to the number of domain walls.
Every nonempty finite set of reversed spins creates at least two walls, and an interval creates exactly two (Figure~\ref{fig:ising-density}).
On an open chain the all-up and all-down states are both ground states.
Their expectations of \(Z_j\) differ by two even at the center of the chain, so no estimate of the form \eqref{eq:interval-target} can hold uniformly in the chain length.
The dimension bound in Corollary~\ref{cor:entropy} also fails.
For \(1\le E_*<2\), the spectral subspace of an open chain of length \(L\) for \([0,E_*]\) has dimension \(2L\), since it is spanned by the two ground configurations and the \(2(L-1)\) configurations with one domain wall.

Adding the onsite term \(h(\1-Z_j)/2\) at each site, with \(h>0\), makes the all-up state the unique ground state.
Reversing \(k\) consecutive spins now costs \(2+kh\), so the GNS gap is \(2+h\), whereas the energy per reversed spin tends to \(h\) as \(k\to\infty\).

\paragraph{Even uniqueness and a GNS gap do not imply local determination.}
Li and Zou \cite[Supplement, Section~II, in particular Proposition~II.2]{LiZou} constructed a nonperiodic nearest-neighbor chain with a unique ground state and a GNS gap of \(2\).
They showed that arbitrarily weak onsite perturbations can close this gap.
From their energy formula \cite[Supplement, Eq.~(17)]{LiZou} we also see that the local determination estimate \eqref{eq:target-local} fails even for the unperturbed chain. 
Thus our local determination theorem does not extend to nonperiodic chains without further assumptions.

\subsection{The Haldane chain and parent Hamiltonians of matrix product states}
\label{sec:chain-examples}

Haldane's prediction of a spectral gap in the spin-one Heisenberg antiferromagnet inspired much of the subsequent work on quantum spin chains, including the construction of the AKLT model \cite{AKLT}.

\begin{corollary}[Spin-one Heisenberg antiferromagnet]
\label{cor:heisenberg}
Let \(\Phi_0(\{j,j+1\})=\mathbf S_j\cdot\mathbf S_{j+1}\) on \(\Z\), where \(\mathbf S_j=(S_j^x,S_j^y,S_j^z)\) denotes the spin-one operators at \(j\), and set all other terms to zero.
\begin{enumerate}[label=\textup{\arabic*.},ref=\arabic*,leftmargin=*]
\item The infinite chain has a unique algebraic ground state, with GNS gap \(\gamma\ge0.072901771\).
\item On rings of even and odd length, the difference between the two lowest eigenvalues, counted with multiplicity, converges to \(\gamma\).
In particular, the gap exceeds \(0.0729\) on every sufficiently long ring.
\item \label{it:singlet-triplet}There exist \(c,C>0\) such that on every chain of length \(L\ge2\) with free ends, the lowest energies \(E_{\mathrm s}(L)\) and \(E_{\mathrm t}(L)\) in the sectors of total spin zero and one satisfy
\begin{equation}
 \big|E_{\mathrm s}(L)-E_{\mathrm t}(L)\big|\le C\E^{-cL}.
 \label{eq:singlet-triplet}
\end{equation}
\item For \(\lambda=0\) and every \(0\le E_*<\gamma\), in particular for \(E_*=0.0729\), \eqref{eq:interval-target} holds with \(\theta=1\) on finite chains, uniformly in \(K_\partial\).
\item Fix \(\mu>0\) and let \(\mathcal V\) be an interaction with \(\|\mathcal V\|_{\mu,1}<\infty\).
For \(|\lambda|\le\lambda_{\mathrm{gap}}\) the ground state remains unique and \(|\gamma_\lambda-\gamma|\le C_{\mathrm{gap}}|\lambda|\,\|\mathcal V\|_{\mu,1}\).
For each \(0\le E_*<\gamma\) and \(0<\theta<1\), the local determination estimates \eqref{eq:target-low-energy} and \eqref{eq:target-local} hold for \(|\lambda|\le\lambdaWC\), with the thresholds of Theorem~\ref{thm:periodic-chain}.
\item \label{it:ogata}If, in addition, \(\mathcal V\) is invariant under spin rotations by \(\pi\) about the \(x\)- and \(z\)-axes, the Ogata index of \(\omega_\lambda\) equals \(-1\) throughout \(|\lambda|\le\lambda_{\mathrm{gap}}\).
\end{enumerate}
\end{corollary}

\begin{proof}
Using the gap bound for even rings in \cite{Haldane}, Tasaki \cite[Theorem~2.1 and Eq.~(2.12)]{Tasaki} proved that the chain has exactly one translation-invariant ground state \(\omega_0\) and that its GNS Hamiltonian has a positive gap above the simple eigenvalue at zero.
Theorem~\ref{thm:periodic-chain} with \(m=1\) gives uniqueness and stability, and Corollary~\ref{cor:finite-chains} gives \eqref{eq:interval-target}.
Corollary~\ref{cor:periodic-gaps} below gives convergence of the gaps along all ring lengths.
Lu's estimate \cite[Supplement, Eq.~(S36)]{Lu} gives a gap greater than \(0.072901771\) for even lengths \(L\ge36\).
Taking the limit along even lengths gives the lower bound on \(\gamma\), and \eqref{eq:ring-gap-limit} then gives the bound for all sufficiently large lengths.

We prove \eqref{eq:singlet-triplet} in Section~\ref{sec:spin-open} by comparing open chains of lengths \(L\) and \(L+3\).

\emph{Stability of the Ogata index.}
Using the estimates in \cite{HaldaneField}, Tasaki \cite[Proposition~2.4 and Corollary~2.5]{TasakiIndices} proved that the twist and Ogata indices both equal \(-1\) for a subsequential limit of ground states on odd open chains with equal boundary fields.
His convergence theorem \cite[Theorem~2.3]{Tasaki} identifies this limit with \(\omega_0\).

Let \(G\cong\Z_2\times\Z_2\) be the group generated by the two rotations in part~\ref{it:ogata} and write \(\zeta_h\) for the action of \(h\in G\) on \(\A\).
Along the uniformly gapped path \(s\mapsto\Phi_s\) from \(0\) to \(\lambda\), uniqueness implies \(\omega_s\circ\zeta_h=\omega_s\).
Averaging the generator of the spectral flow over \(G\) leaves the evolution of the states \(\omega_s\) unchanged.
Indeed, applying \eqref{eq:ground-state-transport} to \(\zeta_h^{-1}(A)\) and averaging over \(G\) gives
\[
 \partial_s\omega_s(A)=\I\omega_s(\delta_{\eta_s^G}(A)),\qquad
 \eta_s^G(Z)\coloneqq\frac{1}{|G|}\sum_{h\in G}\zeta_h(\eta_s(Z)).
\]
Let \(\alpha_s^G\) be the flow generated by \(\eta_s^G\) with \(\alpha_0^G=\mathrm{id}\).
For local \(A\), the inverse flow satisfies \(\partial_s B_s=-\I\overline{\delta_{\eta_s^G}}(B_s)\) with \(B_s=(\alpha_s^G)^{-1}(A)\).
By the Lieb--Robinson bound, we can approximate \(B_s\) on successive neighborhoods of the support of \(A\) with errors that decay stretched-exponentially in the radius, uniformly in \(s\) (Section~\ref{sec:vacuum-map}).
Since \(\|\delta_{\eta_s^G}(B)\|\le 2|X|\|\eta_s^G\|_1\|B\|\) for \(B\in\A_X\), the series of successive differences still converges absolutely and uniformly after applying \(\delta_{\eta_s^G}\).
We may therefore differentiate \(\omega_s(B_s)\) to obtain
\[
 \frac{\dd}{\dd s}\omega_s(B_s)
 =\I\omega_s\bigl(\overline{\delta_{\eta_s^G}}(B_s)\bigr)+\omega_s(\partial_s B_s)=0 .
\]
Thus \(\omega_\lambda=\omega_0\circ\alpha_\lambda^G\).

We now follow the argument of de O.~Carvalho, De Roeck, and Jappens \cite[proof of Proposition~3.10]{CDJ25}.
Fix a cut and write \(\chi_s\) for the product of the two half-chain flows obtained by deleting the terms of \(\eta_s^G\) that cross the cut.
By part~1 of Theorem~\ref{thm:periodic-chain}, the sum \(D_s^\partial\) of these terms converges absolutely in norm, uniformly in \(s\).
Indeed, the sum of the norms of the crossing terms with leftmost site at distance \(r\) from the cut is at most \(C\E^{-a\sqrt r}\).
The flow \(\alpha_s^G\circ\chi_s^{-1}\) is generated by the bounded operator \(\alpha_s^G(D_s^\partial)\) and hence is inner.
It follows that the GNS representation \(\pi_{\omega_\lambda}\) on the full chain is unitarily equivalent to \(\pi_{\omega_0}\circ\chi_\lambda\).
Since \(\chi_\lambda\) maps each half-chain algebra onto itself, this unitary equivalence also implies that \(\omega_\lambda\) inherits the split property from \(\omega_0\).

In \(\pi_{\omega_0}\), let \(V_x,V_z\) implement the two rotations on the right half of the chain alone.
The Ogata index \cite[Definition~1.7]{Ogata21} is the sign in \(V_zV_xV_z^*V_x^*=\pm\1\) \cite[Eqs.~(2.7)--(2.9)]{TasakiIndices}.
Since \(\chi_\lambda\) commutes with both right half-chain rotations, the same \(V_x,V_z\) implement them in \(\pi_{\omega_0}\circ\chi_\lambda\).
Thus \(V_zV_xV_z^*V_x^*=-\1\) in both representations.
\end{proof}

For example, the onsite anisotropies \(D_j(S_j^z)^2\) preserve both rotations for all real \(D_j\).
Part~\ref{it:ogata} applies whenever \(\sup_j|D_j|\) is sufficiently small.
For constant \(D_j=D\), Tasaki \cite[Theorem~2.1]{Tasaki} also proves both hypotheses of Theorem~\ref{thm:periodic-chain} for sufficiently small \(|D|\), with a possibly different gap.

\emph{Parent Hamiltonians of injective matrix product states.}
For these Hamiltonians, frustration freeness allows us to establish the two hypotheses of Theorem~\ref{thm:periodic-chain} directly.
Let \(\omega_0\) be a translation-invariant injective matrix product state.
Its parent Hamiltonian is the sum of translates of the projection \(p\) onto the kernel of its density matrix on a sufficiently long interval.
Fannes, Nachtergaele, and Werner \cite[Theorem~5.7]{FNW92} prove that \(\omega_0\) is the unique state with zero expectation of every translate of \(p\).
They also show that the GNS Hamiltonian of \(\omega_0\) has a simple eigenvalue at zero and a spectral gap \(\gamma>0\) above it \cite[Theorem~6.4]{FNW92}.
By \cite[Theorem~2]{BKR78}, every translation-invariant ground state \(\rho\) minimizes the energy density \(\rho(p)\).
Since \(p\ge0\) and \(\omega_0(p)=0\), translation invariance gives \(\rho(T_j(p))=0\) for every \(j\in\Z\).
Hence \(\rho=\omega_0\), and Theorem~\ref{thm:periodic-chain} applies.
Cirac, Michalakis, P\'erez-Garc\'ia, and Schuch \cite[Theorem~11 and Corollary~12]{Cirac13} proved LTQO and gap stability for these parent Hamiltonians.

In particular, Theorem~\ref{thm:periodic-chain} applies to the standard AKLT chain for every integer spin \(S\ge1\).
In this case an interval of two sites suffices, and \(p\) projects onto the subspace of total spin greater than \(S\) \cite[Section~7.3, in particular Proposition~7.6]{FNW92}.
For the original spin-one chain \cite{AKLT}, we recover Matsui's uniqueness result \cite[Theorem~3.3]{Matsui97}.

On rings, Yarotsky \cite[Theorem~3]{Yarotsky06} proved gap stability for the spin-one AKLT chain under weak translation-invariant finite-range perturbations.
Szehr and Wolf \cite[Theorem~2 and Corollary~3]{SzehrWolf15} proved gap stability for a class of parent Hamiltonians of injective matrix product states under weak finite-range perturbations.

\subsection{Entropy bounds and the dimension of low-energy subspaces}
\label{sec:entropy}

We now use local determination to compare the von Neumann entropies of a low-energy state and the bulk ground state \(\omega_\lambda\) on the same finite set \(X\subseteq U\).
When \(U\) is an interval, the error decays with the distance from \(X\) to \(U^c\), independently of the size of \(X\).
For chains with free ends, this comparison gives an area law for every pure state in the low-energy window.
It also bounds the dimension of the low-energy subspace uniformly in the chain length.

Hastings \cite{Hastings07} proved an area law for the unique ground state of a gapped spin chain.
Matsui \cite{Matsui13} extended the argument to infinite chains, and Ukai \cite{Ukai25} gave a detailed proof in a more general setting.
Michalakis and Zwolak \cite[Corollary~4]{MichalakisZwolak13} derived an entropy bound from LTQO for frustration-free systems.
For low-energy states, Masanes \cite[Section~VII]{Masanes09} and Arad, Landau, Vazirani, and Vidick \cite[Theorem~5]{ALVV17} obtained entropy bounds under additional assumptions on the number of low-energy eigenvalues.

For a finite set \(X\), write \(\rho_X\) for the density matrix of \(\rho\) on \(X\) and \(S_\rho(X)=-\operatorname{Tr}(\rho_X\ln\rho_X)\) for its von Neumann entropy.

\begin{samepage}
\begin{corollary}[Interval entropy and dimension of the low-energy subspace]
\label{cor:entropy}
Fix \(\Phi_0,\mu,E_*,\theta\) as in part~2 of Theorem~\ref{thm:periodic-chain}.
There exist \(a,C>0\) such that the following bounds hold for every \(\mathcal V\) and \(\lambda\) allowed there.
For \(\lambda=0\) we may take \(\theta=1\), with \(a,C\) depending only on \(\Phi_0\) and \(E_*\).
\begin{enumerate}[label=\textup{\arabic*.},leftmargin=*,itemsep=5pt]
\item Suppose that \(U\) is an interval.
Let \(\rho\) be any state supported on \(\operatorname{ran}P\) in part~2 of Theorem~\ref{thm:periodic-chain} or in Corollary~\ref{cor:finite-chains}, or any local ground state \(\rho\in\LG_{\Phi_\lambda}(U)\).
For every nonempty finite set \(X\subseteq U\),
\begin{equation}
 \big|S_\rho(X)-S_{\omega_\lambda}(X)\big|
 \le C\E^{-a\dist(X,U^c)^\theta}.
 \label{eq:entropy-interval}
\end{equation}
If \(X\) is an interval, then also
\[
 \max\{S_\rho(X),S_{\omega_\lambda}(X)\}\le C .
\]
\item In Corollary~\ref{cor:finite-chains}, suppose that \(U\) is an interval.
Then the spectral projection \(P=\1_{[E_0,E_0+E_*]}(H)\) satisfies
\begin{equation}
 \operatorname{rank}P\le \E^C\dim\mathcal H_{\Lambda\setminus U}.
 \label{eq:window-dimension}
\end{equation}
\end{enumerate}
\end{corollary}
\end{samepage}

\begin{proof}
We first prove \eqref{eq:entropy-interval} for an arbitrary nonempty finite set \(X\subseteq U\).
We compare the entropies of \(\rho\) and \(\omega_\lambda\) on successively larger subsets of \(X\), adding one site at a time.
To make the errors summable independently of the size of \(X\), we start with the sites farthest from \(U^c\).

Order the sites \(x_1,\ldots,x_{|X|}\) of \(X\) by nonincreasing distance from \(U^c\) and put \(X_j=\{x_1,\ldots,x_j\}\), \(X_0=\varnothing\).
Since \(\dist(X_j,U^c)=\dist(x_j,U^c)\), the local determination estimates \eqref{eq:target-low-energy}--\eqref{eq:interval-target} and the sum in \eqref{eq:interval-distance-sum} give
\[
 \varepsilon_j\coloneqq\tfrac12\|\rho_{X_j}-(\omega_\lambda)_{X_j}\|_1
 =\tfrac12\sup_{\substack{A\in\A_{X_j}\\\|A\|\le1}}|\rho(A)-\omega_\lambda(A)|
 \le C_1\E^{-a_1\dist(x_j,U^c)^\theta}.
\]
The increment \(S_\rho(X_j)-S_\rho(X_{j-1})\) is the conditional entropy \(S_\rho(x_j\mid X_{j-1})\).
The Alicki--Fannes inequality allows us to bound the change in this increment using only the dimension of the spin at \(x_j\) and the trace distance \(\varepsilon_j\).
We use Winter's version \cite[Lemma~2]{Winter16} to obtain
\[
 \big|S_\rho(x_j\mid X_{j-1})-S_{\omega_\lambda}(x_j\mid X_{j-1})\big|
 \le 2\varepsilon_j\ln d_{\max}
 +(1+\varepsilon_j)h_2\biggl(\frac{\varepsilon_j}{1+\varepsilon_j}\biggr)
 \le C_2\sqrt{\varepsilon_j}.
\]
Here \(h_2(t)=-t\ln t-(1-t)\ln(1-t)\) denotes the binary entropy for \(0\le t\le1\), with \(0\ln 0=0\).
The last inequality follows from \(0\le\varepsilon_j\le1\) and \(h_2(t)=O(\sqrt t)\) as \(t\searrow0\).
Summing over \(j\) and using \eqref{eq:interval-distance-sum} again, we obtain
\[
 \big|S_\rho(X)-S_{\omega_\lambda}(X)\big|
 \le C_2\sqrt{C_1}\sum_{x\in X}\E^{-(a_1/2)\dist(x,U^c)^\theta}
 \le C_3\E^{-a\dist(X,U^c)^\theta}.
\]

Suppose now that \(X\) is an interval.
To bound \(S_{\omega_\lambda}(X)\), take \(\Lambda=U=X\) and \(K_\partial=0\) in Corollary~\ref{cor:finite-chains}.
Choosing a pure ground state of \(H_X^{\Phi_\lambda}\) in the entropy comparison gives \(S_{\omega_\lambda}(X)\le C_3\), since this state has entropy zero on \(X\).
For the original state \(\rho\) we therefore have \(S_\rho(X)\le S_{\omega_\lambda}(X)+C_3\le 2C_3\), proving part~1 with \(C=2C_3\).

Finally, in Corollary~\ref{cor:finite-chains} take \(\rho=P/\operatorname{rank}P\).
By subadditivity and the entropy bound in part~1 with \(X=U\),
\[
 \ln\operatorname{rank}P=S_\rho(\Lambda)
 \le S_\rho(U)+S_\rho(\Lambda\setminus U)
 \le C+\ln\dim\mathcal H_{\Lambda\setminus U}.
\]
This proves \eqref{eq:window-dimension}.
\end{proof}

If \(U\) is obtained from the interval \(\Lambda\) by deleting at most \(w\) sites at each end, then \eqref{eq:window-dimension} gives \(\operatorname{rank}P\le\E^C d_{\max}^{2w}\), uniformly in the chain length and the boundary operator.
By Corollary~\ref{cor:heisenberg}, this bound applies to the spin-one Heisenberg antiferromagnet for every fixed \(0\le E_*<\gamma\), in particular for \(E_*=0.0729\).

The dependence on \(\dim\mathcal H_{\Lambda\setminus U}\) in \eqref{eq:window-dimension} is optimal, although we have not optimized the prefactor \(\E^C\).
To see this, consider the spin-\(\tfrac12\) chain with only onsite terms \(\Phi_0(\{x\})=(\1-Z_x)/2\).
For \(\lambda=0\) and \(K_\partial=-H_{\Lambda\setminus U}^{\Phi_0}\), all spins in \(U\) point up in every ground state, while those in \(\Lambda\setminus U\) are free.
The ground space therefore has dimension \(2^{|\Lambda\setminus U|}=\dim\mathcal H_{\Lambda\setminus U}\).

\subsection{Convergence and stability of excitation energies in open chains}
\label{sec:open-chains}

For open chains with free ends, Corollary~\ref{cor:entropy} bounds the number of eigenvalues in \([E_0,E_0+E_*]\), counted with multiplicity, uniformly in the chain length.
We first estimate how much these excitation energies can change under weak perturbations of the entire chain.
We then compare chains of different lengths to find a gap that persists both as the chain grows and under weak perturbations.

For a class of frustration-free open chains satisfying LTQO, Moon and Nachtergaele \cite[Theorem~3.11 and Proposition~3.12]{MoonNachtergaele18} proved stability of the gap above the ground space and of higher spectral gaps.
For perturbations confined to the interior, they also bounded the splitting of the ground-state eigenvalue in terms of the distance of the perturbation from the ends of the chain \cite[Lemma~3.13]{MoonNachtergaele18}.
For the open spin-one AKLT chain, Del~Vecchio, Fr\"ohlich, Pizzo, and Ranallo \cite{DFPR26} derived a first-order formula for the splitting of the four lowest eigenvalues under weak nearest-neighbor perturbations.

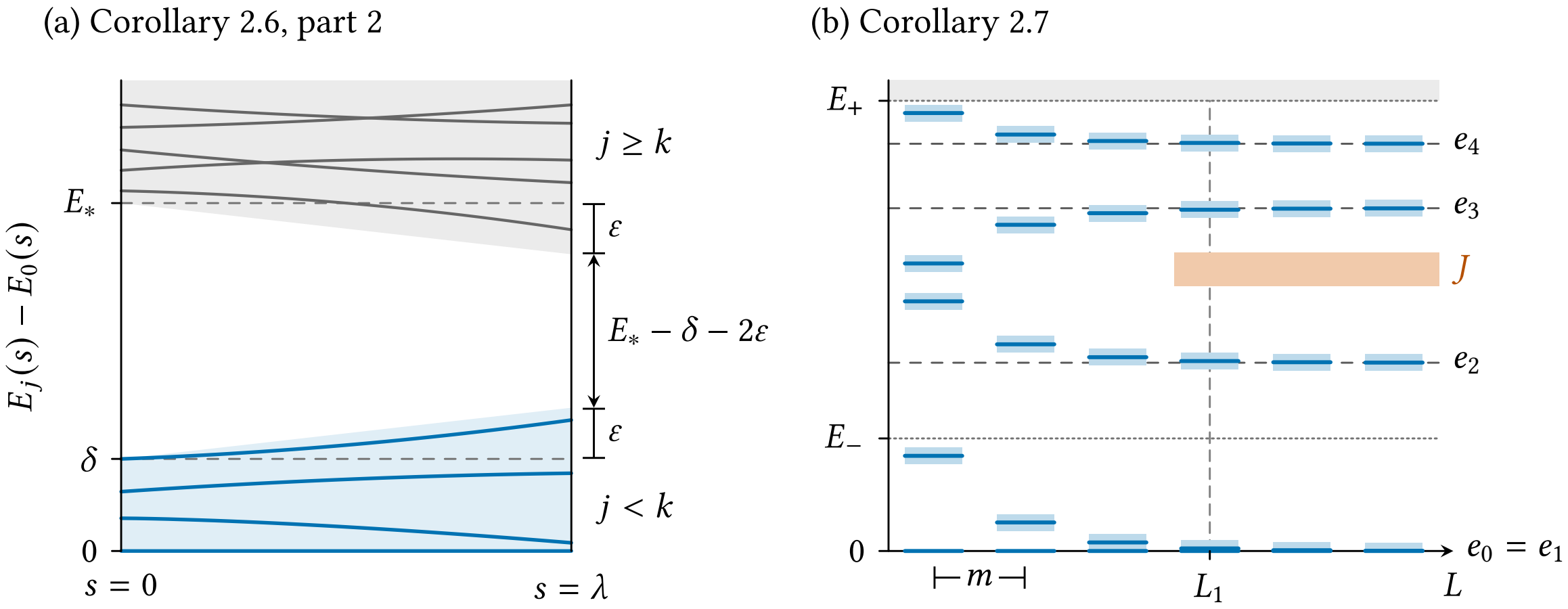
\begin{figure}[htbp]
\centering
\begin{tikzpicture}[lattice diagram,x=1cm,y=1cm,>=stealth]
 \begin{scope}
  \node[anchor=west] at (-.9,5.15) {(a) Corollary~\ref{cor:open-chain-gap}, part~2};
  \fill[latticeblue!12] (0,0)--(0,.9)--(4.4,1.4)--(4.4,0)--cycle;
  \fill[black!8] (0,3.4)--(4.4,2.9)--(4.4,4.6)--(0,4.6)--cycle;
  \draw[black!55,dashed] (0,.9)--(4.4,.9) (0,3.4)--(4.4,3.4);
  \draw[latticeblue,line width=1pt] (0,0)--(4.4,0);
  \draw[latticeblue,line width=1pt] plot[domain=0:4.4,samples=30] (\x,{.32-.24*(\x/4.4)^1.5});
  \draw[latticeblue,line width=1pt] plot[domain=0:4.4,samples=30] (\x,{.58+.3*(\x/4.4)-.12*(\x/4.4)^2});
  \draw[latticeblue,line width=1pt] plot[domain=0:4.4,samples=30] (\x,{.9+.16*(\x/4.4)+.22*(\x/4.4)^2});
  \foreach \a/\b/\c in {3.52/-.1/-.28,3.72/.3/-.2,3.92/-.42/.1,4.14/.1/.12,4.36/-.3/.12}{
   \draw[black!60,line width=.8pt] plot[domain=0:4.4,samples=30] (\x,{\a+\b*(\x/4.4)+\c*(\x/4.4)^2});}
  \draw (0,0)--(0,4.6) (4.4,0)--(4.4,4.6);
  \foreach \y/\l in {0/0,.9/\delta,3.4/E_*}{\draw (0,\y)--(-.09,\y) node[left] {\(\l\)};}
  \node[below] at (0,-.08) {\(s=0\)};
  \node[below] at (4.4,-.08) {\(s=\lambda\)};
  \node[rotate=90] at (-.95,2.3) {\(E_j(s)-E_0(s)\)};
  \draw[<->] (4.62,1.4)--node[right]{\(E_*-\delta-2\varepsilon\)}(4.62,2.9);
  \draw[|-|] (4.62,.9)--node[right]{\(\varepsilon\)}(4.62,1.4);
  \draw[|-|] (4.62,2.9)--node[right]{\(\varepsilon\)}(4.62,3.4);
  \node[right] at (4.5,.42) {\(j<k\)};
  \node[right] at (4.5,3.98) {\(j\ge k\)};
 \end{scope}
 \begin{scope}[shift={(7.50,0)}]
  \node[anchor=west] at (-.9,5.15) {(b) Corollary~\ref{cor:open-chain-separation}};
  \fill[black!8] (0,4.4) rectangle (5.38,4.6);
  \draw[black!55,densely dotted] (0,1.1)--(5.38,1.1) (0,4.4)--(5.38,4.4);
  \draw[black!50,densely dashed] (3.14,0)--(3.14,4.4);
  \fill[latticeorange!33] (2.79,2.585) rectangle (5.38,2.915);
  \node[right,latticeorange!85!black] at (5.38,2.75) {\(J\)};
  \foreach \y/\j in {1.84/2,3.35/3,3.98/4}{
   \draw[black!65,dashed] (0,\y)--(5.38,\y) node[right,black] {\(e_{\j}\)};}
  \draw[->] (0,4.6)--(0,0)--(5.52,0) node[below=2pt] {\(L\)};
  \node[right] at (5.51,0) {\(e_0=e_1\)};
  \foreach \y/\l in {0/0,1.1/E_-,4.4/E_+}{\draw (0,\y)--(-.09,\y) node[left] {\(\l\)};}
  \foreach \i in {0,...,5}{
   \pgfmathsetmacro{\xx}{.44+.90*\i}
   \pgfmathsetmacro{\err}{.30^\i}
   \foreach \y in {.93*\err,1.84+.60*\err,3.35-.54*\err,3.98+.30*\err}{
    \fill[latticeblue!26] (\xx-.28,{max(0,\y-.08)}) rectangle (\xx+.28,{\y+.08});
    \draw[latticeblue,line width=1.1pt] (\xx-.28,{\y})--(\xx+.28,{\y});}
   \draw[latticeblue,line width=1.1pt] (\xx-.28,0)--(\xx+.28,0);}
  \draw[|-|] (.44,-.26)--node[fill=white,inner sep=1.5pt]{\(m\)}(1.34,-.26);
  \draw (3.14,0)--(3.14,-.08) node[below]{\(L_1\)};
 \end{scope}
\end{tikzpicture}
\caption{Excitation energies of open chains (schematic).
(a)~At fixed length, the lowest \(k\) levels lie at or below \(\delta\) and the others at or above \(E_*\) when \(s=0\).
If \(\varepsilon\) denotes the right-hand side of \eqref{eq:truncated-excitation-shift}, the gap between the two groups remains at least \(E_*-\delta-2\varepsilon\).
(b)~Each column shows the unperturbed excitation energies below \(E_+\) at one length \(L\).
With the endpoints fixed modulo \(m\), the levels (blue) approach their limits \(e_j\) (horizontal dashed lines) as \(L\) increases.
The light blue bands bound the shifts under weak perturbations.
For all \(L\ge L_1\) in this sequence, the same interval \(J\subseteq[E_-,E_+]\) (orange) remains free of excitation energies.}
\label{fig:open-chain-levels}
\end{figure}

Part~1 of Corollary~\ref{cor:open-chain-gap} bounds the shifts of excitation energies without any assumption on the level spacings of the open chain.
When a gap separates the lowest \(k\) eigenvalues from the rest of the spectrum, this bound also gives stability of the gap, even if the lowest \(k\) levels are already split (Figure~\ref{fig:open-chain-levels}a).

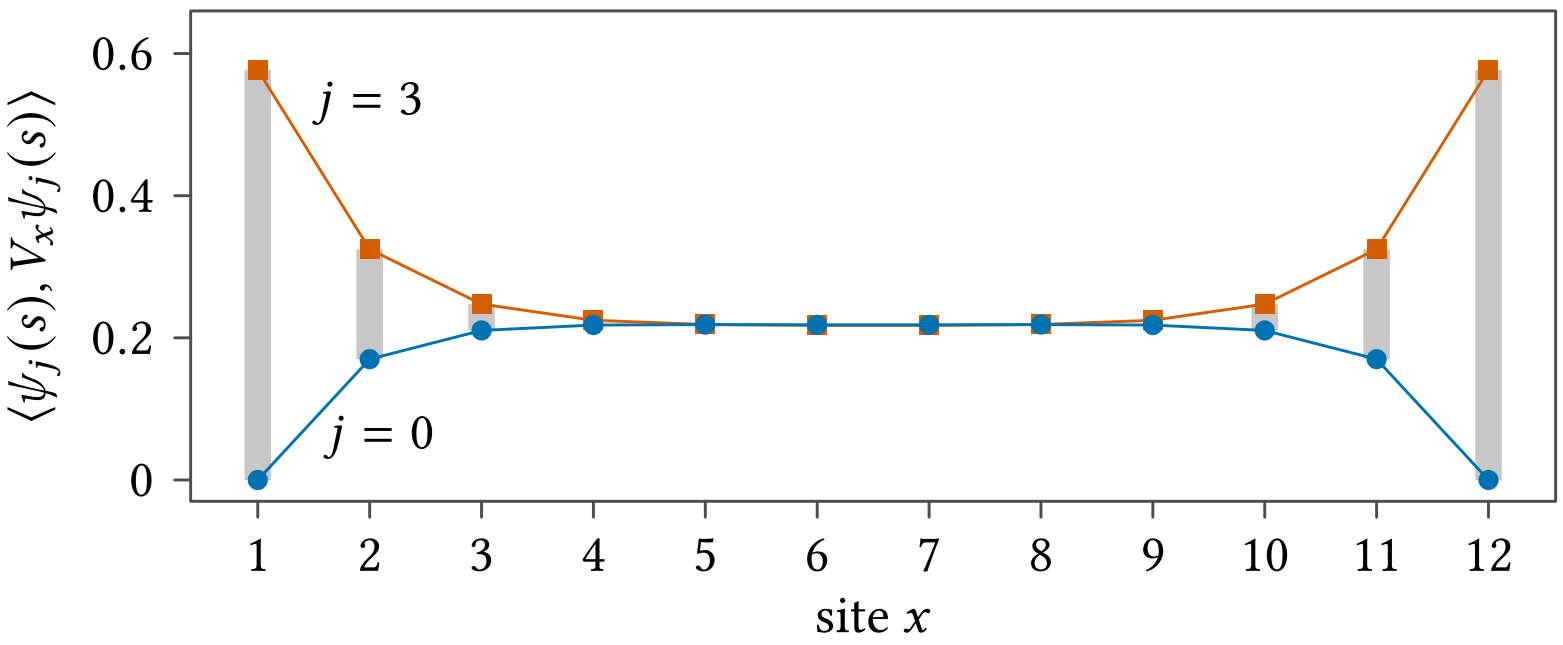
\begin{figure}[htbp]
\centering
\begin{tikzpicture}[lattice diagram,x=.74cm,y=4.7cm]
 \foreach \x/\a/\b in {1/0/.5770,2/.1700/.3246,3/.2104/.2475}{
  \draw[black!22,line width=5pt,line cap=butt] (\x,\a)--(\x,\b) (13-\x,\a)--(13-\x,\b);}
 \draw[black!70] (.4,-.03) rectangle (12.6,.66);
 \foreach \x in {1,...,12}{\draw[black!70] (\x,-.03)--+(0pt,-3pt) node[below,black] {\(\x\)};}
 \foreach \y/\l in {0/0,.2/0.2,.4/0.4,.6/0.6}{\draw[black!70] (.4,\y)--+(-3pt,0pt) node[left,black] {\(\l\)};}
 \node at (6.5,-.19) {site \(x\)};
 \node[rotate=90] at (-1,.315) {\(\langle\psi_j(s),V_x\psi_j(s)\rangle\)};
 \draw[latticeorange] (1,.5770)--(2,.3246)--(3,.2475)--(4,.2247)--(5,.2188)--(6,.2175)
   --(7,.2175)--(8,.2188)--(9,.2247)--(10,.2475)--(11,.3246)--(12,.5770);
 \foreach \x/\v in {1/.5770,2/.3246,3/.2475,4/.2247,5/.2188,6/.2175}{
  \foreach \z in {\x,13-\x}{\node[fill=latticeorange,inner sep=0pt,minimum size=3.6pt] at (\z,\v) {};}}
 \draw[latticeblue] (1,0)--(2,.1700)--(3,.2104)--(4,.2180)--(5,.2186)--(6,.2183)
   --(7,.2183)--(8,.2186)--(9,.2180)--(10,.2104)--(11,.1700)--(12,0);
 \foreach \x/\v in {1/0,2/.1700,3/.2104,4/.2180,5/.2186,6/.2183}{
  \foreach \z in {\x,13-\x}{\fill[latticeblue] (\z,\v) circle[radius=1.9pt];}}
 \node[right] at (1.3,.53) {\(j=3\)};
 \node[right] at (1.4,.06) {\(j=0\)};
 \node[anchor=north west,inner sep=0pt] at (13.35,.64) {%
  \begin{tabular}{@{}lcc@{}}
   & \(L=8\) & \(L=12\)\\[2pt]\hline\rule{0pt}{12pt}%
   \(E_3'(s)\) & \(2.75\) & \(3.62\)\\
   \(E_0'(s)\) & \(1.20\) & \(2.07\)\\[2pt]\hline\rule{0pt}{12pt}%
   difference & \(1.55\) & \(1.55\)
  \end{tabular}};
\end{tikzpicture}
\caption{Exact diagonalization of the open spin-one AKLT chain on \(\Lambda=\{1,\ldots,L\}\) with perturbation \(s\sum_{x\in\Lambda}V_x\) at \(s=0.05\), where \(V_x\) projects onto the eigenspace of \(S_x^z\) with eigenvalue \((-1)^x\).
The four lowest eigenvalues coincide at \(s=0\).
For \(L=12\) the plot shows the individual terms in the Hellmann--Feynman formula \(E_j'(s)=\sum_{x\in\Lambda}\langle\psi_j(s),V_x\psi_j(s)\rangle\) for the normalized eigenvectors \(\psi_j(s)\) with \(j=0,3\).
The three outermost sites at each end (gray bars) together account for more than \(99\%\) of \(E_3'(s)-E_0'(s)\).
As the table shows, increasing \(L\) from 8 to 12 changes both derivatives considerably, while their difference remains almost unchanged.}
\label{fig:site-contributions}
\end{figure}

The difficulty is that \(\|H_\Lambda^{\mathcal V}\|\) can grow with the chain length.
By applying \eqref{eq:interval-target} to the individual terms \(\mathcal V(Z)\), we bound the difference between the expectations of \(H_\Lambda^{\mathcal V}\) in any two states in the window, uniformly in \(\Lambda\).
The Hellmann--Feynman formula then bounds the derivative of each excitation energy \(E_j(s)-E_0(s)\) on the intervals where it is differentiable and lies in \([0,E_*]\).
We truncate the excitation energy at \(E_*\) so that we can integrate this bound even if the level enters or leaves the window.
Figure~\ref{fig:site-contributions} illustrates this argument for the open AKLT chain.
The contributions from sites deep inside the chain are nearly equal for the two eigenstates shown and thus almost cancel in the derivative of their energy difference.

\begin{corollary}[Shifts of excitation energies and stability of the gap]
\label{cor:open-chain-gap}
Let \(\Phi_0,\omega_0,\gamma\) be as in Theorem~\ref{thm:periodic-chain} and fix \(\mu>0\), \(0<\theta<1\) and \(0<E_*<\gamma\).
Let \(c_{\mathrm{wc}}\) be the constant in part~2 of that theorem.
There exist \(c,C>0\) such that the following holds for every nonempty finite interval \(\Lambda\subset\Z\) and every interaction \(\mathcal V\) with \(\|\mathcal V\|_{\mu,1}<\infty\).

Write \(E_0(s)\le E_1(s)\le\cdots\) for the eigenvalues of \(H_\Lambda^{\Phi_s}\), counted with multiplicity.
The distance from the support of the perturbation in \(\Lambda\) to \(\Lambda^c\) is
\[
 r\coloneqq\inf\{\dist(Z,\Lambda^c)\mid Z\subseteq\Lambda,\ \mathcal V(Z)\ne0\},\qquad \inf\varnothing=\infty .
\]
\begin{enumerate}[label=\textup{\arabic*.},leftmargin=*,itemsep=5pt]
\item For every \(0\le j<\dim\mathcal H_\Lambda\), set \(f_j(s)\coloneqq\min\{E_j(s)-E_0(s),E_*\}\).
If \(|\lambda|\,\|\mathcal V\|_{\mu,1}\le c_{\mathrm{wc}}\), then
\begin{equation}
 \label{eq:truncated-excitation-shift}
 |f_j(\lambda)-f_j(0)|\le C|\lambda|\,\|\mathcal V\|_{\mu,1}\E^{-cr^\theta}.
\end{equation}
\item Fix \(0\le\delta<E_*\) and suppose that for some \(1\le k<\dim\mathcal H_\Lambda\),
\[
 E_{k-1}(0)-E_0(0)\le\delta,\qquad E_k(0)-E_0(0)\ge E_*.
\]
If \(|\lambda|\,\|\mathcal V\|_{\mu,1}\le\min\{c_{\mathrm{wc}},(E_*-\delta)/(4C)\}\), then for every \(0\le j<k\),
\[
 \begin{gathered}
 \big|(E_j(\lambda)-E_0(\lambda))-(E_j(0)-E_0(0))\big|\le C|\lambda|\,\|\mathcal V\|_{\mu,1}\E^{-cr^\theta},\\
 E_k(\lambda)-E_{k-1}(\lambda)\ge E_*-\delta-2C|\lambda|\,\|\mathcal V\|_{\mu,1}\E^{-cr^\theta}\ge\tfrac12(E_*-\delta).
 \end{gathered}
\]
\end{enumerate}
\end{corollary}

\begin{proof}
Suppose that \(|\lambda|\,\|\mathcal V\|_{\mu,1}\le c_{\mathrm{wc}}\).
For \(s\) between \(0\) and \(\lambda\), let \(P_s\) be the spectral projection of \(H_\Lambda^{\Phi_s}\) onto \([E_0(s),E_0(s)+E_*]\).
Denote the constants in \eqref{eq:interval-target} by \(c_0,C_0\) and set \(c=c_0/2\).
Applying \eqref{eq:interval-target} with \(U=\Lambda\) to each term of \(H_\Lambda^{\mathcal V}\) gives
\[
 \begin{aligned}
 \|P_s(H_\Lambda^{\mathcal V}-\omega_s(H_\Lambda^{\mathcal V})\1)P_s\|
 &\le C_0\sum_{Z\subseteq\Lambda}\|\mathcal V(Z)\|
       \sum_{x\in Z}\E^{-c_0\dist(x,\Lambda^c)^\theta}\\
 &\le 2C_0\|\mathcal V\|_{\mu,1}\sum_{d\ge r}\E^{-c_0d^\theta}
 \le C_1\|\mathcal V\|_{\mu,1}\E^{-cr^\theta}.
 \end{aligned}
\]
For the second inequality we exchange the sums over \(Z\) and \(x\) and use \(\sum_{Z\ni x}\|\mathcal V(Z)\|\le\|\mathcal V\|_{\mu,1}\).
Only sites at distance at least \(r\) from \(\Lambda^c\) contribute, with at most two sites at each distance.
For the last inequality we use \eqref{eq:interval-distance-sum} with \(D=r\).

Since \(H_\Lambda^{\Phi_s}\) depends analytically on \(s\), Rellich's theorem gives real-analytic branches of eigenvalues and normalized eigenvectors.
The ordered eigenvalues are therefore continuous and piecewise analytic.
Away from crossings, the Hellmann--Feynman formula gives
\[
 E_j'(s)=\langle\psi_j(s),H_\Lambda^{\mathcal V}\psi_j(s)\rangle
\]
for a normalized eigenvector \(\psi_j(s)\) of energy \(E_j(s)\).
If \(E_j(s)-E_0(s)\le E_*\), the eigenvectors for \(E_j(s)\) and \(E_0(s)\) lie in \(\operatorname{ran}P_s\), so
\[
 |E_j'(s)-E_0'(s)|
 \le 2\|P_s(H_\Lambda^{\mathcal V}-\omega_s(H_\Lambda^{\mathcal V})\1)P_s\|
 \le 2C_1\|\mathcal V\|_{\mu,1}\E^{-cr^\theta}.
\]
Where \(E_j(s)-E_0(s)>E_*\), the function \(f_j\) is constant.
Integrating on each smooth piece between \(0\) and \(\lambda\) proves \eqref{eq:truncated-excitation-shift} with \(C=2C_1\).

Under the assumptions of part~2, the right-hand side of \eqref{eq:truncated-excitation-shift} is at most \((E_*-\delta)/4\).
For \(j<k\), we have \(f_j(0)\le\delta\), so \(f_j(\lambda)\le\delta+(E_*-\delta)/4<E_*\).
Thus \eqref{eq:truncated-excitation-shift} applies to the excitation energies \(E_j-E_0\) without truncation.
Since \(f_k(0)=E_*\), applying \eqref{eq:truncated-excitation-shift} to both \(f_k\) and \(f_{k-1}\) gives
\[
 E_k(\lambda)-E_{k-1}(\lambda)
 \ge f_k(\lambda)-f_{k-1}(\lambda) \ge E_*-\delta-2C|\lambda|\,\|\mathcal V\|_{\mu,1}\E^{-cr^\theta}
 \ge\tfrac12(E_*-\delta). \qedhere
\]
\end{proof}

We apply part~2 of Corollary~\ref{cor:open-chain-gap} to the spin-\(S\) AKLT chain for any integer \(S\ge1\).
On each interval \(\Lambda\) of length at least two, the ground space of the open chain has dimension \((S+1)^2\) and coincides with the range of the density matrix of \(\omega_0|_{\A_\Lambda}\) \cite[Sections~5 and~7.3]{FNW92}.
Since \(\omega_0\) is also the unique state on the infinite chain in which every bond projection has expectation zero, Nachtergaele's theorem \cite[Theorem~2]{Nachtergaele96} gives a positive lower bound on the gap above this space, uniform in the chain length.
Taking \(k=(S+1)^2\), \(\delta=0\) and \(E_*\) below both this lower bound and the bulk gap, we obtain a uniform gap above the lowest \((S+1)^2\) eigenvalues under weak exponentially decaying perturbations.
Since these AKLT interactions satisfy LTQO by \cite[Theorem~11]{Cirac13}, this spectral separation also follows from the stability theorem of Moon and Nachtergaele \cite[Theorem~3.11]{MoonNachtergaele18}.
For the splitting of the lowest \(k\) eigenvalues, part~2 gives
\[
 E_{k-1}(\lambda)-E_0(\lambda)\le C|\lambda|\,\|\mathcal V\|_{\mu,1}\E^{-cr^\theta}.
\]

For the AKLT chain we used a known lower bound on the gap above the ground space.
We now deduce a uniform gap above a fixed number of low-lying levels of open chains from the bulk hypotheses alone.

The number of such levels can depend on where we cut the chain.
For example, consider spin-\(\tfrac12\) sites with a triplet projection on each pair \(\{2j-1,2j\}\) and no other interaction terms.
The infinite chain has a unique ground state, a product of singlets, and bulk gap one.
On \([1,L]\) the ground space is one-dimensional for even \(L\) and two-dimensional for odd \(L\), since the last spin is then free.
We therefore fix both endpoints modulo the period \(m\).
For translation-invariant interactions we may take \(m=1\) and compare all lengths.

We now prescribe an interval \([E_-,E_+]\subset(0,\gamma)\) and use its upper endpoint \(E_+\) as the cutoff \(E_*\) of Corollary~\ref{cor:open-chain-gap}.
At \(\lambda=0\) the truncated excitation energies converge exponentially with the chain length.
We use their limits to find a common gap \(J\subseteq[E_-,E_+]\) for all sufficiently long chains, even under weak perturbations (Figure~\ref{fig:open-chain-levels}b).

\begin{corollary}[Limiting excitation energies and stable gaps in open chains]
\label{cor:open-chain-separation}
Let \(\Phi_0,\omega_0,\gamma\) be as in Theorem~\ref{thm:periodic-chain}.
Fix \(\mu>0\) and \(0<E_+<\gamma\).
Write \(\Phi_\lambda=\Phi_0+\lambda\mathcal V\), where \(\mathcal V\) is any interaction with \(\|\mathcal V\|_{\mu,1}<\infty\), possibly nonperiodic.
We choose all constants, as well as the index \(k\) and the interval \(J\) in part~3, independently of \(\mathcal V\).

Consider all finite intervals \(\Lambda\) with prescribed left and right endpoints modulo \(m\).
Write \(L=|\Lambda|\) and let \(E_0^\Lambda(\lambda)\le E_1^\Lambda(\lambda)\le\cdots\) be the eigenvalues of \(H_\Lambda^{\Phi_\lambda}\), counted with multiplicity.
We define the truncated excitation energies by
\[
 f_j^\Lambda(\lambda)\coloneqq\min\{E_j^\Lambda(\lambda)-E_0^\Lambda(\lambda),E_+\},
 \qquad 0\le j<\dim\mathcal H_\Lambda .
\]
By \eqref{eq:window-dimension}, we can fix \(N\in\N\) such that at most \(N\) eigenvalues of \(H_\Lambda^{\Phi_0}\) lie in \([E_0^\Lambda(0),E_0^\Lambda(0)+E_+]\) for every such \(\Lambda\).
\begin{enumerate}[label=\textup{\arabic*.},leftmargin=*,itemsep=5pt]
\item \begin{samepage}\textup{\textbf{Convergence with the chain length.}}
There exist \(c,C>0\) and limits \(0=e_0\le e_1\le\cdots\le E_+\), with \(e_j=E_+\) for \(j\ge N\), such that for every \(\Lambda\) with the prescribed endpoint residues,
\begin{equation}
 \max_{0\le j<\dim\mathcal H_\Lambda}|f_j^\Lambda(0)-e_j|\le C\E^{-cL}.
 \label{eq:open-limits}
\end{equation}
\end{samepage}
\item \textup{\textbf{A gap above the lowest levels.}}
Let \(k_0\) be the number of indices \(j\) with \(e_j=0\).
There exist \(L_0\in\N\) and \(d,c_0>0\) such that for every \(L\ge L_0\),
\begin{equation}
 E_{k_0-1}^\Lambda(0)-E_0^\Lambda(0)\le C\E^{-cL},\qquad
 E_{k_0}^\Lambda(\lambda)-E_{k_0-1}^\Lambda(\lambda)\ge d
 \quad\text{if}\;|\lambda|\,\|\mathcal V\|_{\mu,1}\le c_0 .
 \label{eq:lowest-open-levels}
\end{equation}
\item \textup{\textbf{A common gap in a prescribed interval.}}
For every \(0<E_-<E_+\) there exist an integer \(1\le k\le N\), an open interval \(J\subseteq[E_-,E_+]\) of length \((E_+-E_-)/(2N)\), \(L_1\in\N\) and \(c_{\mathrm{sep}}>0\) such that
\[
 J\subseteq\bigl(E_{k-1}^\Lambda(\lambda)-E_0^\Lambda(\lambda),\,E_k^\Lambda(\lambda)-E_0^\Lambda(\lambda)\bigr)
\]
whenever \(L\ge L_1\) and \(|\lambda|\,\|\mathcal V\|_{\mu,1}\le c_{\mathrm{sep}}\).
\end{enumerate}
\end{corollary}

\begin{proof}[Proof of parts~2 and~3]
We prove \eqref{eq:open-limits} in Section~\ref{sec:open-limits}.
Since the Hilbert space of one period has dimension at least two, we can choose \(L_0\) so large that \(\dim\mathcal H_\Lambda>N\) and \(C\E^{-cL}\le e_{k_0}/4\) for \(L\ge L_0\).
Then \(f_{k_0-1}^\Lambda(0)<E_+\), so \eqref{eq:open-limits} gives
\[
 E_{k_0-1}^\Lambda(0)-E_0^\Lambda(0)\le C\E^{-cL}\le e_{k_0}/4,\qquad
 E_{k_0}^\Lambda(0)-E_0^\Lambda(0)\ge e_{k_0}/2 .
\]
Part~2 of Corollary~\ref{cor:open-chain-gap} with \(E_*=e_{k_0}/2\), \(\delta=e_{k_0}/4\) and \(\theta=1/2\) gives \eqref{eq:lowest-open-levels} with \(d=e_{k_0}/8\).

For part~3, divide \([E_-,E_+]\) into \(N\) intervals of length \(\eta=(E_+-E_-)/N\).
Since \(e_0=0\) and \(e_j=E_+\) for \(j\ge N\), at most \(N-1\) of the \(e_j\) lie in \((E_-,E_+)\).
We can therefore choose one of the intervals \([u,v]\) with no \(e_j\) in its interior, so
\[
 e_{k-1}\le u<v\le e_k\qquad\text{for some }1\le k\le N .
\]
Combining \eqref{eq:open-limits} with \eqref{eq:truncated-excitation-shift} for \(E_*=E_+\) and \(\theta=1/2\) gives
\[
 \max_{0\le j<\dim\mathcal H_\Lambda}|f_j^\Lambda(\lambda)-e_j|
 \le C\E^{-cL}+C'|\lambda|\,\|\mathcal V\|_{\mu,1}
 \qquad\text{if }|\lambda|\,\|\mathcal V\|_{\mu,1}\le c_{\mathrm{wc}} .
\]
Choose \(L_1\ge L_0\) and \(0<c_{\mathrm{sep}}\le c_{\mathrm{wc}}\) so that the right-hand side is at most \(\eta/4\) for \(L\ge L_1\) and \(|\lambda|\,\|\mathcal V\|_{\mu,1}\le c_{\mathrm{sep}}\).
Then
\[
 f_{k-1}^\Lambda(\lambda)\le u+\eta/4<E_+,\qquad
 f_k^\Lambda(\lambda)\ge v-\eta/4 .
\]
We can remove the truncation in the first inequality and take \(J=(u+\eta/4,v-\eta/4)\).
\end{proof}

The bound on the splitting of the lowest \(k_0\) eigenvalues improves when the perturbation acts far from the ends.
Let \(r\) be the distance from the support of the perturbation in \(\Lambda\) to \(\Lambda^c\).
Combining \eqref{eq:lowest-open-levels} with part~2 of Corollary~\ref{cor:open-chain-gap} for \(j=k_0-1\) and \(\theta=1/2\), we obtain for some \(c',C'>0\)
\[
 E_{k_0-1}^\Lambda(\lambda)-E_0^\Lambda(\lambda)
 \le C\E^{-cL}+C'|\lambda|\,\|\mathcal V\|_{\mu,1}\E^{-c'\sqrt r}
 \qquad (L\ge L_0,\ |\lambda|\,\|\mathcal V\|_{\mu,1}\le c_0).
\]

Even if these eigenvalues split or cross, \eqref{eq:lowest-open-levels} separates them from the rest of the spectrum along the entire path \(s\mapsto H_\Lambda^{\Phi_{s\lambda}}\), \(0\le s\le1\).
For each such interval \(\Lambda\), we use the finite-volume construction of Bachmann, Michalakis, Nachtergaele, and Sims \cite[Proposition~2.4]{BMNS12} to transport the \(k_0\)-dimensional spectral subspace unitarily along this path.
The lower bound \(d\) on the gap and the exponential decay bounds on \(\Phi_{s\lambda}\) and its derivative \(\lambda\mathcal V\) are uniform in \(L\) and \(s\).
The proof of \cite[Theorem~4.5]{BMNS12} therefore gives a Lieb--Robinson bound for the spectral flow that is uniform in \(L\).

For the spin-one Heisenberg chain with free ends, the lowest singlet and triplet span a four-dimensional subspace containing the ground space.
Thus \eqref{eq:singlet-triplet} gives \(E_3^\Lambda(0)-E_0^\Lambda(0)\le C\E^{-cL}\), so \(e_3=0\) in \eqref{eq:open-limits}.
Hence \(k_0\ge4\), and by \eqref{eq:lowest-open-levels} the gap above the lowest \(k_0\) states persists under weak perturbations.
Our argument leaves open whether \(k_0=4\).

\section{Proof of Theorem~\ref{thm:periodic-chain}}
\label{sec:proof}

We state four auxiliary results where we need them and prove them in Sections~\ref{sec:energy}--\ref{sec:transitions}.
Throughout the proof we assume the hypotheses of Theorem~\ref{thm:periodic-chain} on \(\Phi_0,\omega_0\).
The positive constants \(c,C\) in the proofs may change from line to line.

\subsection{Energy per excited site and stability of the bulk gap}
\label{sec:proof-gap}

To count excitations relative to \(\omega_0\), we choose coordinates in which \(\omega_0\) is a product of pure onsite states.
For free fermions we obtained such coordinates in \cite{LPPLwindow} by adjoining an auxiliary system and applying Hastings's Bogoliubov transformation \cite{Hastings19} to the doubled system.
For the spin chain, the theorem of De Roeck, Fraas, and de O.~Carvalho \cite[Theorem~2.1]{DRFC} gives a quasi-local automorphism \(\sigma_0\) of \(\A\) and unit vectors \(|0_x\rangle\in\mathcal H_x\) such that
\begin{equation}
 \omega_0=\omega_\at\circ\sigma_0,\qquad
 \omega_\at\coloneqq\bigotimes_{x\in\Z}\langle 0_x|\,\cdot\,|0_x\rangle .
 \label{eq:coordinates}
\end{equation}
We call \(\omega_\at\) the \emph{product vacuum}.

In product-vacuum coordinates the projection \(q_x\coloneqq\1-|0_x\rangle\langle 0_x|\) detects an excitation at \(x\).
For \(X\Subset\Z\) define
\begin{equation}
 P_X^\vac\coloneqq\prod_{x\in X}(\1-q_x),\qquad
 F_X\coloneqq\1-P_X^\vac,\qquad Q_X\coloneqq\sum_{x\in X}q_x .
 \label{eq:local-excitations}
\end{equation}
The projection \(F_X\) detects whether any site in \(X\) is excited, whereas \(Q_X\) counts the excited sites.
In particular, \(F_X\le Q_X\le |X|F_X\).

Write \((\pi_{\omega_\at},\mathcal H_\at,\Omega_\at)\) for the GNS representation of \(\omega_\at\) and suppress \(\pi_{\omega_\at}\) in formulas on \(\mathcal H_\at\).
The increasing limit of the quadratic forms of \(Q_X\) defines the total excitation number \(Q\coloneqq\sum_x q_x\) on this space.
For \(A\in\A_X\) we have \(QA\Omega_\at=Q_XA\Omega_\at\).
By \eqref{eq:coordinates}, \(\pi_{\omega_\at}\circ\sigma_0\) with cyclic vector \(\Omega_\at\) represents \(\omega_0\).
For the GNS Hamiltonian \(K_0\) in this representation, the gap assumption reads
\begin{equation}
 K_0\ge\gamma(\1-P_\Omega),\qquad P_\Omega\coloneqq|\Omega_\at\rangle\langle\Omega_\at| .
 \label{eq:vacuum-gap}
\end{equation}

For a unit vector orthogonal to the vacuum, \eqref{eq:vacuum-gap} gives the same lower bound \(\gamma\) on the energy whether one site or many are excited.
For both gap stability and local determination we need to bound the expected number of excited sites in terms of the energy.

\begin{proposition}[Energy per excited site]
\label{prop:chain-energy}
Under the hypotheses of Theorem~\ref{thm:periodic-chain} on \(\Phi_0,\omega_0\), the choice of \(\sigma_0\) in Section~\ref{sec:vacuum-map} gives the quadratic form bound
\begin{equation}
 \Dom(K_0^{1/2})\subseteq\Dom(Q^{1/2}),\qquad
 gQ\le K_0\quad\text{for some }0<g\le\gamma .
 \label{eq:coercivity}
\end{equation}
\end{proposition}

Li and Zou \cite[Supplement, Theorem~VI.1]{LiZou} proved the analogue of \eqref{eq:coercivity} on rings.
In Section~\ref{sec:energy} we adapt their argument to the infinite chain.
In Lemma~\ref{lem:chain-averages} we use uniqueness among \(T_m\)-invariant ground states to show that the expected fraction of excited sites in an interval of length \(N\) tends to zero if the expectation of \(K_0\) is \(o(N)\).

\emph{Why we compare the two GNS Hamiltonians.}
The bound \eqref{eq:coercivity} allows us to apply the spectral flow theorem \cite[Theorem~3.9(a)]{StabilityProduct} in product-vacuum coordinates.
For sufficiently small \(|\lambda|\), the resulting flow \(\alpha_\lambda\) in the original coordinates transports \(\omega_0\) to a ground state \(\omega_\lambda=\omega_0\circ\alpha_\lambda\) of \(\Phi_\lambda\).
By \eqref{eq:coordinates}, \(\omega_\lambda=\omega_\at\circ\sigma_\lambda\) with \(\sigma_\lambda=\sigma_0\circ\alpha_\lambda\).

The lower bound on the gap in \cite[Eq.~(28)]{StabilityProduct} approaches \(g\) as \(\lambda\to0\), and \(g\) can be much smaller than \(\gamma\).
In the Ising chain of Figure~\ref{fig:ising-density} with \(h>0\) and \(\sigma_0=\mathrm{id}\), the best possible \(g\) is \(h\), while \(\gamma=2+h\).
To estimate \(|\gamma_\lambda-\gamma|\), we would like to represent \(K_\lambda\) and \(K_0\) on \(\mathcal H_\at\) with the same ground vector \(\Omega_\at\).
By \eqref{eq:coercivity}, it would then suffice to prove the quadratic form estimate \(\pm(K_\lambda-K_0)\le C|\lambda|\,\|\mathcal V\|_{\mu,1}Q\).

The operators \(\sigma_\lambda(\Phi_\lambda(Z))\) may have infinite support and need not annihilate the product vacuum individually.
We therefore look for an interaction \(\Psi_\lambda\) for the transformed dynamics whose terms \(\Psi_\lambda(I)\) act on finite intervals \(I\) and annihilate the vacuum on \(I\).
For such terms \(F_I\le Q_I\) would give \(\pm(\Psi_\lambda(I)-\Psi_0(I))\le\|\Psi_\lambda(I)-\Psi_0(I)\|Q_I\).
For local determination we also need \(H_I^{\Psi_\lambda}\) and \(K_\lambda\) to have the same expectation in every vector with the vacuum outside \(I\).
Both the construction of \(\Psi_\lambda\) and the local approximation of observables use the conditional expectation \(\mathbb E_T^\vac:\A\to\A_T\) defined for \(T\subseteq\Z\) by
\[
 \mathbb E_T^\vac(AB)=A\,\omega_\at(B)\qquad(A\in\A_T,\ B\in\A_{T^c}).
\]
The following proposition provides such an interaction \(\Psi_\lambda\) and the bound on \(K_\lambda-K_0\).

\begin{proposition}[Ground-state transport and comparison of the GNS Hamiltonians]
\label{prop:flow}
Assume the hypotheses of Theorem~\ref{thm:periodic-chain} on \(\Phi_0,\omega_0\) and take \(\sigma_0,g\) as in Proposition~\ref{prop:chain-energy}.
Fix \(\mu>0\) and \(0<\theta<1\).
There exist \(c_\theta,a,C_\theta>0\) with \(C_\theta c_\theta\le g/2\) such that for every interaction \(\mathcal V\) with \(\|\mathcal V\|_{\mu,1}<\infty\) we can extend \(\sigma_0\) to a family of automorphisms \(\sigma_s\) of \(\A\) on the interval \(|s|\,\|\mathcal V\|_{\mu,1}\le c_\theta\).
For this family the following statements hold for every \(\lambda\) in the interval.
\begin{enumerate}[label=\textup{(\roman*)},leftmargin=*]
\item The state \(\omega_\lambda\coloneqq\omega_\at\circ\sigma_\lambda\) is a ground state of \(\Phi_\lambda\).
The automorphisms \(\alpha_s\coloneqq\sigma_0^{-1}\circ\sigma_s\) satisfy \eqref{eq:ground-state-transport} with continuous interaction terms \(\eta_s(Z)\) and \(\|\eta_s\|_{a,\theta}\le C_\theta\|\mathcal V\|_{\mu,1}\).
For every \(\varnothing\ne Y\subseteq T\Subset\Z\) and \(A\in\A_Y\),
\begin{equation}
 \|\sigma_\lambda^{\pm1}(A)-\mathbb E_T^\vac(\sigma_\lambda^{\pm1}(A))\|
 \le C_\theta\|A\|\sum_{y\in Y}\E^{-a\dist(y,T^c)^\theta}.
 \label{eq:local-map}
\end{equation}
\item There is an interaction \(\Psi_\lambda\) supported on intervals such that
\begin{equation}
 \tau_t^{\Psi_\lambda}=\sigma_\lambda\circ\tau_t^{\Phi_\lambda}\circ\sigma_\lambda^{-1}
 \quad(t\in\R),
 \qquad \|\Psi_\lambda\|_{a,\theta}\le C_\theta .
 \label{eq:bulk-dynamics}
\end{equation}
The GNS Hamiltonian \(K_\lambda\) of \(\omega_\lambda\) in the representation \(\pi_{\omega_\at}\circ\sigma_\lambda\) is also the GNS Hamiltonian of \(\omega_\at\) for \(\Psi_\lambda\).
For every nonempty finite interval \(I\),
\begin{equation}
 \Psi_\lambda(I)P_I^\vac=0,\qquad
 \langle A\Omega_\at,K_\lambda A\Omega_\at\rangle
   =\omega_\at(A^*H_I^{\Psi_\lambda} A)\qquad(A\in\A_I).
 \label{eq:vacuum-interval}
\end{equation}
\item The operators \(K_\lambda\) and \(K_0\) have the same form domain, on which
\begin{equation}
 \pm(K_\lambda-K_0)\le C_\theta|\lambda|\,\|\mathcal V\|_{\mu,1} Q .
 \label{eq:relative}
\end{equation}
\end{enumerate}
For \(\lambda=0\) we may take \(\theta=1\) in \eqref{eq:local-map} and \eqref{eq:bulk-dynamics}, with constants depending only on \(\Phi_0\).
\end{proposition}

In Sections~\ref{sec:vacuum-map} and~\ref{sec:intervals} we establish \eqref{eq:local-map}--\eqref{eq:vacuum-interval} for \(\lambda=0\) before using them to prove \eqref{eq:coercivity}.
In Section~\ref{sec:stability} we then use \eqref{eq:coercivity} to prove Proposition~\ref{prop:flow} for the perturbed chain.

\emph{Stability of the bulk gap.}
We now deduce the gap estimate in part~1 of Theorem~\ref{thm:periodic-chain} from Propositions~\ref{prop:chain-energy} and~\ref{prop:flow}.
Fix \(\mu,\theta,\mathcal V,\lambda\) as in Proposition~\ref{prop:flow}.
By \eqref{eq:relative} and \eqref{eq:coercivity}, on the common form domain we have
\[
 \pm(K_\lambda-K_0)\le\frac{C_\theta}{g}|\lambda|\,\|\mathcal V\|_{\mu,1}K_0\le\tfrac12 K_0 .
\]
Since \(K_\lambda\Omega_\at=0\), the bound \(K_\lambda\ge K_0/2\) and \eqref{eq:vacuum-gap} imply that zero is a simple eigenvalue of \(K_\lambda\).
Comparing the infima of the quadratic forms of \(K_\lambda\) and \(K_0\) over unit vectors orthogonal to \(\Omega_\at\) gives
\begin{equation}
 |\gamma_\lambda-\gamma|\le\frac{\gamma C_\theta}{g}|\lambda|\,\|\mathcal V\|_{\mu,1}.
 \label{eq:stable-gap}
\end{equation}

\subsection{From energy bounds to excitation probabilities}
\label{sec:released-energy}

We first write the two estimates \eqref{eq:target-low-energy} and \eqref{eq:target-local} in the same form.
Fix \(0\le E_*<\gamma\) and \(U\subseteq\Z\).
In part~2 let \(\Xi\) agree with \(\Phi_\lambda\) in \(U\).
Take any positive-energy representation \((\pi,L)\) of \(\tau^\Xi\) and put \(P=\1_{[0,E_*]}(L)\).
We may assume \(P\ne0\).

In part~3 take \(\Xi=\Phi_\lambda\) and let \((\pi,\mathcal H,\Omega_\rho)\) be the GNS representation of any \(\rho\in\LG_{\Phi_\lambda}(U)\).
With \(P\coloneqq|\Omega_\rho\rangle\langle\Omega_\rho|\) we then have
\[
 \|P(\pi(A)-\omega_\lambda(A)\1)P\|=|\rho(A)-\omega_\lambda(A)|.
\]
It therefore suffices to prove \eqref{eq:target-low-energy} for both choices of \(\pi,P\).
In part~3 we will use \eqref{eq:LG} directly, without assuming that \(\pi\) admits a positive implementing Hamiltonian.

\emph{From excitation probabilities to local expectations.}
A low-energy state of \(\Xi\) can have bulk excitations at arbitrarily many sites outside \(U\).
We therefore estimate the probability of an excitation at each site of \(U\) separately.
Fix either pair \((\pi,P)\) and write \(\pi_\at\coloneqq\pi\circ\sigma_\lambda^{-1}\) for the representation in product-vacuum coordinates.
In the original coordinates we detect an excitation with the projection \(\sigma_\lambda^{-1}(q_x)\), which is localized near \(x\) by \eqref{eq:local-map}.
For the probability \(p_x(\rho)\) of this excitation in a state \(\rho\) we have
\[
 p_x(\rho)=\rho(\sigma_\lambda^{-1}(q_x)),\qquad
 \sup_\rho p_x(\rho)=\|P\pi_\at(q_x)P\|,
\]
where the supremum is over all states supported on \(\operatorname{ran}P\).
Indeed, for \(\rho=\widehat\rho\circ\pi\) with \(\widehat\rho(P)=1\), the Cauchy--Schwarz inequality gives \(p_x(\rho)=\widehat\rho(P\pi_\at(q_x)P)\).
The supremum over vector states in \(\operatorname{ran}P\) already equals the norm of this positive operator.

We pass from these probabilities to local expectations as in \cite[Lemmas~7.3 and~7.4]{LPPLwindow}.
For \(X\Subset\Z\), the probability of finding at least one excitation in \(X\) is bounded by the expected number of excited sites in \(X\).
Indeed, applying \(F_X\le Q_X\) from \eqref{eq:local-excitations} in the representation \(\pi_\at\) gives
\begin{equation}
 \|\pi_\at(F_X)P\|^2=\|P\pi_\at(F_X)P\|
 \le\sum_{x\in X}\|P\pi_\at(q_x)P\|.
 \label{eq:finite-excitations}
\end{equation}
For \(A_X\in\A_X\), set \(A_X^\circ\coloneqq A_X-\omega_\at(A_X)\1\).
Since \(P_X^\vac\) has rank one on \(\mathcal H_X\), we have \(P_X^\vac A_X^\circ P_X^\vac=0\) and hence
\[
 A_X^\circ=F_XA_X^\circ+P_X^\vac A_X^\circ F_X.
\]
Using \(\|P\pi_\at(F_X)\|=\|\pi_\at(F_X)P\|\), \(\|A_X^\circ\|\le2\|A_X\|\) and \eqref{eq:finite-excitations}, we obtain
\begin{equation}
 \|P\pi_\at(A_X^\circ)P\|
 \le 2\|A_X^\circ\|\,\|\pi_\at(F_X)P\|
 \le 4\|A_X\|\left(\sum_{x\in X}\|P\pi_\at(q_x)P\|\right)^{1/2}.
 \label{eq:excitation-expectations}
\end{equation}
For \(A\) in the original coordinates we have \(\pi(A)=\pi_\at(\sigma_\lambda(A))\) and \(\omega_\lambda(A)=\omega_\at(\sigma_\lambda(A))\).
Since \(\sigma_\lambda(A)\) need not be local, we apply \eqref{eq:excitation-expectations} to a local approximation of \(\sigma_\lambda(A)\) in Section~\ref{sec:proof-expectations}.

\emph{Energy released by local transitions.}
Fix \(x\in U\).
To bound \(p_x(\rho)\), we look for local operators that remove excitations near \(x\) and estimate the energy they release.

For a finite family \(B=(B_j)\) of local operators and any interaction \(\Phi\) with \(\|\Phi\|_1<\infty\), put
\begin{equation}
 F(B)\coloneqq\sum_j B_j^*B_j,\qquad
 \mathcal E_\Phi(B)\coloneqq\sum_j\operatorname{Re}\bigl(B_j^*\delta_\Phi(B_j)\bigr),
 \qquad \operatorname{Re}A\coloneqq\tfrac12(A+A^*).
 \label{eq:energy-change}
\end{equation}
We call \(\rho(F(B))\) the \emph{total transition weight} and \(-\rho(\mathcal E_\Phi(B))\) the \emph{energy released} by the transitions \(B_j\) in the state \(\rho\).
The total weight can exceed one since we will sum over transitions on many intervals.
Bratteli, Kishimoto, and Robinson used the expression for the energy released to derive the ground-state inequality from local energy minimality \cite[proof of Theorem~1]{BKR78}.

\emph{Low-energy states.}
We first derive an identity valid in any positive-energy representation \((\pi,L)\) of \(\tau^\Xi\) with \(\|\Xi\|_1<\infty\).
For \(\psi\in\Dom(L)\), the right side of
\[
 \E^{\I tL}\pi(B_j)\psi=\pi(\tau_t^\Xi(B_j))\E^{\I tL}\psi
\]
is differentiable at zero since \(B_j\) is local.
Hence \(\pi(B_j)\psi\in\Dom(L)\) and \([L,\pi(B_j)]\psi=\pi(\delta_\Xi(B_j))\psi\).
Inserting this commutator into \eqref{eq:energy-change} gives
\begin{equation}
 -\langle\psi,\pi(\mathcal E_\Xi(B))\psi\rangle
 =\operatorname{Re}\langle\psi,\pi(F(B))L\psi\rangle
      -\sum_j\|L^{1/2}\pi(B_j)\psi\|^2 .
 \label{eq:released-energy}
\end{equation}
For a unit eigenvector \(\psi\) of \(L\) with eigenvalue \(E\), the transition to \(\varphi_j\coloneqq\pi(B_j)\psi\ne0\) contributes its weight \(\|\varphi_j\|^2\) times the drop in mean energy,
\[
 \|\varphi_j\|^2\left(E-\frac{\langle\varphi_j,L\varphi_j\rangle}{\|\varphi_j\|^2}\right).
\]
For \(E\le E_*\) the energy released is therefore at most \(E_*\) times the total transition weight.
If the transitions release at least \(b\) times this weight minus \(\varepsilon\), with \(b>E_*\), the weight is at most \(\varepsilon/(b-E_*)\).
We also need the weight to bound \(p_x(\rho)\) from above up to the same error.
For \(x\) deep inside \(U\), we construct in Section~\ref{sec:proof-intervals} a finite family \(B\) supported in \(U\) such that, for some \(b>E_*\) and \(\varepsilon\ge0\),
\begin{subequations}\label{eq:transition-goals}
\begin{align}
 \sigma_\lambda^{-1}(q_x)&\le F(B)+\varepsilon\1,\label{eq:detect}\\
 -\mathcal E_\Xi(B)&\ge bF(B)-\varepsilon\1.\label{eq:release}
\end{align}
\end{subequations}

For an arbitrary unit vector \(\psi\in\operatorname{ran}P\), \(L\psi\) need not be proportional to \(\psi\).
We therefore use the supremum \(\|P\pi(F(B))P\|\) of the total transition weight over all such vectors.
Combining \eqref{eq:release} with \eqref{eq:released-energy} and using \(L\ge0\) and \(PL\psi=L\psi\), we obtain
\[
 b\langle\psi,\pi(F(B))\psi\rangle-\varepsilon
 \le -\langle\psi,\pi(\mathcal E_\Xi(B))\psi\rangle \le \operatorname{Re}\langle\psi,P\pi(F(B))P L\psi\rangle
 \le E_*\,\|P\pi(F(B))P\| .
\]
In the last step we used the Cauchy--Schwarz inequality and \(\|L\psi\|\le E_*\).
Taking the supremum over \(\psi\) and using \(F(B)\ge0\) gives
\begin{equation}
 \|P\pi(F(B))P\|\le\frac{\varepsilon}{b-E_*}.
 \label{eq:window-cost}
\end{equation}

\emph{Local ground states.}
In part~3 the support condition on \(B_j\) allows us to apply \eqref{eq:LG} to each transition.
Taking the expectation of \eqref{eq:release} with \(\Xi=\Phi_\lambda\) in the state \(\rho\) gives
\[
 b\rho(F(B))-\varepsilon\le-\rho(\mathcal E_{\Phi_\lambda}(B))\le0 .
\]
Since \(\|P\pi(F(B))P\|=\rho(F(B))\le\varepsilon/b\), we have \eqref{eq:window-cost} also in this case.

For both choices of \(\pi,P\), combining \eqref{eq:detect} with \eqref{eq:window-cost} now bounds the excitation probability at \(x\) by
\begin{equation}
 \|P\pi_\at(q_x)P\|
 \le\|P\pi(F(B))P\|+\varepsilon
 \le\left(1+\frac1{b-E_*}\right)\varepsilon .
 \label{eq:conditional-site}
\end{equation}

\subsection{Removing excitations on overlapping intervals}
\label{sec:proof-intervals}

To bound the excitation probability at \(x\in U\) by \eqref{eq:conditional-site}, we need transitions satisfying \eqref{eq:transition-goals} with an error \(\varepsilon\) that decays with \(\dist(x,U^c)\).
We first work in product-vacuum coordinates, where we can return all spins in an interval to the vacuum and compute the energy released for the interaction \(\Psi_\lambda\).
We then return to the original coordinates and approximate the transitions by operators supported in \(U\).

\emph{Energy released on one interval.}
Returning just the spin at \(x\) to the vacuum can increase the energy.
For instance, flipping the middle of the three down spins in Figure~\ref{fig:ising-density} creates two domain walls and costs \(2-h\) in energy for \(0<h<2\).
We therefore remove all excitations on an interval~\(I\).

Bachmann, De Roeck, Donvil, and Fraas \cite[Section~3.2]{BDDF} compare energies before and after replacing the state deep in a region by the bulk ground state.
For a product ground state, Capel, M\"obus, and Schmidt-Brauns \cite[Section~4.6, before Eq.~(4.43)]{CMSB} replace the state on the entire region by the product state.
We adapt the rank-one operators of Tasaki \cite[proof of Lemma~5.1, Eq.~(5.6)]{Tasaki} to remove excitations on \(I\).

For each nonempty finite interval \(I\), choose an orthonormal basis \((|j\rangle)_{j=0}^{d_I-1}\) of \(\mathcal H_I\) with \(|0\rangle=\bigotimes_{z\in I}|0_z\rangle\), where \(d_I\coloneqq\dim\mathcal H_I\).
Let \(\ell_I\) be the family of transitions
\begin{equation}
 \ell_{I,j}\coloneqq|0\rangle\langle j|\quad(1\le j<d_I),\qquad
 F(\ell_I)=\sum_{j=1}^{d_I-1}\ell_{I,j}^*\ell_{I,j}=F_I .
 \label{eq:transitions}
\end{equation}
We omit \(j=0\) from Tasaki's family so that the total transition weight equals the probability of finding at least one excited site in \(I\).
In particular, \(q_x\le F(\ell_I)\) for \(x\in I\).

The transitions release all the energy of the terms supported in \(I\).
Indeed, \(H_I^{\Psi_\lambda}|0\rangle=0\) by \eqref{eq:vacuum-interval}, so \(H_I^{\Psi_\lambda}\ell_{I,j}=0\) and \(F_IH_I^{\Psi_\lambda}=H_I^{\Psi_\lambda}\).
Expanding the commutators gives
\[
 -\sum_{j=1}^{d_I-1}\operatorname{Re}\bigl(\ell_{I,j}^*[H_I^{\Psi_\lambda},\ell_{I,j}]\bigr)
 =\operatorname{Re}(F_IH_I^{\Psi_\lambda})-\sum_{j=1}^{d_I-1}\ell_{I,j}^*H_I^{\Psi_\lambda}\ell_{I,j}
 =H_I^{\Psi_\lambda}.
\]

\emph{Combining the two lower bounds on \(K_0\).}
To prove \eqref{eq:release}, we first compare \(H_I^{\Psi_\lambda}\) with \(bF_I\) since \(F(\ell_I)=F_I\).
The energy of terms crossing the ends of \(I\) can increase when we return the spins in \(I\) to the vacuum.
We therefore bound \(H_I^{\Psi_\lambda}-bF_I\) from below by a positive multiple of \(Q_I\) to compensate for this increase after summing over intervals.

For \(E_*<b<\gamma\), we apply the gap bound \eqref{eq:vacuum-gap} to the fraction \(b/\gamma\) of \(K_0\) and the bound \eqref{eq:coercivity} on the energy per excited site to the rest.
Together with \eqref{eq:relative} this gives
\[
 K_\lambda
 \ge \frac b\gamma K_0+\left(1-\frac b\gamma\right)K_0
       -C_\theta|\lambda|\,\|\mathcal V\|_{\mu,1} Q \ge b(\1-P_\Omega)
       +\left[g\left(1-\frac b\gamma\right)-C_\theta|\lambda|\,\|\mathcal V\|_{\mu,1}\right]Q .
\]
We restrict \(|\lambda|\) so that the coefficient of \(Q\) stays at least half as large as at \(\lambda=0\).
For the rest of the proof we take
\begin{equation}
 b\coloneqq\frac{E_*+\gamma}{2},\qquad
 g_b\coloneqq\frac{g}{2}\left(1-\frac b\gamma\right),\qquad
 |\lambda|\,\|\mathcal V\|_{\mu,1}\le\min\{c_\theta,g_b/C_\theta\}.
 \label{eq:working-range}
\end{equation}
Then \(K_\lambda\ge b(\1-P_\Omega)+g_b Q\).
Every vector on \(I\) extended by the vacuum outside \(I\) has the form \(A\Omega_\at\) with \(A\in\A_I\).
On these vectors \(\1-P_\Omega\) and \(Q\) act as \(F_I\) and \(Q_I\).
By \eqref{eq:vacuum-interval} we therefore obtain in \(\A_I\)
\begin{equation}
 H_I^{\Psi_\lambda}\ge b F_I+g_b Q_I .
 \label{eq:split-gap}
\end{equation}
The physical open chain can still have low-energy edge states, since \(H_I^{\Psi_\lambda}\) need not coincide with \(\sigma_\lambda(H_I^{\Phi_\lambda})\).

\emph{Energy cost at the ends of the interval.}
Terms disjoint from \(I\) commute with the transitions.
We write \(J\pitchfork I\) if \(J\) meets both \(I\) and \(I^c\).
For \(J\pitchfork I\), \eqref{eq:transitions} gives
\[
 \ell_{I,j}^*\Psi_\lambda(J)\ell_{I,j}
 =|j\rangle\langle j|\,\mathbb E_{I^c}^\vac(\Psi_\lambda(J)).
\]
The contribution of \(\Psi_\lambda(J)\) to the energy released is therefore
\begin{equation}
 R_{I,J}\coloneqq-\sum_{j=1}^{d_I-1}\operatorname{Re}\bigl(\ell_{I,j}^*[\Psi_\lambda(J),\ell_{I,j}]\bigr)=\operatorname{Re}\bigl(F_I\Psi_\lambda(J)\bigr)-F_I\mathbb E_{I^c}^\vac(\Psi_\lambda(J)).
 \label{eq:crossing-released}
\end{equation}
Since \(\mathbb E_{I^c}^\vac\) is contractive, \(\|R_{I,J}\|\le2\|\Psi_\lambda(J)\|\).

To control this contribution by the number of excited sites, we show that \(R_{I,J}P_J^\vac=0\).
Since \(\Psi_\lambda(J)P_J^\vac=0\) by \eqref{eq:vacuum-interval} and \(F_I\) commutes with \(P_J^\vac\), we have \(\operatorname{Re}(F_I\Psi_\lambda(J))P_J^\vac=0\).
Taking the vacuum matrix element on \(I\cap J\) in \(\Psi_\lambda(J)P_J^\vac=0\) gives \(\mathbb E_{I^c}^\vac(\Psi_\lambda(J))P_{J\setminus I}^\vac=0\).
Since \(P_J^\vac\le P_{J\setminus I}^\vac\), the second term in \eqref{eq:crossing-released} also vanishes on the range of \(P_J^\vac\).
By self-adjointness \(P_J^\vac R_{I,J}=0\) as well, so the norm bound on \(R_{I,J}\) and \(F_J\le Q_J\) give
\begin{equation}
 R_{I,J}=F_JR_{I,J}F_J\ge-2\|\Psi_\lambda(J)\|F_J\ge-2\|\Psi_\lambda(J)\|Q_J .
 \label{eq:crossing-cost}
\end{equation}

Combining \eqref{eq:split-gap} and \eqref{eq:crossing-cost}, we obtain
\begin{equation}
 -\mathcal E_{\Psi_\lambda}(\ell_I)
 =H_I^{\Psi_\lambda}+\sum_{J\pitchfork I}R_{I,J}
 \ge
 \underbrace{bF_I+g_bQ_I\vphantom{\sum\nolimits_{J\pitchfork I}}}_{\text{gain inside }I}
 -
 \underbrace{2\sum\nolimits_{J\pitchfork I}\|\Psi_\lambda(J)\|Q_J}_{\text{possible loss at the ends of }I}.
 \label{eq:local-descent}
\end{equation}

\begin{figure}[htbp]
\centering
\begin{tikzpicture}[lattice diagram,x=.67cm,y=.34cm]
 \fill[latticeorange!12] (-.29,-8.55) rectangle (2.29,.53);
 \draw[latticeorange!85!black,thick] (0,1.35) -- (2,1.35);
 \foreach \z in {0,1,2}{\fill[latticeorange!95!black] (\z,1.35) circle[radius=2pt];}
 \node[above] at (1,1.55) {\(J\)};
 \foreach \i in {0,...,8}{
  \pgfmathtruncatemacro{\midsite}{\i-3}
  \pgfmathtruncatemacro{\start}{\midsite-3}
  \pgfmathtruncatemacro{\stop}{\midsite+3}
  \ifnum\i<2 \def\shade{latticeorange!85!black}
  \else\ifnum\i>6 \def\shade{latticeorange!85!black}
  \else \def\shade{latticeblue!85!black}\fi\fi
  \draw[\shade,line width=1pt] (\start,-\i) -- (\stop,-\i);
  \foreach \j in {0,...,6}{\fill[\shade] (\start+\j,-\i) circle[radius=1.6pt];}
  \draw[black,line width=.7pt] (\midsite,-\i) circle[radius=3.5pt];
 }
 \node[right,text=latticeorange!80!black] at (3,-.5) {\(J\) extends past the right end of \(I_y\)};
 \node[right,text=latticeblue!80!black] at (6.6,-4) {\(J\subseteq I_y\)};
 \node[left,text=latticeorange!80!black] at (-1,-7.5) {\(J\) extends past the left end of \(I_y\)};
\end{tikzpicture}
\caption{All intervals \(I_y=[y-3,y+3]\) of seven sites meeting \(J=\{0,1,2\}\).
The circles mark the centers \(y\).
Each site of \(J\) belongs to seven intervals, and \(7-\diam J=5\) intervals contain \(J\).
In the other \(2\diam J=4\) cases, \(J\pitchfork I_y\) and \(\Psi_\lambda(J)\) enters the boundary sum in \eqref{eq:local-descent}.}
\label{fig:count}
\end{figure}
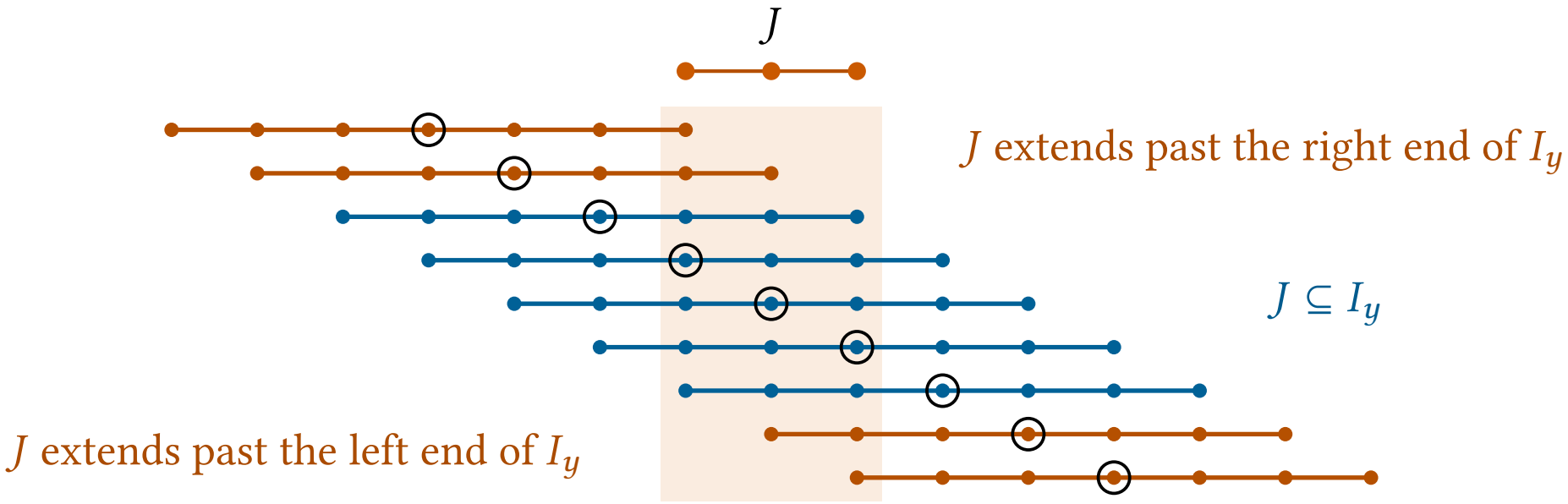

\emph{Compensating for the energy losses at the interval boundaries.}
For a single interval the term \(g_bQ_I\) need not cover the loss in \eqref{eq:local-descent}.
An excited site \(z\) just outside \(I\) contributes to \(Q_J\) when \(z\in J\), but contributes nothing to \(Q_I\).
We therefore fix an odd length \(n=2k+1\) and sum over all intervals \(I_y\coloneqq[y-k,y+k]\) centered at \(y\in\Z\).
For each site \(z\), the gain \(g_bq_z\) occurs \(n\) times, whereas a fixed term \(\Psi_\lambda(J)\) contributes to the loss at most \(2\diam J\) times (Figure~\ref{fig:count}).
To localize the transitions near \(x\), we sum \eqref{eq:local-descent} with weights that decay with \(|y-x|\) but vary by at most a factor \(\E\) over \(n\) sites,
\begin{equation}
 w_x(y)\coloneqq\exp\bigl(-(|y-x|/n)^\theta\bigr).
 \label{eq:weights}
\end{equation}

For each \(z\), the \(n\) intervals containing \(z\) contribute at least \((n/\E)w_x(z)\) to the coefficient of \(q_z\) in \(\sum_y w_x(y)Q_{I_y}\).
When \(J\pitchfork I_y\), the weight \(w_x(y)\) can be much larger than \(w_x(z)\) for \(z\in J\).
Since \(|y-z|\le k+\diam J\), we can use the decay of \(\|\Psi_\lambda(J)\|\) in \eqref{eq:bulk-dynamics} to compensate for the factor \(w_x(y)/w_x(z)\) in the sum over \(J\).

\begin{samepage}
\begin{lemma}[Weighted sum of boundary losses]
\label{lem:weighted-release}
For \(a>0\) and \(0<\theta\le1\) there is a constant \(C=C(a,\theta)>0\) such that for every interaction \(\Psi\) on intervals with \(\|\Psi\|_{a,\theta}<\infty\), every odd integer \(n=2k+1\ge1\) with \(n^{-\theta}\le a/2\) and every \(x\in\Z\),
\begin{equation}
 2\sum_y w_x(y)\sum_{J\pitchfork I_y}\|\Psi(J)\|Q_J
 \le \frac{C}{n}\|\Psi\|_{a,\theta}\sum_y w_x(y)Q_{I_y}.
 \label{eq:weighted-loss}
\end{equation}
\end{lemma}
\end{samepage}

We prove Lemma~\ref{lem:weighted-release} in Section~\ref{sec:sum-boundary}.

For \(a,C_\theta\) as in \eqref{eq:bulk-dynamics}, choose the smallest odd \(n\ge1\) such that
\begin{equation}
 n^{-\theta}\le a/2,\qquad \frac{C(a,\theta)C_\theta}{n}\le g_b .
 \label{eq:choice-n}
\end{equation}
When we sum \eqref{eq:local-descent} with weights \(w_x(y)\), \eqref{eq:weighted-loss} and \eqref{eq:choice-n} bound the total loss by \(g_b\sum_y w_x(y)Q_{I_y}\).
Together with \(x\in I_x\) and \(w_x(x)=1\), this gives
\begin{equation}
 q_x\le F_{I_x}\le\sum_y w_x(y)F_{I_y},\qquad
 -\sum_y w_x(y)\mathcal E_{\Psi_\lambda}(\ell_{I_y})
 \ge b\sum_y w_x(y)F_{I_y}.
 \label{eq:weighted}
\end{equation}

Both sums in \eqref{eq:weighted} converge absolutely in norm.
Indeed, \(\sum_y w_x(y)<\infty\), and the identity in \eqref{eq:local-descent} with \(\|R_{I,J}\|\le2\|\Psi_\lambda(J)\|\) gives \(\|\mathcal E_{\Psi_\lambda}(\ell_{I_y})\|\le 2n\|\Psi_\lambda\|_1\).

\emph{Transitions supported in \(U\).}
We now define the finite family \(B\) of transitions in the original coordinates.
Proposition~\ref{prop:transitions} will bound the errors in passing from \eqref{eq:weighted} for \(\Psi_\lambda\) to \eqref{eq:detect} and \eqref{eq:release} for \(\Xi\).

We need each \(B_{y,j}\) to be supported in \(U\) because even a small tail of \(\sigma_\lambda^{-1}(\ell_{I_y,j})\) in \(U^c\) can have an arbitrarily large commutator with a term of \(\Xi\) supported there.
For an integer \(r\ge n\), we omit intervals with \(|y-x|>r\) and use \eqref{eq:local-map} to approximate each remaining transition on \(I_y^{(r)}\).
Since both expressions in \eqref{eq:energy-change} are quadratic, we use the square root of \(w_x(y)\) to define
\begin{equation}
 B_{y,j}\coloneqq w_x(y)^{1/2}\mathbb E_{I_y^{(r)}}^\vac
                 \bigl(\sigma_\lambda^{-1}(\ell_{I_y,j})\bigr),
 \qquad |y-x|\le r,\quad 1\le j<d_{I_y}.
 \label{eq:local-transitions}
\end{equation}
Write \(D_x\coloneqq\dist(x,U^c)\) for \(x\in\Z\).
We require \(4r\le D_x\) so that each \(I_y^{(r)}\) lies at distance at least \(r\) from \(U^c\).
Indeed, for \(|y-x|\le r\) and \(n\le r\), we have \(I_y^{(r)}=[y-k-r,y+k+r]\subseteq[x-3r,x+3r]\).
Terms supported in \(U^c\) commute with \(B_{y,j}\), and \(\Xi(Z)=\Phi_\lambda(Z)\) for \(Z\subseteq U\).
Thus
\[
 (\delta_\Xi-\delta_{\Phi_\lambda})(B_{y,j})=\sum_{\substack{Z\cap I_y^{(r)}\ne\varnothing\\ Z\cap U^c\ne\varnothing}} [\Xi(Z)-\Phi_\lambda(Z),B_{y,j}].
\]
Every \(Z\) in this sum has diameter at least \(r\).
Since \(\Phi_0\) has finite range and \(\|\mathcal V\|_{\mu,1}<\infty\), Definition~\ref{def:agreement} gives an exponentially small bound in \(r\), uniform in \(\Xi\).

\begin{samepage}
\begin{proposition}[Local transitions near a prescribed site]
\label{prop:transitions}
Let \(\Phi_0,\omega_0,\mu,\theta\) be as in Proposition~\ref{prop:flow} and fix \(0\le E_*<\gamma\).
With \(b,g_b\) as in \eqref{eq:working-range}, choose \(n=2k+1\) by \eqref{eq:choice-n} and put \(I_x=[x-k,x+k]\).
There are \(c,C>0\) depending only on \(\Phi_0,\mu,\theta,E_*\) with the following property.
Let \(\mathcal V\) be an interaction with \(\|\mathcal V\|_{\mu,1}<\infty\) and choose \(\lambda\) satisfying \eqref{eq:working-range}.
Fix \(U\subseteq\Z\) and let \(\Xi\) be any interaction that agrees with \(\Phi_\lambda\) in \(U\).
For every \(x\in U\) and \(r\in\N\) with \(n\le r\le D_x/4\), the family \(B\) in \eqref{eq:local-transitions} satisfies
\begin{equation}
 \sigma_\lambda^{-1}(q_x)\le\sigma_\lambda^{-1}(F_{I_x})\le F(B)+C\E^{-cr^\theta}\1,\qquad
 -\mathcal E_\Xi(B)\ge bF(B)-C\E^{-cr^\theta}\1 .
 \label{eq:approx-release}
\end{equation}
For \(\lambda=0\) we may take \(\theta=1\), with \(n,c,C\) depending only on \(\Phi_0\) and \(E_*\).
\end{proposition}
\end{samepage}

We prove Proposition~\ref{prop:transitions} in Section~\ref{sec:localize-transitions}.

\subsection{Local determination and uniqueness}
\label{sec:proof-expectations}

We now combine Proposition~\ref{prop:transitions} with \eqref{eq:conditional-site} to complete the proof of Theorem~\ref{thm:periodic-chain}.
For \(n\le r\le D_x/4\), \eqref{eq:approx-release} gives \eqref{eq:detect} and \eqref{eq:release} with \(\varepsilon=C\E^{-cr^\theta}\).
For \(4n\le D_x<\infty\) we take \(r=\lfloor D_x/4\rfloor\ge D_x/8\), and for \(D_x=\infty\) we let \(r\to\infty\).
If \(D_x<4n\), including \(x\notin U\), we use \(q_x\le\1\) and enlarge \(C\).
In both cases of Section~\ref{sec:released-energy}, the supremum over states supported on \(\operatorname{ran}P\) satisfies
\begin{equation}
 \sup_\rho p_x(\rho)=\|P\pi_\at(q_x)P\|\le C\E^{-cD_x^\theta}\qquad(x\in\Z).
 \label{eq:site}
\end{equation}

Let \(A\in\A_Y\) with \(\varnothing\ne Y\Subset U\).
For any finite \(X\) with \(Y\subseteq X\subseteq U\), we approximate \(\sigma_\lambda(A)\) by \(A_X\coloneqq\mathbb E_X^\vac(\sigma_\lambda(A))\).
The conditional expectation preserves the vacuum, so
\[
 \omega_\at(A_X)=\omega_\at(\sigma_\lambda(A))=\omega_\lambda(A).
\]
Using \(\pi(A)=\pi_\at(\sigma_\lambda(A))\) and \(\|A_X\|\le\|A\|\), we obtain
\begin{align}
 \|P(\pi(A)-\omega_\lambda(A)\1)P\|
 &=\|P\pi_\at(\sigma_\lambda(A)-A_X)P+P\pi_\at(A_X^\circ)P\|\notag\\
 &\le\|\sigma_\lambda(A)-A_X\|+\|P\pi_\at(A_X^\circ)P\|\notag\\
 &\le C\|A\|\left[
   \sum_{y\in Y}\E^{-a\dist(y,X^c)^\theta}
   +\left(\sum_{z\in X}\E^{-cD_z^\theta}\right)^{1/2}\right].
 \label{eq:local-vacuum}
\end{align}
In the last inequality we use \eqref{eq:local-map} to bound \(\|\sigma_\lambda(A)-A_X\|\) and \eqref{eq:excitation-expectations} with \eqref{eq:site} to bound \(\|P\pi_\at(A_X^\circ)P\|\).

For \(U\ne\Z\), enlarging \(X\) can reduce the sum over \(y\) in \eqref{eq:local-vacuum} but increases the sum over \(z\).
We choose
\[
 X\coloneqq\bigcup_{y\in Y}\{z\in\Z\mid |z-y|\le D_y/2\}.
\]
Let \(c'>0\) satisfy \(c'\le a/2^\theta\) and \(c'<c/2^{1+\theta}\).
Since \(\dist(y,X^c)>D_y/2\), the first sum in \eqref{eq:local-vacuum} is at most \(\sum_{y\in Y}\E^{-c'D_y^\theta}\).
The interval around \(y\) contains at most \(D_y+1\) sites \(z\), all with \(D_z\ge D_y-|z-y|\ge D_y/2\).
By subadditivity of the square root,
\[
 \left(\sum_{z\in X}\E^{-cD_z^\theta}\right)^{1/2}
 \le\sum_{y\in Y}\sqrt{D_y+1}\,\E^{-(c/2)(D_y/2)^\theta}
 \le C'\sum_{y\in Y}\E^{-c'D_y^\theta}.
\]

For \(U=\Z\) we have \(D_z=\infty\) for all \(z\), so the right side of \eqref{eq:local-vacuum} tends to zero as \(X\nearrow\Z\).

This proves \eqref{eq:target-low-energy} for both choices of \(\pi,P\).
For \(P=|\Omega_\rho\rangle\langle\Omega_\rho|\) we obtain \eqref{eq:target-local} by taking the supremum over \(\rho\in\LG_{\Phi_\lambda}(U)\).
Taking \(U=\Z\) in \eqref{eq:target-local} shows that every ground state of \(\Phi_\lambda\) agrees with \(\omega_\lambda\) on \(\A_\loc\) and hence on \(\A\) by continuity.

It remains to choose the coupling thresholds in Theorem~\ref{thm:periodic-chain}.
For part~1 take \(E_*=0\) and \(\theta=1/2\) in \eqref{eq:working-range}, so \(g_b=g/4\).
Set
\[
 c_{\mathrm{gap}}\coloneqq\min\{c_{1/2},g/(4C_{1/2})\},\qquad
 C_{\mathrm{gap}}\coloneqq\gamma C_{1/2}/g .
\]
For \(|\lambda|\le\lambda_{\mathrm{gap}}\), \eqref{eq:stable-gap} gives \(|\gamma_\lambda-\gamma|\le C_{\mathrm{gap}}c_{\mathrm{gap}}\le\gamma/4\).
Proposition~\ref{prop:flow}\textup{(i)} gives \eqref{eq:ground-state-transport} and the bound on \(\|\eta_s\|_{a,1/2}\).
As each \(\alpha_s\) is isometric, norm continuity of \(s\mapsto\alpha_s(A)\) extends from \(\A_\loc\) to \(\A\) by density.

For \(E_*,\theta\) as in part~2, choose \(0<c_{\mathrm{wc}}\le c_{\mathrm{gap}}\) so that \(\gamma-C_{\mathrm{gap}}c_{\mathrm{wc}}>E_*\) and \eqref{eq:working-range} holds for \(|\lambda|\le\lambdaWC\).
By uniqueness the state constructed for this \(\theta\) coincides with the ground state in part~1.
For \(\lambda=0\) we use \eqref{eq:local-map} and \eqref{eq:approx-release} with \(\theta=1\) to obtain exponential decay in \eqref{eq:target-low-energy} and \eqref{eq:target-local} with constants depending only on \(\Phi_0\) and \(E_*\).
\qed

\section{A lower bound on the energy per excited site}
\label{sec:energy}

To prove Proposition~\ref{prop:chain-energy}, we first construct \(\sigma_0\) and prove \eqref{eq:local-map} with \(\theta=1\) for both \(\sigma_0\) and \(\sigma_0^{-1}\).
The estimate for \(\sigma_0\) controls the decay of the interaction \(\Psi_0\) on intervals that we construct in Section~\ref{sec:intervals}.
We use the estimate for \(\sigma_0^{-1}\) to approximate the projections \(\sigma_0^{-1}(q_x)\) by observables near \(x\), uniformly in \(x\).
These approximations allow us to count excited sites using translation averages in the original coordinates, even though \(\sigma_0\) need not commute with translations.

\subsection{The transformation to product-vacuum coordinates}
\label{sec:vacuum-map}

For each finite interval \(I\), we sum the terms \(\Phi_0(Z)\) for which \(I\) is the smallest interval containing~\(Z\).
The resulting interaction generates the same dynamics, with derivation \(\I\delta_{\Phi_0}\) in the convention of De Roeck, Fraas, and de O.~Carvalho.
For every \(A\in\A_\loc\) with \(\omega_0(A)=0\), the GNS gap gives
\(
 \omega_0(A^*\delta_{\Phi_0}(A))\ge\gamma\,\omega_0(A^*A)
\).
By \cite[Eq.~(5), Theorem~2.1 and footnote~1]{DRFC}, we may therefore choose \(\sigma_0\) in \eqref{eq:coordinates} to be the automorphism generated on \(0\le v\le1\) by continuous interaction terms \(D_v(I)\) satisfying
\[
 \sup_v\|D_v(I)\|\le C\E^{-c|I|}.
\]
As exactly \(\ell\) intervals of length \(\ell\) contain any given site, \(\sup_v\|D_v\|_{\mu,1}<\infty\) for \(0<\mu<c\).

We prove the bound in \eqref{eq:local-map} with a general flow \(\alpha_{s,t}\) in place of \(\sigma_\lambda^{\pm1}\), so that it applies both to \(\sigma_0^{\pm1}\) and to the compositions with the spectral flow in Section~\ref{sec:stability}.
Let \(D_v\) be any interaction with continuous terms on a bounded time interval and \(\sup_v\|D_v\|_{\mu,\theta}<\infty\), where \(0<\theta\le1\).
We use the convention
\begin{equation}
 \partial_v\alpha_{s,v}(A)=\I\alpha_{s,v}(\delta_{D_v}(A)),\qquad
 \alpha_{s,s}=\mathrm{id},\qquad A\in\A_\loc .
 \label{eq:path-convention}
\end{equation}
Fix times \(s<t\) in this interval.
The constants below depend only on \(\mu,\theta\), the length of the time interval and the uniform norm bound on \(D_v\).

Reducing the rate to \(\mu/2\) gives \(\sum_{Z\ni x,y}\|D_v(Z)\|\le C(1+d(x,y))^{-2}\E^{-(\mu/2)d(x,y)^\theta}\).
For \(\varnothing\ne X\subseteq T\Subset\Z\), \(A\in\A_X\) and local \(B\in\A_{T^c}\), the Lieb--Robinson bound \cite[Corollary~3.6(i)]{NSY19} gives
\[
 \|[\alpha_{s,t}(A),B]\|
 \le C\|A\|\|B\|\sum_{x\in X}\sum_{y\in T^c}
          (1+d(x,y))^{-2}\E^{-(\mu/2)d(x,y)^\theta}.
\]
We bound the exponential by its value at \(\dist(x,T^c)\) and sum over \(y\).
Applying \cite[Corollary~4.4]{NSY19} with the product state \(\omega_\at\) gives \eqref{eq:local-map}.

The interaction \(-D_{s+t-v}\) generates \(\alpha_{s,t}^{-1}\) on \([s,t]\), so \eqref{eq:local-map} holds for both \(\sigma_0\) and \(\sigma_0^{-1}\) with \(\theta=1\).
By \eqref{eq:path-convention}, \(\alpha_{s,t}=\alpha_{s,u}\circ\alpha_{u,t}\) for \(s\le u\le t\).
To compose two automorphisms we concatenate their paths in this order, with zero speed at the join.
The resulting automorphism satisfies \eqref{eq:local-map} with the smaller of the two decay exponents.

\subsection{The interaction in product-vacuum coordinates}
\label{sec:intervals}

We construct \(\Psi_0\) by requiring that its Hamiltonian on each interval reproduce the bulk energy when the exterior spins are in the vacuum.
We also need each term \(\Psi_0(I)\) to annihilate the local vacuum vector.
We achieve both objectives by taking differences at the two endpoints of each interval, as in the decomposition of Kapustin and Sopenko \cite[Appendix~C, Eqs.~(C2)--(C5)]{KS22}.
We use vacuum expectations in place of normalized traces.

We give the construction for a general automorphism \(\alpha\) satisfying \eqref{eq:local-map}, since we will use it again in Section~\ref{sec:stability}.
As in \cite[Section~5.4]{NSY19}, we split each transformed interaction term \(B=\alpha(\Phi(Z))\) into local observables.
To fix the exterior of an interval \(J\) in the vacuum and subtract the vacuum energy, we require that the pieces of \(B\) assigned to subintervals of \(J\) sum to \(\mathbb E_J^\vac B-\omega_\at(B)\1\).

For a nonempty finite interval \(I=[u,v]\) put
\begin{equation}
 \Delta_I\coloneqq\mathbb E_I^\vac-\mathbb E_{[u+1,v]}^\vac
                    -\mathbb E_{[u,v-1]}^\vac+\mathbb E_{[u+1,v-1]}^\vac ,
 \label{eq:interval-difference}
\end{equation}
where an interval with left endpoint greater than its right endpoint is empty and \(\mathbb E_\varnothing^\vac B=\omega_\at(B)\1\).
Summing the differences at both endpoints gives, for each finite interval \(J\),
\begin{equation}
 \sum_{I\subseteq J}\Delta_I B=\mathbb E_J^\vac B-\omega_\at(B)\1,\qquad
 \mathbb E_J^\vac\Delta_I B=
 \begin{cases}
  \Delta_I B,& I\subseteq J,\\
  0,& I\not\subseteq J.
 \end{cases}
 \label{eq:sum-intervals}
\end{equation}
Here and below sums over intervals run over nonempty finite intervals.
The second identity uses \(\mathbb E_J^\vac\mathbb E_I^\vac=\mathbb E_{J\cap I}^\vac\).
If \(J\) misses either endpoint of \(I\), the corresponding differences cancel.

To obtain terms that annihilate the vacuum, De Roeck and Sch\"utz \cite[Eq.~(2.3)]{DeRoeckSchuetz17} and Gioia, Moudgalya, and Motrunich \cite[proof of Proposition~9]{GMM25} expand in onsite operators and separate the terms that create excitations from the vacuum.
Li and Zou \cite[Supplement, Lemma~III.3]{LiZou} apply the energy filter of Kitaev \cite[Proposition~D.1]{Kitaev06} and then take local vacuum expectations.

We show that \eqref{eq:interval-difference} preserves exponential decay.
In Section~\ref{sec:stability} we will also apply it to sums of commutators, so we estimate the contributions to each interval separately.

\begin{lemma}[Decomposition of the transformed interaction into intervals]
\label{lem:intervals}
Fix \(0<\theta\le1\) and \(\mu>0\), and let \(\alpha\) be an automorphism of \(\A\) satisfying \eqref{eq:local-map} with \(\alpha\) in place of \(\sigma_\lambda^{\pm1}\) for this \(\theta\).
There exist \(0<\mu'<\mu\) and \(C>0\), depending only on \(\mu,\theta\) and the constants in \eqref{eq:local-map}, with the following property.
For each interaction \(\Phi\) with \(\|\Phi\|_{\mu,\theta}<\infty\), define \(\Psi\coloneqq\mathcal S_\alpha\Phi\) by
\begin{equation}
 (\mathcal S_\alpha\Phi)(X)\coloneqq
 \begin{cases}
  \displaystyle\sum_Z\Delta_X\alpha(\Phi(Z)),& X\text{ is an interval},\\
  0,&\text{otherwise}.
 \end{cases}
 \label{eq:interval-interaction}
\end{equation}
Then \(\|\Psi\|_{\mu',\theta}\le C\|\Phi\|_{\mu,\theta}\).
More precisely, for every decomposition of each \(\Phi(Z)\) into a finite sum of operators \(\Phi_j(Z)\in\A_Z\),
\begin{equation}
 \|\Psi\|_{\mu',\theta}
 \le\sup_{x\in\Z}\sum_{I\ni x}\E^{\mu'(\diam I)^\theta}
             \sum_{Z,j}\|\Delta_I\alpha(\Phi_j(Z))\|
 \le C\sup_{x\in\Z}\sum_{Z\ni x}\E^{\mu(\diam Z)^\theta}\sum_j\|\Phi_j(Z)\|.
 \label{eq:absolute-intervals}
\end{equation}

The dynamics and the interaction satisfy
\begin{equation}
 \tau_t^\Psi=\alpha\circ\tau_t^\Phi\circ\alpha^{-1}\quad(t\in\R),
 \qquad
 \mathcal S_{\mathrm{id}}\Psi=\Psi .
 \label{eq:transform}
\end{equation}

If \(\omega_\at\) is a ground state of \(\Psi\) with GNS Hamiltonian \(K\), then \eqref{eq:vacuum-interval} holds with \(\Psi,K\) in place of \(\Psi_\lambda,K_\lambda\).
\end{lemma}

\begin{proof}
\emph{Decay of the interval terms.}
The map \(\Delta_I\) vanishes on observables whose support misses either endpoint of \(I=[u,v]\).
Set \(r\coloneqq\max\{\dist(u,Z),\dist(v,Z)\}\).
For \(r\ge1\), the set \(Z^{(r-1)}\) misses at least one endpoint.
Applying \eqref{eq:local-map} with \(T=Z^{(r-1)}\) and using \(\|\Delta_I\|\le4\) gives
\[
 \|\Delta_I\alpha(B)\|\le C|Z|\,\|B\|\E^{-ar^\theta}
 \qquad(B\in\A_Z).
\]
This holds also for \(r=0\).
Since \(\diam I\le\diam Z+2r\) and \(Z\) meets \([u-r,u+r]\), we obtain for \(0<a'<\min\{\mu,2^{-\theta}a\}\)
\begin{align*}
 &\E^{a'(\diam I)^\theta}\sum_{Z,j}\|\Delta_I\alpha(\Phi_j(Z))\|\\
 &\qquad\le C\sum_{r\ge0}(2r+1)\E^{-(a-2^\theta a')r^\theta}
       \sup_y\sum_{Z\ni y}|Z|\E^{a'(\diam Z)^\theta}\sum_j\|\Phi_j(Z)\|.
\end{align*}
Here \(|Z|\le 1+\diam Z\), so \(|Z|\E^{a'(\diam Z)^\theta}\le C'\E^{\mu(\diam Z)^\theta}\).
Exactly \(d+1\) intervals of diameter \(d\) contain any given site.
Summing over \(d\) at any smaller rate \(0<\mu'<a'\) proves \eqref{eq:absolute-intervals}.
Taking a single summand for each \(Z\) gives absolute convergence in \eqref{eq:interval-interaction}.

\emph{The dynamics generated by \(\Psi\).}
For every \(B\in\A\) we have \(\mathbb E_J^\vac B\to B\) in norm as \(J\nearrow\Z\), since the maps \(\mathbb E_J^\vac\) are contractive and eventually fix each local observable.
Let \(X,\Lambda\Subset\Z\) and \(A\in\A_X\).
We apply \eqref{eq:sum-intervals} to \(B=\alpha(H_\Lambda^\Phi)\), take the commutator with \(A\) and let \(J\nearrow\Z\).
The scalar term drops out and we obtain
\[
 [\alpha(H_\Lambda^\Phi),A]
 =\sum_{I:\,I\cap X\ne\varnothing}\ \sum_{Z\subseteq\Lambda}
     [\Delta_I\alpha(\Phi(Z)),A]
 \ \longrightarrow\ \delta_\Psi(A)
 \qquad(\Lambda\nearrow\Z).
\]
For the limit in \(\Lambda\) we used \eqref{eq:interval-interaction} and absolute convergence of the double sum over all \(Z\) and all \(I\) meeting \(X\), by \eqref{eq:absolute-intervals}.

By conjugation the dynamics generated by \(\alpha(H_\Lambda^\Phi)\) converge to \(\alpha\circ\tau_t^\Phi\circ\alpha^{-1}\).
They also converge to \(\tau_t^\Psi\) by the Trotter--Kato theorem, since their generators converge on the core \(\A_\loc\) of \(\I\overline{\delta_\Psi}\).
Finally \eqref{eq:sum-intervals} gives \(\Delta_J\Delta_I=0\) for \(J\ne I\) and \(\Delta_I^2=\Delta_I\), which proves the second identity in \eqref{eq:transform}.

\emph{The interval Hamiltonians and the vacuum.}
For \(A\in\A_I\), the map \(\mathbb E_I^\vac\) takes \([\Psi(J),A]\) to \([\mathbb E_I^\vac\Psi(J),A]\).
By \eqref{eq:sum-intervals} only the terms with \(J\subseteq I\) survive, so
\[
 \mathbb E_I^\vac(\delta_\Psi(A))=[H_I^\Psi,A].
\]
Since the vacuum is invariant, \(\omega_\at([H_I^\Psi,A])=0\) for every \(A\in\A_I\).
Thus \(H_I^\Psi\) commutes with the rank-one projection \(P_I^\vac\).
Since \(\omega_\at(\Delta_J B)=0\) for every \(B\) by \eqref{eq:interval-difference}, the vacuum eigenvalue of \(H_I^\Psi\) is zero.
Induction on \(|I|\) now gives \(\Psi(I)P_I^\vac=0\), since every term on a proper subinterval already annihilates \(P_I^\vac\).
For the second identity in \eqref{eq:vacuum-interval} we then have
\[
 \langle A\Omega_\at,K A\Omega_\at\rangle
  =\omega_\at(A^*\delta_\Psi(A))
  =\omega_\at(A^*[H_I^\Psi,A])=\omega_\at(A^*H_I^\Psi A). \qedhere
\]
\end{proof}

When \(\omega_\at\) is a ground state as in Lemma~\ref{lem:intervals}, \eqref{eq:vacuum-interval} gives \(\Psi(I)=F_I\Psi(I)F_I\).
For \(X\Subset\Z\) and \(A\in\A_X\), expanding \(K A\Omega_\at=\delta_\Psi(A)\Omega_\at\) gives
\begin{equation}
 K A\Omega_\at=\sum_{I:\,I\cap X\ne\varnothing}\Psi(I)A\Omega_\at,\qquad
 \pm\Psi(I)\le\|\Psi(I)\|F_I\le\|\Psi(I)\| Q_I .
 \label{eq:local-k}
\end{equation}

We now apply Lemma~\ref{lem:intervals} to the unperturbed interaction \(\Phi_0\) and set \(\Psi_0\coloneqq\mathcal S_{\sigma_0}\Phi_0\).
By \eqref{eq:coordinates} and \eqref{eq:transform}, \(\omega_\at\) is a ground state of \(\Psi_0\) with GNS Hamiltonian \(K_0\).
Since \(\Phi_0\) has finite range and \(\sigma_0\) satisfies \eqref{eq:local-map} with \(\theta=1\), we obtain \eqref{eq:bulk-dynamics} and \eqref{eq:vacuum-interval} at \(\lambda=0\), with exponential decay.

\subsection{Translation averages and the density of excitations}

We now use uniqueness among \(T_m\)-invariant ground states to rule out a positive density of excited sites at vanishing energy per site.
Since \(\sigma_0\) need not commute with translations, we will average translates of the states in the original coordinates.

\begin{lemma}[Vanishing excitation density at sublinear energy]
\label{lem:chain-averages}
Assume the hypotheses on \(\Phi_0,\omega_0\) in Theorem~\ref{thm:periodic-chain}.
Along any sequence of lengths \(N\to\infty\), let \(\Lambda_N\) be intervals of length \(N\) and \(\psi_N\in\Dom(K_0)\) unit vectors.
Then
\begin{equation}
 \langle\psi_N,K_0\psi_N\rangle=o(N)
 \quad\Longrightarrow\quad
 \lim_{N\to\infty}\frac1N\langle\psi_N,Q_{\Lambda_N}\psi_N\rangle=0 .
 \label{eq:chain-density}
\end{equation}
\end{lemma}

\begin{proof}
\emph{Translation averages.}
Let \(\rho_N(A)\coloneqq\langle\psi_N,\sigma_0(A)\psi_N\rangle\) be the state in the original coordinates.
To average over translations by multiples of \(m\), we partition the chain into cells \(C_j\coloneqq jm+\{0,\ldots,m-1\}\), \(j\in\Z\), and put
\[
 J_N\coloneqq\{j\in\Z\,|\, C_j\cap \Lambda_N\ne\varnothing\},\qquad
 \overline\rho_N\coloneqq\frac1{|J_N|}\sum_{j\in J_N}\rho_N\circ T_{jm}.
\]
Assign each interaction term to the cell containing its leftmost site and define
\[
 h_{\mathrm{cell}}\coloneqq\sum_{\min Z\in C_0}\Phi_0(Z),\qquad
 G_N\coloneqq\sum_{j\in J_N}T_{jm}(h_{\mathrm{cell}}).
\]
We derive a version of Matsui's estimate \cite[Lemma~2.4, Eq.~(2.6)]{Matsui98} on the chain of cells by applying \eqref{eq:released-energy} to the transition operators used by Tasaki \cite[Eqs.~(5.6)--(5.8)]{Tasaki}.
Choose an integer \(r\ge0\) so that \(h_{\mathrm{cell}}\) acts on cells \(0,\ldots,r\), and let \(X_N\) be the union of cells \(\min J_N,\ldots,\max J_N+r\).
Choose an orthonormal basis \((u_k)_k\) of \(\mathcal H_{X_N}\) with \(u_0\) a ground vector of \(G_N\).
We take \(B_k=|u_0\rangle\langle u_k|\) for all \(k\), including \(k=0\), so that \(F(B)=\1\).
The terms of \(G_N\) contribute \(G_N-\sum_k B_k^*G_N B_k=G_N-(\min\spec G_N)\1\) to \(-\mathcal E_{\Phi_0}(B)\).
At most \(2r\) other translates of \(h_{\mathrm{cell}}\) meet \(X_N\).
Each contributes at most \(2\|h_{\mathrm{cell}}\|\) in norm since \(A\mapsto\sum_k B_k^*A B_k\) is unital and positive.
With \(\pi=\pi_{\omega_\at}\circ\sigma_0\) and \(L=K_0\), \eqref{eq:released-energy} now gives
\begin{equation}
 \rho_N(G_N)-\min\spec G_N-4r\|h_{\mathrm{cell}}\|
 \le -\rho_N(\mathcal E_{\Phi_0}(B))\le\langle\psi_N,K_0\psi_N\rangle .
 \label{eq:average-energy}
\end{equation}

For any \(T_m\)-invariant state \(\xi\), we have \(\min\spec G_N\le \xi(G_N)=|J_N|\xi(h_{\mathrm{cell}})\).
Since \(\rho_N(G_N)=|J_N|\overline\rho_N(h_{\mathrm{cell}})\), \eqref{eq:average-energy} gives
\[
 \overline\rho_N(h_{\mathrm{cell}})\le\xi(h_{\mathrm{cell}})+\frac{\langle\psi_N,K_0\psi_N\rangle+4r\|h_{\mathrm{cell}}\|}{|J_N|}.
\]
The last term tends to zero by the energy assumption in \eqref{eq:chain-density} and \(m|J_N|/N\to1\).
Translation by one cell changes \(\overline\rho_N\) by at most \(2/|J_N|\) in norm, so each weak-\(*\) limit point is invariant and minimizes the energy per cell.
Applying the variational principle \cite[Theorem~2]{BKR78} to the chain of cells \(C_j\), we conclude that each limit point is a ground state of \(\Phi_0\).
Uniqueness among \(T_m\)-invariant ground states and weak-\(*\) compactness now give \(\overline\rho_N\to\omega_0\).

\emph{Counting excitations.}
This convergence controls averages of translates of each fixed observable, but the projections \(\sigma_0^{-1}(q_x)\) need not be translates of one another.
To compare them, translate their respective cells to \(C_0\) and put
\[
 A_{j,a}\coloneqq T_{-jm}\bigl(\sigma_0^{-1}(q_{jm+a})\bigr),
 \qquad j\in\Z,\quad 0\le a<m .
\]
By \(T_m\)-invariance, \(\omega_0(A_{j,a})=\omega_\at(q_{jm+a})=0\).
For each integer \(R\ge0\), \eqref{eq:local-map} places all \(A_{j,a}\) within \(C\E^{-cR}\) of the unit ball of \(\A_{[-R,m-1+R]}\).
These balls are compact, so the family of projections is totally bounded.
Given \(\varepsilon>0\), choose a finite \(\varepsilon\)-net \(P^{(1)},\ldots,P^{(k)}\) from this family.
For each \(j,a\) some \(P^{(i)}\) satisfies \(A_{j,a}\le P^{(i)}+\varepsilon\1\).
Positivity gives a common upper bound \(\sum_iP^{(i)}+\varepsilon\1\).
Translating back by \(jm\) and summing over the cells meeting \(\Lambda_N\) gives
\[
 \frac1N\langle\psi_N,Q_{\Lambda_N}\psi_N\rangle
 \le \frac1N\sum_{j\in J_N}\sum_{a=0}^{m-1}\rho_N(T_{jm}(A_{j,a}))
 \le\frac{m|J_N|}{N}\left(\varepsilon+\sum_{i=1}^k\overline\rho_N(P^{(i)})\right).
\]
For each \(i\) we have \(\overline\rho_N(P^{(i)})\to\omega_0(P^{(i)})=0\).
Letting \(\varepsilon\searrow0\) proves \eqref{eq:chain-density}.
\end{proof}

Li and Zou \cite[Supplement, Lemmas~VI.4 and~VI.5]{LiZou} compare states on rings of different lengths to bound the energy per excited site.
Lemma~\ref{lem:chain-averages} allows us to prove the bound directly on the infinite chain.

\begin{proof}[Proof of Proposition~\ref{prop:chain-energy}]
We first bound \(Q_I\) in terms of \(H_I^{\Psi_0}\) for long intervals \(I\) and then sum over translates of one such interval to obtain \eqref{eq:coercivity}.
Fix \(\kappa>0\).
We claim that for all sufficiently large \(N\),
\begin{equation}
 \frac{\kappa}{N}Q_I\le H_I^{\Psi_0}
 \qquad\text{for every interval \(I\) of \(N\) sites}.
 \label{eq:interval-cost}
\end{equation}
Each site belongs to \(N\) intervals of length \(N\), so the factor \(1/N\) cancels in the sum.
We will choose \(\kappa\) large enough to dominate the contribution from terms crossing the interval boundaries.

Suppose there are intervals \(\Lambda_N\) of lengths \(N\to\infty\) and vectors in \(\mathcal H_{\Lambda_N}\) violating \eqref{eq:interval-cost}.
By \eqref{eq:vacuum-interval} and \eqref{eq:local-excitations}, both \(H_{\Lambda_N}^{\Psi_0}\) and \(Q_{\Lambda_N}\) annihilate the local vacuum.
Subtracting the vacuum component therefore changes neither quadratic form.
We normalize the remaining vectors and extend them by the vacuum outside \(\Lambda_N\) to obtain local unit vectors \(\psi_N\perp\Omega_\at\).
By \eqref{eq:vacuum-gap} and \eqref{eq:vacuum-interval},
\[
 \gamma\le\langle\psi_N,K_0\psi_N\rangle
 =\langle\psi_N,H_{\Lambda_N}^{\Psi_0}\psi_N\rangle
 <\frac{\kappa}{N}\langle\psi_N,Q_{\Lambda_N}\psi_N\rangle\le\kappa .
\]
The energies are bounded, yet \(\langle\psi_N,Q_{\Lambda_N}\psi_N\rangle/N>\gamma/\kappa\), in contradiction to \eqref{eq:chain-density} of Lemma~\ref{lem:chain-averages}.

We sum \eqref{eq:interval-cost} over all intervals of length \(N\), adapting the argument of Li and Zou \cite[Supplement, Lemma~VI.2, Eq.~(159)]{LiZou} from rings to the infinite chain.
Exactly \(N\) of these intervals contain a given site and exactly \((N-\diam J)_+\) contain a given interval \(J\) (Figure~\ref{fig:count}).
Since \(H_I^{\Psi_0}=\sum_{J\subseteq I}\Psi_0(J)\), we obtain on local vectors
\[
 \sum_{|I|=N}Q_I=NQ,\qquad
 N K_0-\sum_{|I|=N}H_I^{\Psi_0}=\sum_J\min\{N,\diam J\}\Psi_0(J).
\]

On \(A\Omega_\at\) with \(A\in\A_X\), \(X\Subset\Z\), only intervals meeting \(X\) contribute by \eqref{eq:local-k}, and \eqref{eq:absolute-intervals} gives absolute convergence.
Using \(-\Psi_0(J)\le\|\Psi_0(J)\|Q_J\) and collecting the coefficients of each \(q_x\), we obtain
\begin{equation}
 \sum_{|I|=N}H_I^{\Psi_0}\le N K_0+C_\partial Q,\qquad
 C_\partial\coloneqq\sup_x\sum_{J\ni x}(\diam J)\|\Psi_0(J)\|<\infty .
 \label{eq:chain-interval-sum}
\end{equation}
Take \(\kappa=C_\partial+\gamma\) and fix a sufficiently large \(N\).
Summing \eqref{eq:interval-cost} over intervals of length \(N\) and applying \eqref{eq:chain-interval-sum}, we obtain
\[
 (C_\partial+\gamma)Q=\frac{\kappa}{N}\sum_{|I|=N}Q_I
 \le\sum_{|I|=N}H_I^{\Psi_0}\le NK_0+C_\partial Q
\]
on local vectors.
For each finite \(X\) the bound \((\gamma/N)Q_X\le K_0\) extends to the form domain of \(K_0\) by the core property in Section~\ref{sec:infinite-chains} applied to \(\Psi_0\).
Taking the supremum over \(X\) proves \eqref{eq:coercivity} with \(g=\gamma/N\).
\end{proof}

The compactness argument in Lemma~\ref{lem:chain-averages} gives no explicit \(N\) in \eqref{eq:interval-cost}.
Our proof therefore gives no explicit values for \(g\), the admissible perturbation strength, the minimum ring length in Section~\ref{sec:rings} or the minimum lengths \(L_0,L_1\) of the open chains in Corollary~\ref{cor:open-chain-separation}.

\section{Comparing the GNS Hamiltonians along the spectral flow}
\label{sec:stability}

With \(gQ\le K_0\) from Proposition~\ref{prop:chain-energy}, we can apply the spectral flow theorem \cite[Theorem~3.9(a)]{StabilityProduct}.
To bound \(|\gamma_\lambda-\gamma|\) as in \eqref{eq:stable-gap}, we compare \(\Psi_\lambda\) and \(\Psi_0\) in the coordinates in which both have the ground state \(\omega_\at\).
We prove
\begin{equation}
 \|\Psi_\lambda-\Psi_0\|_{a,\theta}\le C|\lambda|\,\|\mathcal V\|_{\mu,1}
 \label{eq:interaction-bound}
\end{equation}
and use \(\Psi_\lambda(I)P_I^\vac=\Psi_0(I)P_I^\vac=0\) to deduce \eqref{eq:relative}.
In this last step we follow \cite[Lemma~7.2 and Proposition~7.3]{StabilityProduct} and adapt the relative operator bounds of Bravyi, Hastings, and Michalakis \cite[Section~3]{BHM10} and Bravyi and Hastings \cite[Section~5]{BH11} to quadratic forms.

\begin{proof}[Proof of Proposition~\ref{prop:flow}]
For \(\mathcal V=0\) we take \(\sigma_\lambda=\sigma_0\), \(\eta_s=0\) and \(\Psi_\lambda=\Psi_0\).
Otherwise, replacing \(\mathcal V\) by \(\mathcal V/\|\mathcal V\|_{\mu,1}\) and \(\lambda\) by \(\lambda\|\mathcal V\|_{\mu,1}\), we may assume \(\|\mathcal V\|_{\mu,1}=1\) and \(|\lambda|\le c_\theta\).

\emph{Transport of the ground state.}
Using the map \(\mathcal S_{\sigma_0}\) from \eqref{eq:interval-interaction}, we write the bulk interaction in product-vacuum coordinates as
\[
 \mathcal S_{\sigma_0}\Phi_\lambda=\Psi_0+\lambda\mathcal W,\qquad
 \mathcal W\coloneqq\mathcal S_{\sigma_0}\mathcal V .
\]
In these fixed coordinates \(\omega_\at\) need not be a ground state of \(\Psi_0+\lambda\mathcal W\).
We use the spectral flow to choose coordinates in which the transported ground state remains the product vacuum.

By \eqref{eq:absolute-intervals} with \(\theta=1\) we have \(\|\Psi_0\|_{a_0,1}+\|\mathcal W\|_{a_0,1}\le C\) for some \(a_0>0\).
Since \(|Z|\le 1+\diam Z\), reducing the rate to \(a_0/2\) allows the extra weight \(|Z|^2\) required in \cite[Theorem~3.9(a)]{StabilityProduct}.
In the spin version of that theorem \cite[Sections~3.2 and~10]{StabilityProduct}, the excitation number for \(\omega_\at\) is \(Q\), so \eqref{eq:coercivity} gives precisely the form bound \cite[Eq.~(41)]{StabilityProduct}.

The theorem uses quasi-adiabatic continuation \cite{Hastings04,HastingsWen05} in the form of the spectral flow of Bachmann, Michalakis, Nachtergaele, and Sims \cite{BMNS12}.
For \(\mathcal W\ne0\) it gives automorphisms \(\beta_{0,s}\) with generating interaction \(\eta_s^\at\) such that \(\omega_\at\circ\beta_{0,s}\) is a ground state of \(\Psi_0+s\mathcal W\).
For \(\mathcal W=0\) we take \(\beta_{0,s}=\mathrm{id}\) and \(\eta_s^\at=0\).
The uniform bound on \(\mathcal W\) allows us to take a common interval \(|s|\le c_\theta\) for all \(\mathcal V\) with \(\|\mathcal V\|_{\mu,1}=1\).
The terms of \(\eta_s^\at\) are norm-continuous in \(s\), and for \(A\in\A_\loc\) we have
\begin{equation}
 \partial_s\beta_{0,s}(A)=\I\beta_{0,s}(\delta_{\eta_s^\at}(A)),\qquad
 \beta_{0,0}=\mathrm{id},\qquad
 \sup_{|s|\le c_\theta}\|\eta_s^\at\|_{a_1,\theta}\le C
 \label{eq:flow}
\end{equation}
for some \(a_1>0\), by \cite[Eqs.~(6), (29)--(30)]{StabilityProduct}.
Set
\[
 \sigma_s\coloneqq\beta_{0,s}\circ\sigma_0,\qquad
 \Psi_s\coloneqq\mathcal S_{\beta_{0,s}}(\Psi_0+s\mathcal W).
\]
At \(s=0\) this agrees with our definition of \(\Psi_0\) since \(\mathcal S_{\mathrm{id}}\Psi_0=\Psi_0\).
By \eqref{eq:flow}, \(v\mapsto\beta_{0,sv}\) on \(0\le v\le1\) is generated by \(s\eta_{sv}^\at\), also for \(s<0\).
In the convention \eqref{eq:path-convention}, concatenating this path with the path generated by \(D_v\) for \(\sigma_0\) gives \(\sigma_s\).
Section~\ref{sec:vacuum-map} therefore gives \eqref{eq:local-map} uniformly for \(\beta_{0,s}\) and for \(\sigma_s^{\pm1}\).
Applying \eqref{eq:transform} to the two changes of coordinates gives
\[
 \tau_t^{\Psi_s}=\beta_{0,s}\circ\tau_t^{\Psi_0+s\mathcal W}\circ\beta_{0,s}^{-1}
               =\sigma_s\circ\tau_t^{\Phi_s}\circ\sigma_s^{-1}.
\]
In the original coordinates the spectral flow and the transported ground state of \(\Phi_s\) are
\[
 \alpha_s=\sigma_0^{-1}\circ\beta_{0,s}\circ\sigma_0,\qquad
 \omega_s=\omega_\at\circ\sigma_s=\omega_0\circ\alpha_s .
\]
To identify the generator of \(\alpha_s\), fix \(s\) and set \(\eta_s\coloneqq\mathcal S_{\sigma_0^{-1}}\eta_s^\at\).
Applying \eqref{eq:transform} with \(\alpha=\sigma_0^{-1}\) and \(\Phi=\eta_s^\at\) gives
\[
 \tau_t^{\eta_s}=\sigma_0^{-1}\circ\tau_t^{\eta_s^\at}\circ\sigma_0 .
\]
Differentiating this identity at \(t=0\), we obtain
\[
 \delta_{\eta_s}(A)=\sigma_0^{-1}\bigl(\overline{\delta_{\eta_s^\at}}(\sigma_0(A))\bigr)
 \qquad(A\in\A_\loc).
\]
For \(A\in\A_X\), apply \eqref{eq:flow} to the local approximations \(\mathbb E_{X^{(r)}}^\vac\sigma_0(A)\), \(r\in\N\).
By \eqref{eq:local-map} their successive differences decay exponentially in \(r\), while \(\|\delta_{\eta_s^\at}(B)\|\le 2|X^{(r)}|\|\eta_s^\at\|_1\|B\|\) for \(B\in\A_{X^{(r)}}\).
Thus the derivatives converge uniformly in \(s\), and passing to the limit gives \eqref{eq:ground-state-transport}.

To prove norm continuity of \(\eta_s(I)\) for a fixed interval \(I\), first sum only over \(Z\subseteq I^{(R)}\) in \eqref{eq:interval-interaction}.
This finite sum is continuous since each \(\eta_s^\at(Z)\) is.
For the terms with \(\diam Z>R/2\), the bound in \eqref{eq:flow} gives
\[
 \sup_s\sup_x\sum_{\substack{Z\ni x\\\diam Z>R/2}}\E^{(a_1/2)(\diam Z)^\theta}\|\eta_s^\at(Z)\|
 \le C\E^{-(a_1/2)(R/2)^\theta}.
\]
Applying \eqref{eq:absolute-intervals} at rate \(a_1/2\) gives the same decay for their contribution to \(\eta_s(I)\).
Every other omitted \(Z\) satisfies \(\dist(Z,I)>R/2\), so the summable series over \(r\) in the proof of Lemma~\ref{lem:intervals} starts at \(r>R/2\).
Thus the finite sums converge uniformly in \(s\), proving continuity.
By \eqref{eq:absolute-intervals} and \eqref{eq:flow}, \(\|\eta_s\|_{a,\theta}\le C\) for some \(a>0\).

In the coordinates given by \(\sigma_s\), the state \(\omega_\at\) is a ground state of \(\Psi_s\).
In particular, \eqref{eq:vacuum-interval} applies to \(\Psi_s\).

\emph{Bounding the difference \(\Psi_\lambda-\Psi_0\).}
Following Hastings \cite[Eqs.~(32)--(33)]{Hastings19}, we separate the explicit perturbation from the change of coordinates.
By \eqref{eq:interval-interaction} and \(\mathcal S_{\mathrm{id}}\Psi_0=\Psi_0\),
\begin{equation}
 \Psi_\lambda(I)-\Psi_0(I)
 =\lambda(\mathcal S_{\beta_{0,\lambda}}\mathcal W)(I)
   +\sum_J\Delta_I\bigl(\beta_{0,\lambda}(\Psi_0(J))-\Psi_0(J)\bigr).
 \label{eq:interaction-change}
\end{equation}
By \eqref{eq:absolute-intervals} we have \(\|\lambda\mathcal S_{\beta_{0,\lambda}}\mathcal W\|_{a,\theta}\le C|\lambda|\) for some \(a>0\).
To estimate the sum over \(J\), we integrate \eqref{eq:flow} for each \(\Psi_0(J)\),
\[
 \beta_{0,\lambda}(\Psi_0(J))-\Psi_0(J)
 =\int_0^\lambda\sum_{T:\,T\cap J\ne\varnothing}
     \beta_{0,s}\bigl(\I[\eta_s^\at(T),\Psi_0(J)]\bigr)\,\dd s .
\]

For each \(Z\), we take as the summands \(\Phi_j(Z)\) in \eqref{eq:absolute-intervals} the commutators \(\I[\eta_s^\at(T),\Psi_0(J)]\) with \(T\cup J=Z\) and \(T\cap J\ne\varnothing\).
Fix \(0<a_2<\min\{a_0,a_1\}\).
Since \(T\) meets \(J\), we have \((\diam Z)^\theta\le(\diam T)^\theta+(\diam J)^\theta\).
For a fixed \(x\), summing first over the intervals \(J\) meeting \(T\) gives
\[
 \sum_{T\ni x}\sum_{J:\,J\cap T\ne\varnothing}
  \E^{a_2(\diam(T\cup J))^\theta}\|[\eta_s^\at(T),\Psi_0(J)]\| \le 2\|\Psi_0\|_{a_2,\theta}
    \sum_{T\ni x}|T|\E^{a_2(\diam T)^\theta}\|\eta_s^\at(T)\|\le C .
\]
Here \(|T|\) counts the possible sites of intersection, and the last bound follows from \eqref{eq:flow} since \(a_2<a_1\).
For pairs with \(x\in J\) we interchange \(\eta_s^\at\) and \(\Psi_0\) and use \(a_2<a_0\).

Applying \eqref{eq:absolute-intervals} to these summands with \(\alpha=\beta_{0,s}\) and decreasing \(a\) if necessary, we obtain
\[
 \sup_{x\in\Z}\sum_{I\ni x}\E^{a(\diam I)^\theta}
 \sum_{T,J:\,T\cap J\ne\varnothing}
 \bigl\|\Delta_I\beta_{0,s}\bigl(\I[\eta_s^\at(T),\Psi_0(J)]\bigr)\bigr\|
 \le C
\]
uniformly for \(|s|\le c_\theta\).
We can therefore interchange the sums and the integral in the second term of \eqref{eq:interaction-change}.
Integrating over the interval between \(0\) and \(\lambda\) bounds this term in \(\|\cdot\|_{a,\theta}\) by \(C|\lambda|\), which proves \eqref{eq:interaction-bound} for \(\|\mathcal V\|_{\mu,1}=1\).
The norm bound in \eqref{eq:bulk-dynamics} follows from \eqref{eq:interaction-bound} and the exponential decay of \(\Psi_0\).

\emph{Comparing \(K_\lambda\) and \(K_0\).}
Each difference \(\Psi_\lambda(I)-\Psi_0(I)\) annihilates the vacuum on \(I\), so \eqref{eq:local-k} gives on local vectors
\[
 \pm(K_\lambda-K_0)
 \le\sum_I\|\Psi_\lambda(I)-\Psi_0(I)\|Q_I
 \le C|\lambda| Q \le (C|\lambda|/g)K_0 .
\]
For the second inequality we expanded \(Q_I=\sum_{x\in I}q_x\) and used \eqref{eq:interaction-bound} to bound the coefficient of each \(q_x\).
Take a common rate \(a>0\) and constant \(C_\theta\) for \eqref{eq:local-map}, \eqref{eq:bulk-dynamics}, the estimate on \(\|\eta_s\|_{a,\theta}\) and the form bound by \(C_\theta|\lambda|Q\).
Decrease \(c_\theta\) so that \(C_\theta c_\theta\le g/2\).
Then \(\tfrac12K_0\le K_\lambda\le\tfrac32K_0\) on \(\A_\loc\Omega_\at\), a form core for both Hamiltonians by Section~\ref{sec:infinite-chains}.
Completing this core in the two equivalent form norms gives the same form domain.
By \eqref{eq:coercivity}, \(Q^{1/2}\) is continuous on that domain in the form norm of \(K_0\), so the bound by \(C_\theta|\lambda|Q\) extends to the whole domain.
Returning to the original perturbation replaces \(|\lambda|\) by \(|\lambda|\,\|\mathcal V\|_{\mu,1}\) in the form bound, giving \eqref{eq:relative}.
The same change of parameter multiplies the generator in \eqref{eq:ground-state-transport} by \(\|\mathcal V\|_{\mu,1}\).
\end{proof}

\section{Energy released by transitions supported in \texorpdfstring{\(U\)}{U}}
\label{sec:transitions}

We first bound the weighted sum of the energy losses at the interval boundaries (Lemma~\ref{lem:weighted-release}).
We then replace the transitions in \eqref{eq:weighted} by operators supported in \(U\) in the original coordinates (Proposition~\ref{prop:transitions}).

\subsection{Bounding the energy losses at interval boundaries}
\label{sec:sum-boundary}

\begin{proof}[Proof of Lemma~\ref{lem:weighted-release}]
Fix \(x\in\Z\) and an odd integer \(n=2k+1\ge1\) with \(n^{-\theta}\le a/2\).
Both series in \eqref{eq:weighted-loss} converge absolutely in norm, since \(\sum_y w_x(y)<\infty\), \(\|Q_J\|\le |J|\) and \(\sum_{J\pitchfork I_y}|J|\,\|\Psi(J)\|\le n\|\Psi\|_1\).
For \(y,z\in\Z\), \eqref{eq:weights} and subadditivity of \(t^\theta\) give
\[
 \E^{-(|y-z|/n)^\theta}\le\frac{w_x(y)}{w_x(z)}\le\E^{(|y-z|/n)^\theta}.
\]
The \(n\) intervals \(I_y\) containing \(z\) are precisely those with \(|y-z|\le k\).
The coefficient of \(q_z\) in \(\sum_y w_x(y)Q_{I_y}\) therefore satisfies
\begin{equation}
 \sum_{y:\,z\in I_y}w_x(y)\ge (n/\E)w_x(z).
 \label{eq:weighted-gain}
\end{equation}

Fix an interval \(J=[u,v]\) containing \(z\) and put \(d\coloneqq\diam J\).
If \(J\pitchfork I_y\), then \(u<y-k\le v\) or \(u\le y+k<v\).
Each condition allows \(d\) choices of \(y\), all with \(|y-z|\le k+d\).
Since \(n^{-\theta}\le a/2\), their total weight satisfies
\[
 \sum_{y:\,J\pitchfork I_y}w_x(y)
 \le 2d\,w_x(z)\E^{((k+d)/n)^\theta}
 \le 2\E\,d\,w_x(z)\E^{a d^\theta/2}.
\]
For the coefficient of \(q_z\) on the left of \eqref{eq:weighted-loss} we obtain
\begin{align*}
 2\sum_{J\ni z}\|\Psi(J)\|\sum_{y:\,J\pitchfork I_y}w_x(y)
 &\le4\E\,w_x(z)\sum_{J\ni z}(\diam J)\E^{a(\diam J)^\theta/2}\|\Psi(J)\|\\
 &\le4\E\,w_x(z)\,\|\Psi\|_{a,\theta}\sup_{d\ge0}d\,\E^{-a d^\theta/2}.
\end{align*}
Comparing with \eqref{eq:weighted-gain} proves \eqref{eq:weighted-loss} with \(C(a,\theta)=4\E^2\sup_{d\ge0}d\,\E^{-a d^\theta/2}\).
\end{proof}

\subsection{Approximating the transitions by operators supported in \texorpdfstring{\(U\)}{U}}
\label{sec:localize-transitions}

To bound \(F(B)\) from below in \eqref{eq:approx-release}, we need only the transitions on \(I_x\).
For the lower bound on \(-\mathcal E_\Xi(B)\), we start from \eqref{eq:weighted} and estimate the errors from omitting distant intervals, approximating each remaining transition by a local operator and changing the interaction from \(\Phi_\lambda\) to \(\Xi\).

\begin{proof}[Proof of Proposition~\ref{prop:transitions}]
With \(n\) fixed by \eqref{eq:choice-n}, let \(x\in U\) and \(r\ge n\) be as in the proposition.
By \eqref{eq:working-range}, \eqref{eq:bulk-dynamics} and \(|Z|\le1+\diam Z\), the norms \(\|\Phi_\lambda\|_1\) and \(\|\Psi_\lambda\|_1\) are uniformly bounded.
There are at most \(d_{\max}^n\) transitions on each interval \(I_y\).

\emph{Detecting an excitation at \(x\).}
For \(y\in\Z\) and \(1\le j<d_{I_y}\), put
\[
 A_{y,j}\coloneqq\sigma_\lambda^{-1}(\ell_{I_y,j}),\qquad
 A_{y,j}^{(s)}\coloneqq\mathbb E_{I_y^{(s)}}^\vac(A_{y,j})\quad(s\ge0).
\]
For \(|y-x|\le r\), \eqref{eq:local-transitions} reads \(B_{y,j}=w_x(y)^{1/2}A_{y,j}^{(r)}\).
Both \(A_{y,j}\) and \(A_{y,j}^{(s)}\) have norm at most one, and \eqref{eq:local-map} gives
\begin{equation}
 \|A_{y,j}-A_{y,j}^{(s)}\|\le C\E^{-cs^\theta}.
 \label{eq:truncate-transition}
\end{equation}
Since \(w_x(x)=1\), we can use just the terms with \(y=x\) in \(F(B)\).
By \eqref{eq:truncate-transition} and \eqref{eq:transitions},
\begin{align*}
 F(B)&\ge\sum_j(A_{x,j}^{(r)})^*A_{x,j}^{(r)}
 \ge\sum_j A_{x,j}^*A_{x,j}-2\sum_j\|A_{x,j}^{(r)}-A_{x,j}\|\1\\
 &\ge\sigma_\lambda^{-1}(F_{I_x})-C\E^{-cr^\theta}\1 .
\end{align*}
Since \(q_x\le F_{I_x}\), this proves the first two inequalities in \eqref{eq:approx-release}.

\emph{Energy released by the local transitions.}
Fix \(y,j\) and write \(A=A_{y,j}\), \(A_s=A_{y,j}^{(s)}\).
We estimate \(\|\overline{\delta_{\Phi_\lambda}}(A)-\delta_\Xi(A_r)\|\) in two steps.
We first replace \(A\) by \(A_r\) and then use the agreement in \(U\) to replace \(\Phi_\lambda\) by \(\Xi\).
Differentiating \eqref{eq:bulk-dynamics} on the local operator \(\ell_{I_y,j}\) shows that \(A\in\Dom(\overline{\delta_{\Phi_\lambda}})\) and
\begin{equation}
 \overline{\delta_{\Phi_\lambda}}(A)
 =\sigma_\lambda^{-1}\bigl(\delta_{\Psi_\lambda}(\ell_{I_y,j})\bigr).
 \label{eq:transition-derivative}
\end{equation}
For each integer \(s>r\), the difference \(A_s-A_{s-1}\) lies in \(\A_{I_y^{(s)}}\), on which \(\delta_{\Phi_\lambda}\) has norm at most \(2(n+2s)\|\Phi_\lambda\|_1\).
By \eqref{eq:truncate-transition}, we can therefore apply the closed derivation term by term to \(A-A_r=\sum_{s>r}(A_s-A_{s-1})\), obtaining
\begin{equation}
 \|\delta_{\Phi_\lambda}(A_r)-\overline{\delta_{\Phi_\lambda}}(A)\|
 \le C\sum_{s>r}(n+2s)\E^{-cs^\theta}\le C'\E^{-c'r^\theta}.
 \label{eq:truncated-derivative}
\end{equation}

We now restrict to \(|y-x|\le r\), as in \eqref{eq:local-transitions}.
The operator \(A_r\) is supported on \(I_y^{(r)}\), which lies at distance at least \(r\) from \(U^c\) since \(n\le r\) and \(4r\le D_x\).
Terms supported in \(U^c\) commute with \(A_r\), and \(\Xi\) agrees with \(\Phi_\lambda\) in \(U\).
Thus only sets \(Z\) meeting both \(I_y^{(r)}\) and \(U^c\) contribute to \((\delta_\Xi-\delta_{\Phi_\lambda})(A_r)\).
For these sets \(\diam Z\ge r\), so the bound on \(\|\Xi(Z)-\Phi_\lambda(Z)\|\) in Definition~\ref{def:agreement} gives
\begin{align}
 \|(\delta_\Xi-\delta_{\Phi_\lambda})(A_r)\|
 &\le 2\sum_{z\in I_y^{(r)}}\sum_{\substack{Z\ni z\\\diam Z\ge r}}
       \bigl(\|\Phi_0(Z)\|+|\lambda|\|\mathcal V(Z)\|\bigr) \notag\\
 &\le 2(n+2r)\E^{-\mu r}
       \bigl(\|\Phi_0\|_{\mu,1}+|\lambda|\,\|\mathcal V\|_{\mu,1}\bigr).
 \label{eq:modified-derivative}
\end{align}
For \(\lambda=0\) the left side vanishes when \(r\) exceeds the range of \(\Phi_0\) and is at most \(2(n+2r)\|\Phi_0\|_1\) otherwise.

By \eqref{eq:transition-derivative}, \(\|\overline{\delta_{\Phi_\lambda}}(A)\|\le2n\|\Psi_\lambda\|_1\).
Using \eqref{eq:truncate-transition}, \eqref{eq:truncated-derivative} and \eqref{eq:modified-derivative}, we obtain
\begin{align*}
 &\|A_r^*(\delta_\Xi(A_r)+b A_r)-A^*(\overline{\delta_{\Phi_\lambda}}(A)+b A)\|\\
 &\qquad\le \|\delta_\Xi(A_r)-\overline{\delta_{\Phi_\lambda}}(A)\|
            +(2n\|\Psi_\lambda\|_1+2b)\|A_r-A\|
 \le C\E^{-cr^\theta}.
\end{align*}
We take real parts and sum over \(j\) and \(|y-x|\le r\) with weights \(w_x(y)\).
The error is at most \(C\E^{-cr^\theta}\) since the number of terms in \(j\) is uniformly bounded and \(\sum_y w_x(y)\) is independent of \(x\).
For the omitted intervals, the uniform bound \(\|\mathcal E_{\Psi_\lambda}(\ell_{I_y})\|\le 2n\|\Psi_\lambda\|_1\) following \eqref{eq:weighted} gives
\[
 \sum_{|y-x|>r}w_x(y)\|\mathcal E_{\Psi_\lambda}(\ell_{I_y})+b F_{I_y}\|
 \le(2n\|\Psi_\lambda\|_1+b)\sum_{|y-x|>r}w_x(y)
 \le C'\E^{-c'r^\theta}.
\]
Combining both errors and using \eqref{eq:energy-change}, \eqref{eq:local-transitions} and \eqref{eq:transition-derivative} gives
\[
 -\mathcal E_\Xi(B)-bF(B)
 \ge \sigma_\lambda^{-1}\left(\sum_y w_x(y)
        \bigl(-\mathcal E_{\Psi_\lambda}(\ell_{I_y})-b F_{I_y}\bigr)\right)
      -C\E^{-cr^\theta}\1 .
\]
The sum in parentheses is nonnegative by \eqref{eq:weighted}, which proves the lower bound on \(-\mathcal E_\Xi(B)\) in \eqref{eq:approx-release}.
\end{proof}

\section{The spectra of rings and open chains}
\label{sec:rings}

After proving convergence of the ring gaps, we use the ground states of two rings to compare the excitation energies of open chains of different lengths.
For the spin-one Heisenberg chain we make this comparison at fixed total spin.

\subsection{Convergence of the spectral gaps on rings to the bulk gap}

A choice of cut lets us write the ring Hamiltonian as the sum of an open-chain Hamiltonian and an interaction between two end regions of fixed width.
We choose a different cut for each half of the ring and apply \eqref{eq:interval-target} to both halves.
For every fixed \(0<E_*<\gamma\), we show in this way that the spectral projection onto energies at most \(E_*\) above the ground energy has rank one on all sufficiently long rings.

Let \(R\ge0\) be an integer range bound for \(\Phi_0\) and take \(L\in m\N\) with \(L>2R\).
On the ring \(\Z/L\Z\) define \(H_L\) by summing \(\Phi_0(Z)\) over the nonempty sets \(Z\) with \(\diam Z\le R\) and \(\min Z\in\{0,\ldots,L-1\}\), identifying sites modulo \(L\).

\begin{corollary}[Spectral gaps on rings and the bulk gap]
\label{cor:periodic-gaps}
Under the assumptions on \(\Phi_0,\omega_0\) in Theorem~\ref{thm:periodic-chain}, let \(E_0(L)\le E_1(L)\) be the two lowest eigenvalues of \(H_L\), counted with multiplicity.
Then
\begin{equation}
 \lim_{\substack{L\to\infty\\L\in m\N}}\bigl(E_1(L)-E_0(L)\bigr)=\gamma .
 \label{eq:ring-gap-limit}
\end{equation}
\end{corollary}

\begin{proof}
\emph{The two cuts.}
Fix \(0<E_*<\gamma\) and put \(P_L\coloneqq\1_{[0,E_*]}(H_L-E_0(L)\1)\).
Partition the ring into complementary intervals \(I_1,I_2\) whose lengths differ by at most one.
For \(A\) supported in either half, we evaluate \(\omega_0(A)\) by identifying that half with an interval of consecutive integers representing its sites modulo \(L\).
Two choices for the same half differ by a translation by a multiple of \(L\), which leaves \(\omega_0\) invariant since \(m\) divides \(L\).

To estimate observables in \(I_1\), cut the ring in the middle of \(I_2\) and represent the resulting chain by an interval \(\Lambda_L\subset\Z\).
By periodicity, the terms that do not cross the cut sum to \(H_{\Lambda_L}^{\Phi_0}\).
The terms crossing the cut form \(K_\partial\) on the two end regions of width \(R\).
The remaining interior \(U\) satisfies \(\dist(I_1,U^c)\ge L/8\) for large \(L\), since the cut is at distance \(L/4+O(1)\) from \(I_1\).
For \(I_2\) place the cut in the middle of \(I_1\).
Applying \eqref{eq:interval-target} to each half with \(\lambda=0\) and \(\theta=1\) and using \eqref{eq:interval-distance-sum} with \(D\ge L/8\), we obtain constants \(c,C>0\), independent of \(L\), such that
\begin{equation}
 \|P_L(A-\omega_0(A)\1)P_L\|\le C\E^{-cL}\|A\|,
 \qquad A\in\A_{I_1}\ \text{or}\ A\in\A_{I_2}.
 \label{eq:halves}
\end{equation}

\begin{samepage}
\emph{The rank of the low-energy projection.}
We use the purification argument behind the no-hiding theorem of Braunstein and Pati \cite{BP07}.
Suppose that \(\psi,\varphi\in\operatorname{ran}P_L\) are orthogonal unit vectors.
Applying \eqref{eq:halves} on \(I_1\) bounds the difference of their expectations of \(A\in\A_{I_1}\) by \(2C\E^{-cL}\|A\|\).
By trace norm duality, their reduced density matrices on \(I_1\) satisfy \(\|\rho_{I_1}^\psi-\rho_{I_1}^\varphi\|_1\le2C\E^{-cL}\).
The Fuchs--van de Graaf inequality and Uhlmann's theorem \cite[Theorems~3.33 and~3.22]{Watrous} now give
\[
 1-C\E^{-cL}\le
 \bigl\|\sqrt{\rho_{I_1}^\psi}\sqrt{\rho_{I_1}^\varphi}\bigr\|_1
 =\max_{V\text{ unitary on }\mathcal H_{I_2}}
 |\langle\psi,(\1\otimes V)\varphi\rangle|
 \le C\E^{-cL} .
\]
The last inequality follows by applying \eqref{eq:halves} to \(\1\otimes V\), since \(\langle\psi,\varphi\rangle=0\).
For \(C\E^{-cL}<1/2\) this is impossible, so \(P_L\) has rank one and \(E_1(L)-E_0(L)>E_*\).
Letting \(E_*\nearrow\gamma\) yields \(\liminf_{L\to\infty,\,L\in m\N}(E_1(L)-E_0(L))\ge\gamma\).

\end{samepage}

\emph{The upper bound on the gap.}
We give the variational argument for our setting (see Nachtergaele, Sims, and Young \cite[Theorem~7.4]{NSY22} for a general result).
Let \(\Omega_L\) be a normalized ground vector of \(H_L\) and write \(\omega_L\) for its state.
Choose the halves so that the intervals representing \(I_1\) exhaust \(\Z\) as \(L\) grows.
For each fixed local \(A\), the \(R\)-neighborhood of its support eventually lies in \(I_1\), so \([H_L,A]=\delta_{\Phi_0}(A)\) and \eqref{eq:halves} gives \(\omega_L(A)\to\omega_0(A)\).

Suppose that \(\omega_0(A^*A)>|\omega_0(A)|^2\).
Then \((A-\omega_L(A)\1)\Omega_L\) is nonzero for large \(L\) and orthogonal to \(\Omega_L\).
The variational principle gives
\[
 E_1(L)-E_0(L)
 \le\frac{\omega_L(A^*[H_L,A])}{\omega_L(A^*A)-|\omega_L(A)|^2}
 \longrightarrow
 \frac{\omega_0(A^*\delta_{\Phi_0}(A))}{\omega_0(A^*A)-|\omega_0(A)|^2}.
\]
In the GNS representation \((\pi_0,\mathcal H_0,\Omega_0)\) of \(\omega_0\), the last quotient is the Rayleigh quotient of \(K_0\) on \((\pi_0(A)-\omega_0(A)\1)\Omega_0\).
Projecting the local vectors onto \(\Omega_0^\perp\) in this way gives a core for the restriction of \(K_0\) to \(\Omega_0^\perp\) by Section~\ref{sec:infinite-chains}.
Taking the infimum over \(A\) gives \(\limsup_{L\to\infty,\,L\in m\N}(E_1(L)-E_0(L))\le\gamma\).
\end{proof}

The same argument gives a uniform gap on sufficiently long rings under weak perturbations \(\lambda\mathcal V_L\).
Fix \(0<E_*<\gamma\) and \(\mu>0\), and suppose that \(|\lambda|\|\mathcal V_L\|_{\mu,1}^{\mathrm{ring}}\) is sufficiently small uniformly in \(L\), where we use the ring distance to compute the norm.
At each cut, include in \(K_\partial\) all perturbation terms supported in the union of the two end regions of width \(w=\lfloor L/8\rfloor\).
Every remaining support \(Z\) meets the interior \(U\).
If its ring diameter \(d\) is at most \(w\), the ball of radius \(d\) about any site in \(Z\cap U\) contains \(Z\) and does not cross the cut, so \(\diam Z=d\) on the line.
For \(d>w\) we have \(\diam Z<L\le 8d\).
Extending the remaining terms of \(\mathcal V_L\) by zero to \(\Z\) thus gives an interaction \(\widetilde{\mathcal V}_L\) with \(\|\widetilde{\mathcal V}_L\|_{\mu/8,1}\le\|\mathcal V_L\|_{\mu,1}^{\mathrm{ring}}\).
For each cut, Corollary~\ref{cor:finite-chains} with \(\theta=1/2\) gives \eqref{eq:halves} for the perturbed low-energy projection with \(\omega_0\) replaced by the ground state of \(\Phi_0+\lambda\widetilde{\mathcal V}_L\) and with error \(C\E^{-c\sqrt L}\|A\|\).
The extension \(\widetilde{\mathcal V}_L\) and hence the bulk ground state may depend on the cut.
If \(\psi,\varphi\) are orthogonal unit vectors in the perturbed subspace, the bulk expectation cancels when we subtract their expectations of \(A\in\A_{I_1}\).
On \(I_2\) the corresponding scalar multiplies \(\langle\psi,\varphi\rangle=0\) when we estimate \(\langle\psi,(\1\otimes V)\varphi\rangle\).
Thus the perturbed projection also has rank one for large \(L\), and the gap exceeds \(E_*\).

\subsection{Convergence of excitation energies in open chains}
\label{sec:open-limits}

\begin{proof}[Proof of Corollary~\ref{cor:open-chain-separation}, part~1]
Fix a positive multiple \(r\) of \(m\).
We compare open chains of lengths \(L\) and \(L+r\) by inserting \(r\) sites in the middle of the shorter chain (Figure~\ref{fig:insert-sites}a).
Let \(\chi\) be a unit vector on the inserted sites.
Simply tensoring a ground vector with \(\chi\) may create excitations near the insertion.
To remove these excitations, we first close the chains into rings.
Writing \(\Omega,\Omega'\) for their respective ground vectors, we construct a unitary near the insertion that maps \(\Omega\otimes\chi\) to \(\Omega'\) up to an exponentially small error.
Local determination then allows us to use the same unitary to compare the two open chains throughout the low-energy window.

\emph{Putting both Hamiltonians on the same Hilbert space.}
For \(\Lambda=[a,b]\) of length \(L\), put \(\Lambda'=[a,b+r]\).
We keep the sites to the left of the insertion fixed and translate those to its right by \(r\).
Since \(m\) divides \(r\), this identifies \(\mathcal H_{\Lambda'}\) with the tensor product of \(\mathcal H_\Lambda\) and the Hilbert space of the inserted sites.
We penalize states of the inserted spins orthogonal to \(\chi\) by setting
\[
 H=H_\Lambda^{\Phi_0},\qquad H'=H_{\Lambda'}^{\Phi_0},\qquad
 \widetilde H=H\otimes\1+\Delta\,\1\otimes(\1-|\chi\rangle\langle\chi|),
 \qquad \Delta>\gamma .
\]
In the spectral window of width \(E_+\) above the ground energy, the eigenvectors of \(\widetilde H\) are precisely the eigenvectors of \(H\) in this window tensored with \(\chi\), with unchanged eigenvalues.
We can thus apply the min--max principle in both directions without introducing additional low-energy levels.

\emph{Matching the ground states of two auxiliary rings.}
Remove \(\lfloor L/3\rfloor\) sites from each end of \(\Lambda\) and \(\Lambda'\) to obtain the middle intervals \(B\) and \(B'\).
We temporarily close the chains into rings so that we can apply local determination on the entire complement of each middle interval, including the original ends.

Let \(M\) be the smallest multiple of \(m\) at least \(L\).
Add \(M-L\) sites on the right of each chain and close the resulting intervals into rings of lengths \(M\) and \(M+r\).
For sufficiently large \(L\), the normalized ground vectors \(\Omega,\Omega'\) of these rings are unique up to phase by Corollary~\ref{cor:periodic-gaps}.
The complements of \(B\) and \(B'\) on the rings form a common arc \(A\) under our identification.

\begin{figure}[htbp]
\centering
\begin{tikzpicture}[lattice diagram,x=1cm,y=1cm]
 \node[anchor=west] at (-.2,4.3) {(a) Inserting \(r\) sites};
 \node[anchor=west] at (7.55,4.3) {(b) Two cuts of the auxiliary rings};
 \begin{scope}[shift={(.68,0)},x=.32cm]
  \foreach \i in {0,5,8,9,12,17}{
   \draw[black!35,dashed] (\i,2.94)--({\i+2*(\i>8)},1.06);}
  \fill[latticeblue!13,rounded corners=3pt] (5.5,.84) rectangle (13.5,1.28);
  \foreach \y/\last/\lastblue/\reg in {2.94/17/11/\Lambda,1.06/19/13/\Lambda'}{
   \node[left] at (-.3,\y) {\(\reg\)};
   \draw[black!65] (0,\y)--(\last,\y);
   \foreach \i in {0,...,\last}{
    \ifnum\i<6 \fill (\i,\y) circle[radius=1.85pt];
    \else\ifnum\i>\lastblue \fill (\i,\y) circle[radius=1.85pt];
    \else \fill[latticeblue] (\i,\y) circle[radius=2pt];
    \fi\fi}}
  \foreach \i in {9,10}{\fill[latticeorange] (\i,1.06) circle[radius=2.3pt];}
  \draw (5.5,3.15)--(5.5,3.31)--node[above]{\(B\)}(11.5,3.31)--(11.5,3.15);
  \draw (5.5,.77)--(5.5,.61)--node[below]{\(B'\)}(13.5,.61)--(13.5,.77);
  \draw[latticeorange!85!black] (8.62,1.37)--(8.62,1.51)--node[above]{\(r\)}(10.38,1.51)--(10.38,1.37);
 \end{scope}
 \foreach \x/\n/\middle in {9.25/6/B,13.05/8/B'}{
  \begin{scope}[shift={(\x,1.92)}]
   \draw[black!65] (0,0) circle[radius=1.22];
   \draw[latticeblue!20,line width=5pt,line cap=butt] (30:1.22) arc (30:150:1.22);
   \foreach \a in {160,180,...,380}{\fill (\a:1.22) circle[radius=1.85pt];}
   \foreach \i in {1,...,\n}{
    \fill[latticeblue] ({30+120*(\i-.5)/\n}:1.22) circle[radius=2pt];}
   \ifnum\n=8
    \foreach \a in {82.5,97.5}{\fill[latticeorange] (\a:1.22) circle[radius=2.3pt];}
   \fi
   \node at (0,.61) {\(\middle\)};
   \node at (0,-.52) {\(A\)};
   \draw[densely dashed] (0,.96)--(0,1.48) node[above]{cut 1};
   \draw[densely dashed] (0,-.96)--(0,-1.48) node[below]{cut 2};
  \end{scope}}
\end{tikzpicture}
\caption{Comparing chains of lengths \(L\) and \(L+r\), shown for \(M=L\).
(a)~Inserting \(r\) sites (orange) enlarges \(B\) to \(B'\).
(b)~Cut~1 places the common arc \(A\) far from the ends.
We compare the ring ground states on \(A\) to construct a unitary \(W\) acting only on \(B'\).
Cut~2 places \(B\) and \(B'\) far from the ends.
Near these intervals we compare low-energy states of the open chains with the ring ground states.}
\label{fig:insert-sites}
\end{figure}
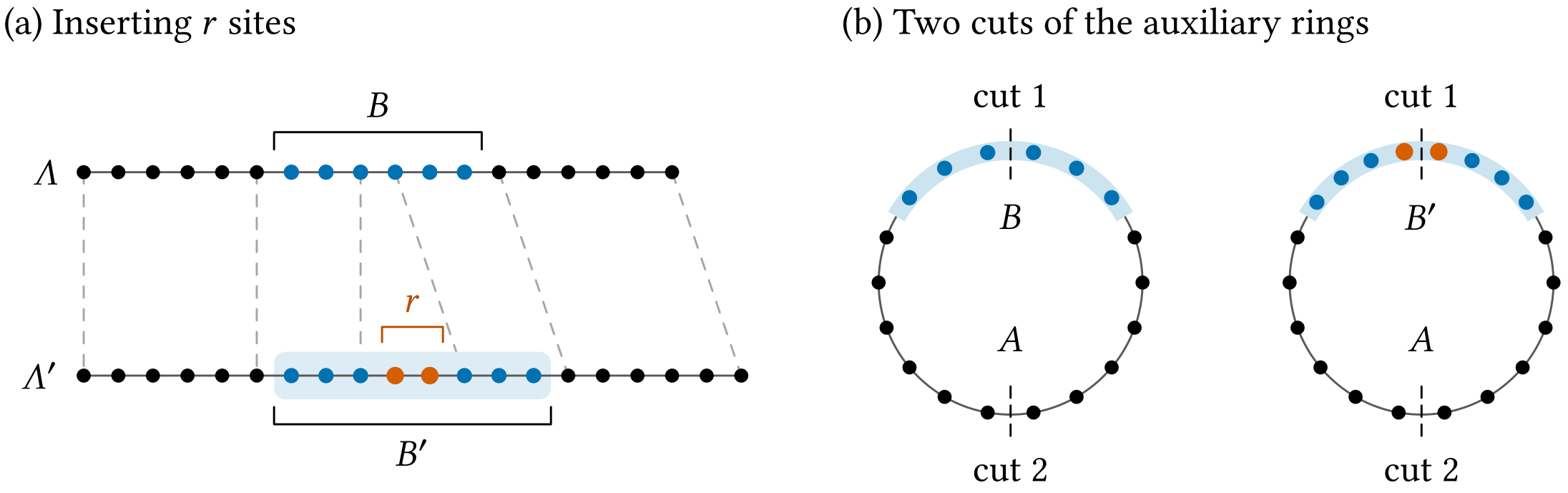

Li and Zou \cite[Supplement, Proposition~IV.1]{LiZou} compare the ground states of two rings on intervals covering at most one twelfth of the shorter ring.
Since our unitary must act only on \(B'\), we need agreement on its entire complement \(A\), which covers about two thirds of the shorter ring.
We cut the rings in the middle of \(B\) and \(B'\), respectively (cut~1 in Figure~\ref{fig:insert-sites}b).
The arc \(A\) then lies at distance at least \(L/8\) from both end regions of width \(R\) for large \(L\).
On the line the two copies of \(A\) differ by a translation by \(r\), since the right part of \(\Lambda\) shifts by \(r\) and the ring length increases by \(r\).
Since \(m\) divides \(r\), this translation leaves \(\omega_0\) invariant.
Applying \eqref{eq:interval-target} and \eqref{eq:interval-distance-sum} to all observables supported on the common arc, we compare both reduced density matrices with the same restriction of \(\omega_0\).
By trace norm duality,
\[
 \|\rho_A^\Omega-\rho_A^{\Omega'}\|_1\le C\E^{-cL}.
\]
The vectors \(\Omega\otimes\chi\) and \(\Omega'\) purify these density matrices on the same Hilbert space.
As in the proof of Corollary~\ref{cor:periodic-gaps}, the Fuchs--van de Graaf inequality and Uhlmann's theorem give a unitary \(W\) on \(B'\) such that, after adjusting the constants,
\begin{equation}
 \|W(\Omega\otimes\chi)-\Omega'\|\le C\E^{-cL}.
 \label{eq:insert-unitary}
\end{equation}

\emph{The energy change on the open chains.}
We will show that inserting the spins in the state \(\chi\) and applying \(W\) changes the mean energy by the same amount \(d_L\) for every state in the window, up to exponentially small errors.
Set
\[
 D=W^*H'W-\widetilde H,\qquad
 d_L=\langle\Omega\otimes\chi,D(\Omega\otimes\chi)\rangle .
\]
Here we extend \(D\) by the identity on the \(M-L\) additional sites of the ring.
By periodicity, the terms of \(H'\) and \(\widetilde H\) disjoint from \(B'\) agree and commute with \(W\).
Thus \(D\) and \(WDW^*\) are supported in the \(R\)-neighborhood of \(B'\), and \(\|D\|\le CL\).

For unit vectors \(\psi,\psi'\) in the spectral windows of width \(E_+\) above the respective ground energies of \(H,H'\), we claim
\begin{align}
 \big|\langle W(\psi\otimes\chi),H'W(\psi\otimes\chi)\rangle-\langle\psi,H\psi\rangle-d_L\big|
 &\le C\E^{-cL},\label{eq:insert-energy}\\
 \big|\langle W^*\psi',\widetilde H W^*\psi'\rangle-\langle\psi',H'\psi'\rangle+d_L\big|
 &\le C\E^{-cL}.\label{eq:remove-energy}
\end{align}

We now need to compare expectations near the insertion itself.
We move the cut on each ring to just before the left endpoint of the open chain (cut~2 in Figure~\ref{fig:insert-sites}b), so that \(B^{(R)}\) and \((B')^{(R)}\) lie deep inside the resulting intervals.
The left-hand side of \eqref{eq:insert-energy} is the difference in absolute value between the expectations of
\[
 D_\chi=(\1\otimes\langle\chi|)D(\1\otimes|\chi\rangle)
\]
in \(\psi\) and \(\Omega\).
Since \(D_\chi\) is supported in \(B^{(R)}\), \eqref{eq:interval-target} and \eqref{eq:interval-distance-sum} bound this difference by \(C\|D\|\E^{-cL}\).
For \eqref{eq:remove-energy} we use \(W\widetilde H W^*=H'-WDW^*\) and compare the expectations of \(WDW^*\) in \(\psi'\) and \(\Omega'\) in the same way.
To relate the expectation in \(\Omega'\) to \(d_L\), use
\[
 \big|\langle\Omega',WDW^*\Omega'\rangle-d_L\big|
 \le 2\|D\|\,\|\Omega'-W(\Omega\otimes\chi)\| .
\]
By \eqref{eq:insert-unitary} and \(\|D\|\le CL\), all these errors are at most \(CL\E^{-cL}\), which gives \eqref{eq:insert-energy} and \eqref{eq:remove-energy} after decreasing \(c\).

Up to an exponentially small error, \(d_L\) is the difference of the two ring ground energies.
Indeed, the terms added to extend the chains and close them into rings agree by periodicity and commute with \(W\) for large \(L\).
They cancel in \(D\), and \(\1-|\chi\rangle\langle\chi|\) annihilates \(\chi\), so
\[
 d_L=\langle W(\Omega\otimes\chi),H_{M+r}W(\Omega\otimes\chi)\rangle-E_0(M) =E_0(M+r)-E_0(M)+O(\E^{-cL}).
\]
The second equality follows from \eqref{eq:insert-unitary} and \(\|H_{M+r}\|\le CL\) after decreasing \(c\) once more.

\emph{Comparing the ordered excitation energies.}
Take \(\psi,\psi'\) to be ground vectors of \(H,H'\), respectively.
The variational principle applied to \eqref{eq:insert-energy} and \eqref{eq:remove-energy} gives
\begin{equation}
 |E_0^{\Lambda'}(0)-E_0^\Lambda(0)-d_L|\le C\E^{-cL}.
 \label{eq:insert-ground}
\end{equation}
Fix an index \(0\le j<\dim\mathcal H_\Lambda\) of the shorter chain.
If \(f_j^\Lambda(0)<E_+\), use the image of the span of the first \(j+1\) eigenvectors of \(H\) under \(\psi\mapsto W(\psi\otimes\chi)\) as a trial space for \(H'\).
By \eqref{eq:insert-energy} the min--max principle gives \(E_j^{\Lambda'}(0)\le E_j^\Lambda(0)+d_L+C\E^{-cL}\).
Subtracting the ground energies using \eqref{eq:insert-ground} yields \(f_j^{\Lambda'}(0)\le f_j^\Lambda(0)+C\E^{-cL}\), which also holds when \(f_j^\Lambda(0)=E_+\).

For the reverse inequality, write \(\widetilde E_j\) for the ordered eigenvalues of \(\widetilde H\), counted with multiplicity.
If \(f_j^{\Lambda'}(0)<E_+\), apply \(W^*\) to the span of the first \(j+1\) eigenvectors of \(H'\).
With this trial space for \(\widetilde H\), we obtain from \eqref{eq:remove-energy} and the min--max principle
\[
 \widetilde E_j\le E_j^{\Lambda'}(0)-d_L+C\E^{-cL}.
\]
Since \(\Delta>E_+\), we have \(\widetilde E_0=E_0^\Lambda(0)\) and \(\min\{\widetilde E_j-\widetilde E_0,E_+\}=f_j^\Lambda(0)\).
Thus \eqref{eq:insert-ground} gives \(f_j^\Lambda(0)\le f_j^{\Lambda'}(0)+C\E^{-cL}\), which also holds if \(f_j^{\Lambda'}(0)=E_+\).
Combining both inequalities yields
\[
 \max_{0\le j<\dim\mathcal H_\Lambda}|f_j^{\Lambda'}(0)-f_j^\Lambda(0)|\le C\E^{-cL}.
\]
For the fixed endpoint residues, \(f_j^\Lambda(0)\) depends only on \(L\) by periodicity.
Each additional period at least doubles \(\dim\mathcal H_\Lambda\), so for each fixed \(j\) the sequence \(f_j^\Lambda(0)\) is defined for all sufficiently large \(L\).
Taking \(r=m\) and summing the errors over lengths \(L,L+m,L+2m,\ldots\) gives convergence to a limit \(e_j\) with error at most \(C\E^{-cL}/(1-\E^{-cm})\), uniformly for \(0\le j<\dim\mathcal H_\Lambda\).
Increasing \(C\) in \eqref{eq:open-limits} covers the finitely many shorter lengths since all truncated excitation energies and their limits lie in \([0,E_+]\).
Finally, \eqref{eq:window-dimension} gives \(f_j^\Lambda(0)=E_+\) for \(N\le j<\dim\mathcal H_\Lambda\), so \(e_j=E_+\) for every \(j\ge N\).
\end{proof}

\subsection{The lowest singlet and triplet of the open Heisenberg chain}
\label{sec:spin-open}

\begin{proof}[Proof of part~\ref{it:singlet-triplet} of Corollary~\ref{cor:heisenberg}]
By the Marshall--Lieb--Mattis theorem \cite{LiebMattis62}, in the form recalled in \cite[Introduction]{NachtergaeleStarr05}, the ground space of the open spin-one Heisenberg chain is a singlet for even lengths and a triplet for odd lengths.
We construct a low-energy singlet on odd chains and a low-energy triplet on even chains by inserting three sites without changing the total spin.

Fix \(0<E_+<\gamma\) and use the construction of Section~\ref{sec:open-limits} with \(r=3\).
Choose a singlet \(\chi\) on the inserted sites.
Such a singlet exists because two spin-one sites can couple to spin one and then combine with the third to give spin zero.
By Corollary~\ref{cor:periodic-gaps}, the two ring ground spaces are one-dimensional for all sufficiently large \(L\).
Rotation invariance therefore makes both \(\Omega\) and \(\Omega'\) singlets.

We can choose the unitary \(W\) in \eqref{eq:insert-unitary} to commute with spin rotations.
Indeed, since both \(\Omega\otimes\chi\) and \(\Omega'\) are singlets, the operator
\[
 T=\operatorname{Tr}_A\bigl(|\Omega\otimes\chi\rangle\langle\Omega'|\bigr)
\]
commutes with rotations on \(B'\).
In the decomposition of \(\mathcal H_{B'}\) into irreducible spins, \(T\) therefore acts on each spin sector as the identity on the spin representation tensored with a matrix on its multiplicity space.
To maximize \(|\langle\Omega',W(\Omega\otimes\chi)\rangle|=|\operatorname{Tr}(WT)|\), we can take the adjoint of the partial isometry in the polar decomposition of each such matrix and extend it to a unitary on the multiplicity space.
This choice gives \(\langle\Omega',W(\Omega\otimes\chi)\rangle=\|T\|_1\), so the rotation-invariant \(W\) satisfies \eqref{eq:insert-unitary}.

For a normalized ground vector \(\psi\) of the open chain of length \(L\), \eqref{eq:insert-energy} and \eqref{eq:insert-ground} give
\[
 \langle W(\psi\otimes\chi),H'W(\psi\otimes\chi)\rangle
 \le E_0^{\Lambda'}(0)+C\E^{-cL}.
\]
For even \(L\) the trial vector is a singlet and the ground space at length \(L+3\) is a triplet.
For odd \(L\) the trial vector has spin one and the longer chain has a singlet ground state.
The variational principle in the respective spin sectors proves \eqref{eq:singlet-triplet} for both parities, after increasing \(C\) to include the finitely many short chains.
\end{proof}

\section*{Acknowledgments}

I thank Lennart Becker and Marius Lemm for helpful discussions and Hal Tasaki for sharing an early version of \cite{TasakiCT}.
I also thank Liujun Zou for explaining the gap stability result in \cite{LiZou} during an online seminar for the mathematical physics group in T\"ubingen in November 2026. 
This work was supported by the Deutsche Forschungsgemeinschaft (DFG, German Research Foundation) -- Project numbers 470903074 and 465199066.

\section*{Declaration on the use of generative AI}

I used OpenAI's GPT Astra 6.2 and 6.3 to help explore and check mathematical arguments, search the literature, and draft the manuscript.
I used Anthropic's Claude Fable 5.2 for independent reviews, for the numerical calculation in Figure~\ref{fig:site-contributions} and for preparing the other figures.
I reviewed and revised all AI-assisted material and take full responsibility for the content of the manuscript.

\end{document}